\documentclass[12pt]{article}

\usepackage{amsmath,bm}
\usepackage{amsfonts}
\usepackage{amssymb}
\usepackage{graphicx}
\usepackage{rotating}
\usepackage{geometry}
\usepackage[authoryear,round]{natbib}
\let\citeasnoun\citet
\let\cite\citep
\newcommand{\possessivecite}[1]{\citeauthor{#1}'s (\citeyear{#1})}

\usepackage[breaklinks=true,bookmarksopen=true,colorlinks=true,citecolor=blue]{hyperref}
\usepackage{color}
\usepackage{caption}
\usepackage{multirow}
\usepackage{array}
\usepackage{colortbl}
\usepackage{paralist}
\IfFileExists{siunitx.sty}{\usepackage{siunitx}}{}
\usepackage{booktabs}
\usepackage{threeparttable}

\newcommand{\muK}{\mu_{2K}}
\newcommand{\nuK}{\nu_{0K}}
\newcommand{\nuKK}{\nu_{2K}}
\newtheorem{theorem}{Theorem}

\newtheorem{algorithm}{Algorithm}

\newtheorem{corollary}{Corollary}[theorem]

\newtheorem{definition}{Definition}
\newtheorem{example}{Example}

\newtheorem{lemma}{Lemma}

\newtheorem{proposition}{Proposition}
\newtheorem{remark}{Remark}

\newenvironment{proof}[1][Proof]{\noindent \textbf{#1.} }{\  \rule{0.5em}{0.5em}}

\newcommand{\Var}{\mathrm{Var}}
\newcommand{\Cov}{\mathrm{Cov}}
\newcommand{\rank}{\mathrm{rank}}

\makeatletter
\def \@seccntformat#1{\csname the#1\endcsname.\quad}
\makeatother

\begin{document}

\title{Iterated GMM estimation and inference for misspecified nonparametric estimating equations models}
\author{Francesco Bravo\thanks{%
Address correspondence to: Department of Economics, University of York, York
YO10 5DD, UK. E-mail: \href{mailto:francesco,bravo@york.ac.uk}{francesco.bravo@york.ac.uk%
}. Web Page: \href{https://sites.google.com/a/york.ac.uk/francescobravo/}{%
https://sites.google.com/a/york.ac.uk/francescobravo/}} \\
University of York}
\date{December 2026}
\maketitle

\begin{abstract}
This paper considers estimation and inference for misspecified overidentified nonparametric estimating models with weakly dependent observations. The paper considers a local linear version of the iterated generalized method of moments (GMM) estimator: it provides conditions for the existence of the local linear iterated GMM estimator as a contraction mapping and establishes its uniform convergence rate as well as its asymptotic normality under mild misspecification in the sense of \citeasnoun{Hansen2021}, that is, misspecification that does not vanish with the sample size but whose magnitude is bounded. It also shows that the pseudo-true slope of the local linear fit differs in general from the derivative of the pseudo-true level, and derives misspecification-specific bias terms and the AIMSE-optimal bandwidth. For moment-based weights, centering preserves the pseudo-true level but can change the pseudo-true slope; a paired central limit theorem shows that the centered and uncentered level estimates need not be first-order equivalent under misspecification. The paper also provides a consistent estimator for the correct asymptotic variance, which is essential for inference, as well as proposing a simple test for the correct specification of an overidentified nonparametric estimating equations model with closed form asymptotic critical values. A simulation study and an empirical application illustrate the finite sample properties, usefulness and applicability of the proposed estimator.\bigskip 
\end{abstract}
\newpage

\section{Introduction}
Misspecification is a pervasive feature of empirical models in macroeconomics and finance. In macroeconomics, structural models are often approximations to a more complex data-generating process \cite{Hansen08,Hansen2016}. In asset pricing, stochastic discount factor (SDF) models (see \citeasnoun{Cochrane2001} for a comprehensive review) provide a prominent example. Although these models impose restrictions on the prices of financial assets, the restrictions need not hold exactly in the data. As \citeasnoun{Hansen1997} observe, a proposed SDF may fail to price all portfolios. Such pricing errors can arise because a linear factor specification approximates a nonlinear pricing relation, because the underlying utility function is too restrictive, or because the empirical specification of the theoretical SDF is affected by measurement error and omitted variables. Ignoring these errors can have important consequences for estimation and inference \cite{gospodinov14}. Related concerns arise in the empirical use of dynamic stochastic general equilibrium models \cite{Denhaan2021}.

A natural response to functional-form restrictions is to use a more flexible, nonparametric specification. For example, in SDF models the pricing kernel can be allowed to depend nonparametrically on one or more state variables, as in \citeasnoun{Fang2011} and %
\citeasnoun{Cai2015}. This flexibility can reduce misspecification arising from restrictive functional forms for the pricing kernel. It does not, however, eliminate misspecification of the underlying conditional moment restrictions. Omission of relevant state variables can leave the conditional Euler equation misspecified, even when the pricing kernel is modeled nonparametrically. Moreover, the instruments used to construct the conditional moment restrictions may themselves be endogenous, for example because of time aggregation, habit formation or omitted dynamics  \cite{ludvigson2013}. Thus, nonparametric modelling does not by itself ensure that the conditional moment restrictions are correctly specified. \\
This paper develops a local linear iterated GMM (LLIGMM) estimator for overidentified nonparametric estimating equations (NPEE) models under fixed misspecification and weak dependence. The estimator extends the iterated GMM approach of \citeasnoun{Hansen2021} to a nonparametric setting in which the conditional moment restrictions vary with a conditioning variable. As in \citeasnoun{Hansen2021}, we consider ``mild'' misspecification: the misspecification is fixed as the sample size increases, but its magnitude is bounded by a condition that ensures the existence and stability of the iterated estimator. This is distinct from local misspecification, where deviations from correct specification vanish with the sample size, and from unrestricted global misspecification as studied, for example, by \citeasnoun{Hall2003}. Correct specification is included as a special case. The relevant bound is formalized in Assumption \textbf{A9}, which is the local analogue of Assumption 1.6 in \citeasnoun{Hansen2021}.

The nonparametric setting introduces issues that are not present in the parametric iterated GMM (IGMM) problem. In particular, the population objective function targeted by a local linear estimator under misspecification must be characterized jointly for its level and slope components. The slope is identified through the estimating equations multiplied by the centered conditioning variable within the local neighborhood. Consequently, under misspecification, the pseudo-true slope need not equal the derivative of the pseudo-true level function. This distinction affects both the interpretation of the estimator and its asymptotic bias. In addition, the local structure changes the consequences of centering the covariance matrix used in the GMM criterion: unlike in the parametric case, centered and uncentered versions of the estimator can have different first-order asymptotic distributions under misspecification. 

The paper makes five main theoretical contributions: First, it establishes the existence and uniqueness of the LLIGMM estimator. It shows that the population iteration defining the estimator is a contraction mapping, uniformly over the support of the conditioning variable. This result establishes the existence of a unique fixed point and provides a theoretical foundation for the convergence of the iterative estimation procedure. The uniformity of the contraction condition is important not only for the estimator itself, but also for ensuring that the misspecification-robust asymptotic variance is well behaved across the conditioning-variable support. The sufficient uniform contraction bound involves density-weighted conditional moments. At a given evaluation point the design density enters the criterion as a common positive multiplier and hence does not itself change the population minimizer, holding the conditional law fixed; it affects the uniform bounds and finite-sample precision. \\
Second, it derives uniform convergence rates for the LLIGMM estimator. Under standard smoothness, compactness and dependence conditions, the estimator attains the usual optimal convergence rate for local linear estimation. This extends existing results for kernel-weighted averages with dependent observations, including \citeasnoun{Hansen2008} and \citeasnoun{Kristensen2009}, to fixed points of a localized GMM mapping. The result also provides the basis for data-driven bandwidth selection; in particular, the convergence rate supports the use of cross-validation and related procedures, including the leave-\((2l+1)\)-out methods of \citeasnoun{Hart1990} and \citeasnoun{Hardle1992} or the sample splitting method of \citeasnoun{Yao1998} which can be used to automatically select the bandwidth for the kernel function. Section \ref{COMP} derives the asymptotic integrated mean squared error (AIMSE)-optimal bandwidth and discusses feasible selectors. \\
Third, it derives the asymptotic distribution of the LLIGMM estimator under misspecification and provides a consistent estimator of its asymptotic variance. The variance accounts for the effects of misspecification and therefore supports valid local inference for the pseudo-true parameters. This is important because conventional variance formulas can produce substantial distortions in tests and confidence intervals under misspecification, as documented in \citeasnoun{gospodinov14} and \citeasnoun{Hansen2021}. Our results allow for a possibly arbitrary initial weight matrix and cover both centered and uncentered covariance matrices. They also include correctly specified NPEE models as a special case. The distinction between centered and uncentered weight matrices is particularly relevant in the local setting. For the moment-based weight ($v=m$), under correct specification the resulting estimators are first-order asymptotically equivalent, although they need not be numerically identical in finite samples. Under misspecification they have the same pseudo-true level but need not have the same pseudo-true slope. We derive a paired limit distribution for their level difference; it is nondegenerate at the sampling-error scale for a nonconstant kernel satisfying the condition in Proposition \ref{invariance}. The two versions can have different biases and variances. This contrasts with the parametric IGMM result in \citeasnoun{Hansen2021}, where the centered and uncentered estimators are numerically identical. The difference here arises because the local estimating equations and the centered covariance matrix involve different kernel-weighted averages. \\
Fourth, it characterizes the pseudo-true level and slope solved for by the local linear iterated estimator. Because the kernel is symmetric, the slope component is identified by the estimating equations multiplied by the centered conditioning variable, \((U_t-u)/b\); therefore the paper uses augmented estimating equations that explicitly include this second block. This construction also removes the requirement that the number of instruments be at least twice the number of parameters. Proposition $\ref{popprob}$  shows that, under misspecification, the pseudo-true slope generally differs from the derivative of the pseudo-true level function. Theorem $\ref{normality}$ further shows that the asymptotic bias of the level estimator contains additional terms, denoted \(B_Q\), \(B_W\) and \(B_s\), which arise from the variation of the Jacobian, the weight matrix and the second block of estimating equations within the local neighborhood; these terms vanish under correct specification. These contributions extend the parametric IGMM results of \citeasnoun{Hansen2021} while also identifying features that are specific to the nonparametric setting. The existence result, the misspecification-robust variance, and the invariance properties of the iterated estimator have local counterparts in the parametric literature. The present paper establishes these results uniformly over the conditioning-variable support and under weak dependence. Other results are all specific to the localized estimation used in this paper: the distinction between the pseudo-true slope and the derivative of the pseudo-true level, the additional terms in the asymptotic bias, the first-order effect of covariance centering under misspecification, and the dependence of the contraction condition on the design density. Finally, the asymptotic independence of estimators evaluated at separated points provides the basis for a local overidentification test with closed-form critical values (Proposition $\ref{specJ}$) and for a test of constancy of the pseudo-true function across states (Proposition \ref{constancy}). \\
Fifth, it shows that the conditioning variable can be replaced by the rank (empirical distribution function) transform of an observed state without affecting the pointwise first-order distributions under the conditions of Proposition \ref{genU}. A direct expansion of the kernel weights suggests otherwise under misspecification, since the conditional mean of the moment functions does not vanish; the result holds because the influence functions of the iterated estimator have zero conditional mean at the evaluation point, by the population first-order condition that defines the pseudo-true value. \\
The motivation for iterating the weight matrix is not an efficiency gain under correct specification. Under correct specification, local two-step GMM, local iterated GMM and local generalized empirical likelihood (LGEL) estimators are first-order asymptotically equivalent, see for example \citeasnoun{Bravo2022}. The advantage of LLIGMM under misspecification is about the pseudo-true value and the associated inference. The pseudo-true value of a local two-step GMM estimator depends on the probability limit of its first-step estimator, and hence on the initial weight matrix and on the units in which the instruments are measured. By contrast, the LLIGMM pseudo-true function is defined as the fixed point associated with the efficient weight matrix. Its definition does not depend on the researcher's choice of an initial weight matrix; moreover, at the fixed point, the misspecification-robust variance does not involve the sampling variability of a first-step estimator. \\

Alternative LGEL estimators also have well-defined pseudo-true values under misspecification, but these can differ across members of the GEL family. Their pseudo-true values therefore depend on the choice of discrepancy function rather than on the choice of an initial weight matrix. In the parametric and semiparametric setting, empirical likelihood and other members of the GEL family can also lose their usual \(\sqrt{n}\)-consistency under misspecification \cite{Schennach2007,Bravo2020}. In addition, local GEL estimation requires solving a saddle-point problem at each evaluation point, whereas each LLIGMM iteration is a weighted least-squares problem. The efficient weight matrix used to define the LLIGMM fixed point is itself one possible choice among alternative weighting schemes; its appeal is that it provides an estimation approach that does not depend on an arbitrary first-step choice.
Table \ref{tab:position} positions this paper relative to the closest available literature.
\begin{table}[h]
\centering\small
\caption{Position of the paper in the literature}\label{tab:position}
{\setlength{\tabcolsep}{4pt}\begin{tabular}{p{3.5cm}p{2.9cm}p{2.1cm}p{2.8cm}p{4cm}}
\toprule
Paper & Model & Dependence & Misspecification & Results\\
\midrule
\citeasnoun{Hall2003} & parametric GMM & mixing & global & pseudo-true value depends on $W$\\
\citeasnoun{Hansen2021} & parametric IGMM & iid/mixing & mild (bounded, fixed in $n$) & existence (contraction), robust variance, invariance\\
\citeasnoun{Cai00b} & functional coefficient & mixing & none & local linear, CLT\\
\citeasnoun{Cai2003}; \citeasnoun{Cai2015} & NPEE, SDF & mixing & none & local estimating equations, CLT\\
\citeasnoun{Lewbel07}; \citeasnoun{Bravo2022} & NPEE & iid/mixing & none & local GMM; local GEL\\
\citeasnoun{CaiLi2008}; \citeasnoun{TranTsionas2010} & NPEE panel & iid over $i$, mixing over $t$ & none & local GMM, CLT\\
\citeasnoun{Bravo2016} & NPEE panel& iid over $i$, mixing over $t$ & none & local GEL, CLT \\
\citeasnoun{SuMurtazashviliUllah2013} & functional coefficient IV & iid & none & local linear GMM, constancy test\\
This paper & NPEE, local linear & mixing & mild (bounded, fixed in $n$) & LLIGMM: contraction, uniform rates, CLT, robust variance, centering, pseudo-true slope, AIMSE\\
\bottomrule
\end{tabular}}
\end{table}

The paper also makes three empirical contributions. First, it studies a linear NPEE model with endogenous regressors. The example illustrates how misspecification can arise in a flexible nonparametric framework and provides analytical and numerical evidence on its consequences for estimation and inference. In particular, it shows how the pseudo-true level and slope can differ from their correctly specified counterparts and how conventional variance estimates can be misleading. \\
Second, the Monte Carlo study investigates the finite-sample implications of covariance centering for LLIGMM estimation. It illustrates the theoretical distinction between centered and uncentered estimators: under correct specification they are practically indistinguishable, whereas under misspecification their differences can be of the same order as the sampling error. The paired simulations compare scaled differences with their theoretical covariance, and document the distinction between the pseudo-true slope and the derivative of the pseudo-true level. In this design the centered and uncentered slope targets coincide. The simulations also compare confidence intervals based on the misspecification-robust variance with those based on the conventional variance. The former deliver substantially more reliable coverage in the misspecified designs considered. Because the two estimates differ at the sampling-error scale under misspecification, reporting both provides a simple diagnostic; in the designs considered, the effect of centering on accuracy and coverage is small. \\
Third, the estimator is applied to a conditional linear SDF model for the 25 size and book-to-market portfolios, using the dividend-price ratio as the state variable. The application illustrates local misspecification across the state-variable support. In particular, the local overidentification statistics indicate pricing errors at separated states, which a conventional parametric overidentification test cannot locate, whereas equality of the local pseudo-true SDF across these states is not rejected; the evidence is qualified by the persistence of the dividend-price ratio, which aligns the state closely with calendar time. The application also shows that confidence intervals based on the misspecification-robust variance can differ substantially from those obtained using the conventional variance.

The rest of the paper is structured as follows: section \ref{theM} introduces the
model, the estimator and provides two motivating examples. Section \ref
{ASY} contains the asymptotic results; Section \ref{COMP} discusses computation and bandwidth selection; Section \ref{MC} uses a simulation study to illustrate the finite sample properties of the proposed estimator. Section \ref{EA} presents the empirical application, whereas Section \ref{CR} contains some concluding remarks. An appendix contains all the proofs of the theorems (Section \ref{App 1}), of the propositions (Section \ref{App-prop}), and the calculations for the example of Section \ref{MC} (Section \ref{A1}). An online supplemental appendix contains additional simulations results.\\
The following notation is used throughout the paper: \textquotedblleft $%
^{\tau }$\textquotedblright \ indicates transpose, "$^{\prime }$" and "$%
^{\prime \prime }$" denote, respectively, first and second derivative of a
function with respect to its unique argument, "$\otimes $" is the Kronecker
product,"$\mathrm{vec}(\cdot)$" is the vec operator; for any vector $v$, $\Vert v\Vert$ denotes the Euclidean norm, whereas for any square matrix $M$, $\Vert M \Vert $ denotes its spectral norm and $\lambda_{\min}(M)$ and $\lambda_{\max}(M)$ denote the minimum and maximum eigenvalues of $M$. Finally $v^{\otimes 2}=vv^{\tau }$, $\Vert h\Vert_{C^2}=\max_{0\leq r\leq 2}\sup_{u\in\mathcal{U}}\Vert h^{(r)}(u)\Vert$ for a function $h$, and $\muK=\int v^2K(v)dv$, $\nuK=\int K(v)^2dv$, $\nuKK=\int v^2K(v)^2dv$.

\section{The model and the estimator}\label{theM}
We begin this section with two motivating examples, which illustrate how misspecification can arise in the context of NPEE models.
\setcounter{example}{0}
\begin{example}[SDF with an omitted pricing factor]
Let $R_{t+1}$ be a $J\times 1$ vector of gross returns, $Y_{t+1}$ an observed pricing factor (such as aggregate consumption growth), $X_{t+1}$ a second pricing factor that the researcher omits, and $U_t$ an observed state variable (such as the dividend yield) that belongs to the investors' information set $\mathcal{I}_t$. Suppose that the true SDF is $M_{t+1}=M_0(Y_{t+1},X_{t+1};U_t)$, so that $E(M_{t+1}R_{t+1}-1_J|\mathcal{I}_t)=0$ a.s. Following \citeasnoun{Cai2015}, the researcher models the SDF as $M(Y_{t+1};h(U_t))=h_1(U_t)+h_2(U_t)Y_{t+1}$ and uses a vector $q(W_t)$ of $\mathcal{I}_t$-measurable instruments. This is model $(\ref{missp2})$ with $Z_t=(Y_{t+1},R_{t+1}^\tau,W_t^\tau)^\tau$, $k=2$,
\[
m(Z_t,h)=q(W_t)\otimes\left(M(Y_{t+1};h)R_{t+1}-1_J\right),\qquad l=J \times \dim q.
\]
Since $U_t$ and $W_t$ are $\mathcal{I}_t$-measurable, iterated expectations give
\[
E[m(Z_t,h(U_t))|U_t]=E\left[q(W_t)\otimes E\{(M(Y_{t+1};h(U_t))-M_{t+1})R_{t+1}| \mathcal{I}_t\}|U_t\right],
\]
so the model is misspecified in the sense of Definition \ref{def-missp} below whenever, on a set of values of $U_t$ with positive probability, no $h(u)\in\mathbb{R}^2$ sets to zero the pricing errors induced by the omitted factor. Because $l>k$, this is the generic case unless $M_0$ is (conditionally on $U_t$) linear in $Y_{t+1}$ and does not depend on $X_{t+1}$. The estimator then converges to a pseudo-true pricing kernel, which depends on the weight matrix (see \textbf{A2} below).
\end{example}

\begin{example}[Smooth coefficient model with endogenous regressors]
Let $Y_t=X_t^\tau h_0(U_t)+\varepsilon_t$, with $X_t\in\mathbb{R}^k$, and let $q_t=q(X_t,X_{t-1})$ be an $l$-vector of instruments with $l>k$, so that $Z_t=(Y_t,X_t^\tau,X_{t-1}^\tau,U_t)^\tau$ and $m(Z_t,h)=q_t(Y_t-X_t^\tau h)$. Then
\[
E[m(Z_t,h(u))|U_t=u]=\Gamma_{qX}(u)\left(h_0(u)-h(u)\right)+\gamma_{q\varepsilon}(u),
\]
where $\Gamma_{qX}(u)=E(q_tX_t^\tau|U_t=u)$ and $\gamma_{q\varepsilon}(u)=E(q_t\varepsilon_t|U_t=u)$. If $X_t$ is endogenous, $\gamma_{q\varepsilon}(u)\neq 0$; if $\Gamma_{qX}(u)$ has full column rank, the model is misspecified at $u$ if and only if $\gamma_{q\varepsilon}(u)\notin\mathrm{range}\,\Gamma_{qX}(u)$, which is the generic case when $l>k$. When $l=k$ the estimating equations always have the (biased) solution $h_0(u)+\Gamma_{qX}(u)^{-1}\gamma_{q\varepsilon}(u)$, so over identification is essential for misspecification. Section \ref{NPEEE} gives an explicit design in which the condition can be verified analytically (Proposition \ref{misspec}).
\end{example}

Let $\left \{ Z_{t}^{\tau },U_{t}\right \} _{t\in \mathbb{Z}}^{\tau }$
denote a sequence of random vectors taking values in $%
\mathcal{Z}\subseteq \mathbb{R}^{d_{Z}}$ and $\mathcal{U}\subseteq\mathbb{R} \;$\footnote{The assumption that $\mathcal{U}$ is real valued can be extended to say $\mathbb{R}^{d_U}$ with the usual caveat of the curse of dimensionality affecting nonparametric estimation.},
and let $h\in \mathcal{H=H}_{1}\times \mathcal{H}_{2}\times ...\times
\mathcal{H}_{k}$ denote a $k$ dimensional vector of unknown functions, where
each $\mathcal{H}_{j}$ $\left(j=1,...,k\right)$ is the Sobolev ball $\mathcal{H}_j=\{h_j:\mathcal{U}\rightarrow\mathbb{R}:\Vert h_j\Vert_{W^{p,q}(\mathcal{U})}\leq C\}$, where $\Vert\cdot\Vert_{W^{p,q}(\mathcal{U})}$ is the Sobolev norm with smoothness of order $p$ and integrability of order $1<q<\infty$, and $p-1/q>2$. The following proposition shows that this choice delivers the compactness and smoothness conditions used below as consequences rather than assumptions.
\begin{proposition}\label{sobolev}
Let $\mathcal{H}$ be defined as above. Then: (i) $\mathcal{H}$ is a compact subset of $C^2(\mathcal{U})$ under $\Vert\cdot\Vert_{C^2}$; (ii) there is a constant $C_E$, depending only on $(p,q,\mathcal{U},k)$, such that $\Vert h\Vert_{C^2}\leq C_EC$ for every $h\in\mathcal{H}$; consequently the sets $\mathcal{H}_C=\mathcal{H}_C^{\prime}=\{c\in\mathbb{R}^k:\Vert c\Vert\leq C_EC\}$ are compact and $(h(u),h^\prime(u))\in\Theta_C:=\mathcal{H}_C\times\mathcal{H}_C^\prime$ for every $h\in\mathcal{H}$ and $u\in\mathcal{U}$; (iii) every $h\in\mathcal{H}$ is twice continuously differentiable on $\mathcal{U}$ with $\sup_{u}\Vert h^{\prime\prime}(u)\Vert\leq C_EC$.
\end{proposition}
\noindent{}The NPEE model considered in this paper is defined through a vector valued function $m:\mathcal{Z}\times
\mathcal{H}\times \mathcal{U}\rightarrow \mathbb{R}^{l}$ $(l\geq k)$; the model is overidentified when $l>k$. The augmented estimating equations $(\ref{gbar})$ below make the requirement $l\geq 2k$ unnecessary.
\begin{definition}
A NPEE model is said to be correctly specified if
\begin{equation} \label{missp2}
E\left[ m\left( Z_{t},h\left( U_{t}\right) \right) |U_{t}\right] = 0\text{
}a.s.
\end{equation}
for a unique $h_0 \in \mathcal{H}$;
\end{definition}
\begin{definition}\label{def-missp}
A NPEE model is said to be misspecified if
\begin{equation} \label{missp}
\Pr\left(E\left[ m\left( Z_{t},h\left( U_{t}\right) \right) |U_{t}\right] \neq 0\right)>0
\end{equation}
for all $h \in \mathcal{H}$. Following \citeasnoun{Hansen2021}, the misspecification is said to be mild if, in addition, the distribution of $\{Z_t^\tau,U_t\}$ does not depend on the sample size and the bound in Assumption \textbf{A9} below holds.
\end{definition}
Definition \ref{def-missp} only requires the estimating equations to fail on a set of positive probability; requiring them to fail almost surely would rule out models that are correctly specified on part of the support of $U_t$.\\
The estimation procedure we consider is a local one: for a given point $u\in \mathcal{U}$, where $\mathcal{U}$ is the support of $U_t$, we say that the model is misspecified at $u$ if%
\begin{align}
E\left[ m\left( Z_{t},v\right) |U_{t}=u\right] f\left(
u\right) \neq 0, \label{2}
\end{align}
for all $v\in \mathcal{H}_C$, where $f(u)$ is the marginal density of $U_t$ evaluated at $u$. If $(\ref{2})$ holds for every $u$ in a set of positive probability, then every $h\in\mathcal{H}$ violates $(\ref{missp2})$ on that set, so $(\ref{missp})$ holds; the converse is false, because $(\ref{missp})$ can also hold when the pointwise solutions of the estimating equations exist but they are not functions in $\mathcal{H}$. \\
Assuming that $h$ is smooth, then for a given point $u$ and $U_t$ in a neighborhood of $u$, estimation of $h(U_t)$ can be based on the local approximation
\[
h(U_t) \approx \alpha+\beta(U_t-u),
\]
where $\alpha=:h(u)$, $\beta=:h^\prime(u)$, so that
\[
m(Z_t, h(U_t)) \approx m(Z_t, \alpha+\beta(U_t-u)):=m(Z_t,\alpha,\beta)
\]
It is convenient to write $\beta^b=b\beta$, $\theta=[\alpha^\tau,\beta^{b\tau}]^\tau$, $K_t=K((U_t-u)/b)$, $x_t(u)=[1,(U_t-u)/b]^\tau$ and $m_t(\theta)=m(Z_t,\alpha+\beta^b(U_t-u)/b)$, and similarly $v_t(\theta)=v(Z_t,\alpha+\beta^b(U_t-u)/b)$, where $v(Z_t,\cdot)$ is an $l$-vector of known functions used to form the weight matrix, which can be $m(Z_t,\cdot)$ itself, corresponding to the (approximately) efficient weight matrix. Given a sample $\{Z_t^\tau,U_t\}_{t=1}^n$, let
\begin{equation}\label{gbar}
\overline{\mathbf{m}}_n(\theta,u)=\frac{1}{nb}\sum_{t=1}^n x_t(u)\otimes m_t(\theta)K_t=\begin{bmatrix}\overline{m}_n(\theta,u)\\ \overline{m}_n^{(1)}(\theta,u)\end{bmatrix}
\end{equation}
denote the $2l$-vector of augmented kernel weighted estimating equations, and let
\begin{equation}\label{Jn}
J_n(\theta,\widetilde{\theta},u)=\overline{\mathbf{m}}_n(\theta,u)^\tau\,\overline{\mathbf{W}}_n(\widetilde{\theta},u)^{-1}\,\overline{\mathbf{m}}_n(\theta,u),\qquad \overline{\mathbf{W}}_n(\widetilde{\theta},u)=\begin{bmatrix}\overline{W}_n(\widetilde{\theta},u) & 0\\ 0 & \overline{W}_n^{(1)}(\widetilde{\theta},u)\end{bmatrix},
\end{equation}
where
\[
\overline{W}_n(\widetilde{\theta},u)=\frac{1}{nb}\sum_{t=1}^n v_t(\widetilde{\theta})^{\otimes 2}K_t^2,\qquad \overline{W}_n^{(1)}(\widetilde{\theta},u)=\frac{1}{nb}\sum_{t=1}^n \left(\frac{U_t-u}{b}\right)^2v_t(\widetilde{\theta})^{\otimes 2}K_t^2,
\]
denote the sample local linear GMM objective function, where $\widetilde{\theta}$ is the value used to form the weight matrix. Define the mapping
\begin{equation} \label{map}
g_n(\widetilde{\theta},u)=\arg \min_{\theta\in\Theta_C} J_n(\theta,\widetilde{\theta},u),
\end{equation}
where $\Theta_C=\mathcal{H}_C\times b\mathcal{H}_C^\prime$ (Proposition \ref{sobolev}). Given an initial value $\widehat{\theta}_{(0)}$, the one-step local linear GMM estimator is $\widehat{\theta}_{(1)}=g_n(\widehat{\theta}_{(0)},u)$, the two-step estimator is $\widehat{\theta}_{(2)}=g_n(\widehat{\theta}_{(1)},u)$, the $s$-step estimator is $\widehat{\theta}_{(s)}=g_n(\widehat{\theta}_{(s-1)},u)$, and the LLIGMM estimator is the limit $\widehat{\theta}=[\widehat{\alpha}^\tau,\widehat{\beta}^{b\tau}]^\tau=\lim_{s\rightarrow\infty}\widehat{\theta}_{(s)}$, with $\widehat{\beta}=\widehat{\beta}^b/b$.

The first block of $(\ref{gbar})$ is the kernel weighted estimating equation used in the original formulation. Because $K$ is symmetric, $E\,\overline{m}_n(\theta,u)=\mu(\alpha,u)+O(b^2)$, so the slope enters the first block only at order $b^2$ and is (essentially) not identified by it; it is identified by the second block, which multiplies the estimating equations by $(U_t-u)/b$. The block diagonal weight matrix in $(\ref{Jn})$ entails no first-order efficiency loss under correct specification, since the off-diagonal population blocks vanish by kernel symmetry. Under misspecification it is a specific weighting choice: an $O(b)$ off-diagonal term can interact with a nonzero population moment, so the pseudo-true slope and bias formulas below refer to the block diagonal criterion.
\begin{remark}\label{H-L}
An important point in the theory of estimating misspecified models is whether the weight matrix should be centered or not. In the context of this paper, the natural centered weight matrix is
\begin{equation}
\overline{W}_n^c(\theta,u)=\overline{W}_n(\theta,u)-\kappa_{n2}(u)\,\overline{\omega}_n(\theta,u)^{\otimes 2} \label{centering},
\end{equation}
where $\overline{\omega}_n(\theta,u)=(1/nb)\sum_{t=1}^n v(Z_t, \theta)K((U_t-u)/b)^2/\kappa_{n 2}(u)$ and $\kappa_{n2}(u)=\sum_{t=1}^n K((U_t-u)/b)^2/nb$ (so that $\kappa_{n2}(u)\overset{p}{\rightarrow}\nuK f(u)$), that is $\overline{\omega}_n(\theta,u)$ is a $K^2$- weighted sample mean of $v(Z_t,\theta)$. The $K^2$ weighting centers $v$ with respect to the same localized empirical measure as the uncentered weight matrix, so the result estimates a conditional covariance (times the density and kernel constant), not the ordinary sample covariance of the kernel-weighted summands $v_t K_t$. It is this choice of centering that sets apart the invariance result of \citeasnoun{Hansen2021} from the invariance result of Proposition \ref{invariance} in Section \ref{ASY} below, which shows that for $v=m$ exact invariance need not hold in the local set-up (although first-order equivalence is recovered under correct specification). This is not a contradiction of \citeasnoun{Hansen2021}; rather it reflects a structural feature of localized GMM: the objective and the variance estimator are based on different kernel weightings ($K$ versus $K^2$), whereas in the parametric case they are both based on the same empirical measure. With the augmented criterion $(\ref{Jn})$ the same centering is applied to $\overline{W}_n^{(1)}(\theta,u)$, with $K_t^2$ replaced by $((U_t-u)/b)^2K_t^2$. Note that for $v(Z_t,\theta)=m(Z_t,\theta)$ it follows that
\begin{equation}
\overline{W}_n^c(\theta,u)=\frac{1}{nb}\sum_{t=1}^n(m(Z_t,\theta)-\overline{m}_n^{K^{2}}(\theta,u))^{\otimes 2}K(\frac{U_t-u}{b})^2,\label{W-c}
\end{equation}
where $\overline{m}_n^{K^{2}}(\theta,u)=(nb)^{-1}\sum_{t=1}^n m(Z_t,\theta)K((U_t-u)/b)^2/\kappa_{n 2}(u)$.
\end{remark}
\section{Asymptotic theory}\label{ASY}
Let $\mu(h,u)=E[m(Z_t,h)|U_t=u]f(u)$, $Q(h,u)=E[\partial m(Z_t,h)/\partial h^\tau|U_t=u]f(u)$ and, for $\alpha\in\mathcal{H}_C$,
\[
W(\alpha,u)=E(v(Z_t,\alpha)^{\otimes 2}|U_t=u)f(u)\nuK,\qquad W^{(1)}(\alpha,u)=\frac{\nuKK}{\nuK}W(\alpha,u),
\]
which are the probability limits of $\overline{W}_n(\widetilde{\theta},u)$ and $\overline{W}_n^{(1)}(\widetilde{\theta},u)$ in $(\ref{Jn})$; at the population level the weight matrices depend on $\widetilde{\theta}$ only through $\widetilde{\alpha}$, because $\widetilde{\beta}^b(U_t-u)/b=O(b)$ in the kernel window. Let
\begin{equation}\label{J-pop}
J(h,\widetilde{\alpha},u)=\mu(h,u)^\tau W(\widetilde{\alpha},u)^{-1}\mu(h,u),\qquad g(\widetilde{\alpha},u)=\arg\min_{h\in\mathcal{H}_C}J(h,\widetilde{\alpha},u)
\end{equation}
denote the population local iterated GMM objective function and mapping for the level, and let $S(\alpha,u)=\partial\,\mathrm{vec}\,W(\alpha,u)/\partial\alpha^\tau$, which can be interpreted as a sensitivity measure of the weight matrix to the parameter values. For a function $A(h,w)$ and $\theta=[\alpha^\tau,\beta^\tau]^\tau$ let
\[
\dot{A}(\theta,u)=\frac{d}{dw}A(\alpha+\beta(w-u),w)\Big|_{w=u},\qquad \ddot{A}(\theta,u)=\frac{d^2}{dw^2}A(\alpha+\beta(w-u),w)\Big|_{w=u}
\]
denote the first and second derivatives of $A$ along the local linear path through $(\alpha,u)$ with slope $\beta$; for example $\dot{\mu}(\theta,u)=Q(\alpha,u)\beta+\partial\mu(\alpha,w)/\partial w|_{w=u}$. The pseudo-true value $\theta_\ast(u)=[\alpha_\ast(u)^\tau,\beta_\ast(u)^\tau]^\tau$ is defined by
\begin{align}
\alpha_\ast(u)&=g(\alpha_\ast(u),u), \label{fixed-pt}\\
0&=\muK\,Q(\alpha_\ast,u)^\tau W^{(1)}(\alpha_\ast,u)^{-1}\dot{\mu}(\theta_\ast,u)+\dot{Q}(\theta_\ast,u)^\tau W(\alpha_\ast,u)^{-1}\mu(\alpha_\ast,u), \label{slope-eq}
\end{align}
so that $\alpha_\ast(u)$ is the fixed point of the level map and $\beta_\ast(u)$ solves the slope equation given $\alpha_\ast(u)$. To see where $(\ref{slope-eq})$ comes from, fix the level at $\alpha_\ast$ and the weight argument at a bounded local linear path through $\alpha_\ast$, and expand the population version of $(\ref{Jn})$ in powers of $b$, omitting terms independent of the candidate slope $\beta$. Since $E\,\overline{m}_n=\mu+\frac{b^2}{2}\muK\ddot{\mu}+o(b^2)$ and $E\,\overline{m}_n^{(1)}=b\muK\dot{\mu}+O(b^3)$,
\[
J_b(\beta,u)=\mu(\alpha_\ast,u)^\tau W(\alpha_\ast,u)^{-1}\mu(\alpha_\ast,u)+b^2L(\beta,u)+o(b^2),
\]
where
\[
L(\beta,u)=\muK\,\mu(\alpha_\ast,u)^\tau W(\alpha_\ast,u)^{-1}\ddot{\mu}(\alpha_\ast,\beta,u)+\muK^2\,\dot{\mu}(\alpha_\ast,\beta,u)^\tau W^{(1)}(\alpha_\ast,u)^{-1}\dot{\mu}(\alpha_\ast,\beta,u).
\] 
The leading term does not depend on $\beta$, so the slope is determined by minimizing $L(\beta,u)$. Because $\partial\dot{\mu}/\partial\beta^\tau=Q$ and $\partial\ddot{\mu}/\partial\beta^\tau=2\dot{Q}$, the first order condition $\partial L(\beta,u)/\partial\beta=0$ is $(\ref{slope-eq})$ multiplied by $2\muK$, and the Hessian of $L(\beta,u)$ is $2\muK H_{\beta\beta}(u)$, with $H_{\beta\beta}(u)$ defined in $(\ref{Hbb})$; assumption \textbf{A10} below imposes positive curvature, so the stationary slope is a minimizer. The first term of $L(\beta,u)$ vanishes under correct specification. Under misspecification both terms matter, and in general $\beta_\ast(u)\neq h_\ast^\prime(u)$ (Proposition \ref{slope}). Proposition \ref{popprob} below shows that $(\ref{fixed-pt})$-$(\ref{slope-eq})$ are the limits, as $b\rightarrow0$, of the first order conditions of the population version of $(\ref{Jn})$. \\
Assume that:
\begin{description}
\item[\textbf{A1}] The process $\left \{ Z_{t}^{\tau },U_{t}\right \} _{t\in
\mathbb{Z}}^{\tau }$ is strictly stationary strong mixing with mixing
coefficient $\alpha_{\mathrm{mix}}(t)=O(t^{-d_{\mathrm{mix}}})$, where $%
d_{\mathrm{mix}} >\left( 2s-1\right) /\left( s-2\right) $ for some $s>2$,
\item[\textbf{A2}] (i) For each $\widetilde{\alpha}\in\mathcal{H}_C$ and $u\in\mathcal{U}$, $J(\cdot,\widetilde{\alpha},u)$ in $(\ref{J-pop})$ is uniquely minimized at $g(\widetilde{\alpha},u)\in int(\mathcal{H}_C)$; (ii) for each $u\in\mathcal{U}$, $(\ref{slope-eq})$ has a unique solution $\beta_\ast(u)\in int(\mathcal{H}_C^\prime)$,
\item[\textbf{A3}] $\mathcal{H}$ is the Sobolev ball of Section \ref{theM}, and $\mathcal{H}_C$, $\mathcal{H}_C^\prime$ and $\Theta_C$ are as in Proposition \ref{sobolev},
\item[\textbf{A4}] (i) $m(Z_t, h)$ is twice continuously differentiable in $h \in \mathcal{H}_C$; (ii) $W(\alpha,u)$ is continuously differentiable in $\alpha \in \mathcal{H}_C$, (iii) the functions $(h,w)\mapsto\mu(h,w)$, $(h,w)\mapsto Q(h,w)$ and $(\alpha,w)\mapsto W(\alpha,w)$ are three times continuously differentiable on $\mathcal{H}_C\times\mathcal{U}$, with derivatives bounded uniformly in $(h,w)\in\mathcal{H}_C\times\mathcal{U}$,
\item[\textbf{A5}] (i) There exists $s>2$ such that $E(\sup_{h \in \mathcal{H}_C} \Vert m(Z_t,h) \Vert ^s|U_t=u)f(u) \leq C_1$ and \\ $E(\sup_{h \in \mathcal{H}_c} \Vert m(Z_t,h)\Vert \Vert m(Z_{t+j},h) \Vert |U_t=u_1, U_{t+j}=u_2)f_j(u_1,u_2) \leq C_2$ uniformly in $u, u_1,u_2 \in \mathcal{U}$ and $j \geq 1$, (ii) the same bounds hold for $\partial m(Z_t,h) / \partial h^\tau$ and $\partial^2 m(Z_t,h)/ \partial h^\tau \partial h_{j}$ for $j=1,...,k$, (iii) the same bounds hold for $v(Z_t,\alpha)v(Z_t,\alpha)^\tau$ and $\partial v(Z_t,\alpha)/\partial\alpha^\tau$, uniformly in $\alpha\in\mathcal{H}_C$; (iv) for the local distribution and uniform theory, let $\mathcal{U}_1$ be a compact neighbourhood of $\mathcal{U}_0$ contained in the interior of $\mathcal{U}$, and let $\mathcal{H}_C^+$ be a compact neighbourhood of $\mathcal{H}_C$ on which the primitives below are defined. There is a nonnegative stationary envelope $G_t=G(Z_t,U_t)\geq1$ bounding the norms and Lipschitz constants in $h\in\mathcal{H}_C^+$ of the entries of
\[
\begin{gathered}
\mathcal P_t(h)=\bigg(m(Z_t,h),\frac{\partial m(Z_t,h)}{\partial h^\tau},
\frac{\partial^2m(Z_t,h)}{\partial h\partial h^\tau},\ v(Z_t,h),\\
\frac{\partial v(Z_t,h)}{\partial h^\tau},\ v(Z_t,h)^{\otimes2},
\frac{\partial\,\mathrm{vec}(v(Z_t,h)^{\otimes2})}{\partial h^\tau}\bigg).
\end{gathered}
\]
For the same $s>2$ as in \textbf{A1}, suppose
\[
\begin{gathered}
\sup_{w\in\mathcal{U}_1} E(G_t^s\mid U_t=w)f(w)<\infty,\\
\sup_{j\geq1;w_1,w_2\in\mathcal{U}_1} E(G_tG_{t+j}\mid U_t=w_1,U_{t+j}=w_2) f_j(w_1,w_2)<\infty.
\end{gathered}
\]
The conditional first moments and all pairwise conditional second cross moments of the entries of $\mathcal{P}_t(h)$ are continuous in $w$ on $\mathcal{U}_1$ for each $h\in\mathcal{H}_C$. Differentiability in \textbf{A4} is understood on a neighbourhood where the local linear paths are defined. This common envelope covers the pointwise joint CLT, the derivative kernel averages and mixed products in the scores.
\item[\textbf{A6}] (i) $\inf_{\alpha \in \mathcal{H}_C} \lambda_{\min} (W(\alpha,u)) > C$ for all $u \in \mathcal{U}$, (ii) for all $h \in \mathcal{H}_C$ and $u \in \mathcal{U}$, $Q(h,u)$ is continuous in $h$ with $\mathrm{rank}(Q(h,u))=k$,
\item[\textbf{A7}] (i) $f(u)$ is twice continuously differentiable, bounded, and bounded away from $0$ on $\mathcal{U}$, (ii) $f_j(u_1,u_2)$ is bounded uniformly for $j \geq 1$,(iii) $U_t$ has compact support $\mathcal{U}$, and $\mathcal{U}_0$ is a compact subset of the interior of $\mathcal{U}$,
\item[\textbf{A8}] (i) The kernel function $K(\cdot)$ is a bounded, nonnegative, symmetric Lipschitz density with compact support, say $[-1,1]$, and $\muK,\nuK,\nuKK>0$; (ii) the bandwidth $b$ satisfies $b \rightarrow 0$, $nb\rightarrow \infty$ and $\ln n/(n^{\epsilon} b)=o(1)$, where $\epsilon=(d_{\mathrm{mix}}(s-2)+1-2s)/(d_{\mathrm{mix}}(s-2)+2s-3)$; (iii) for the uniform results only, define $r_n=(\ln n/(nb))^{1/2}$ and $N_n=(r_nb)^{-2k}(r_nb^2)^{-1}$. There exists a deterministic $M_n\to\infty$ such that, with $m_n=\lfloor\sqrt{nb/\ln n}/M_n\rfloor$,
\[
b^{-1}M_n^{1-s}=o(r_n),\qquad m_n\to\infty,\qquad N_n\frac{n}{m_n}\alpha_{\mathrm{mix}}(m_n)\to0.
\]
\item[\textbf{A9}] (mild misspecification) the following uniform bound holds:
\[
 2\left(\mathcal{C}_1\mathcal{C}_2\sup_{u\in\mathcal{U}_0,\,\alpha\in\mathcal{H}_C}J(g(\alpha,u),\alpha,u)\right)^{1/2}<\mathcal{C}_3,\qquad \mathcal{C}_3>0,
\]
where
\begin{align*}
\mathcal{C}_1=&\sup_{u\in\mathcal{U}_0}\sup_{\alpha \in \mathcal{H}_C} \Vert Q(g(\alpha,u),u) ^\tau W(\alpha,u)^{-1} Q(g(\alpha,u),u) \Vert \\
\mathcal{C}_2=&\sup_{u\in\mathcal{U}_0}\sup_{\alpha \in \mathcal{H}_C} \Vert S(\alpha,u)^\tau (W(\alpha,u)^{-1} \otimes W(\alpha,u)^{-1})S(\alpha,u) \Vert \\
\mathcal{C}_3=&\inf_{u\in\mathcal{U}_0}\inf_{\alpha \in \mathcal{H}_C} \lambda_{\min} \left(\frac{ \partial ^2 J(h,\alpha,u) }{\partial h \partial h^\tau} \Big|_{h = g(\alpha,u)}\right),
\end{align*}
\item[\textbf{A10}] (i) For the matrices $H(u) \in \mathbb{R}^{k \times k}$ and $\Sigma(u) \in \mathbb{R}^{k \times k}$ defined in $(\ref{H-u})$ and $(\ref{Sigma-u})$ $ \lambda_{\min}(H(u)^\tau H(u)) \geq C$ and $ \lambda_{\min}(\Sigma(u)) \geq C$ uniformly in $u \in \mathcal{U}$; for $H_{\beta\beta}(u)$ and $\Sigma_{\beta\beta}(u)$ defined in $(\ref{Hbb})$, assume $\lambda_{\min}(H_{\beta\beta}(u))\geq C$ and $\lambda_{\min}(\Sigma_{\beta\beta}(u))\geq C$ uniformly in $u\in\mathcal{U}_0$; (ii) For the global sample contraction and its uniform consequences, with $a=g(\widetilde\alpha,u)$ and $\delta=W(\widetilde\alpha,u)^{-1}\mu(a,u)$, assume
\[
\inf_{\widetilde\alpha\in\mathcal H_C,\;u\in\mathcal U_0}
\lambda_{\min}\left(\muK Q(a,u)^\tau W^{(1)}(\widetilde\alpha,u)^{-1}Q(a,u)+(\delta^\tau\otimes I_k)R_Q(a,u)\right)>0,
\]
where $R_Q(a,u)=\partial\,\mathrm{vec}(Q(a,u)^\tau)/\partial a^\tau$. 
\end{description}
Assumption \textbf{A1} assumes a polynomial rate of decay for the strong mixing coefficient $\alpha_{\mathrm{mix}}(\cdot)$, which is stronger than the summability condition $ \sum_{j=1}^\infty \alpha_{\mathrm{mix}}(j)^{1-2/s} < \infty$ sufficient for the central limit theorem to apply see for example \citeasnoun[Ch 1]{Doukhan1994}, and is sufficient for the split-lag covariance argument; it guarantees $\epsilon>0$ in \textbf{A8}(ii). Assumption \textbf{A2} is a pointwise identification condition that defines the pseudo-true value $\theta_\ast$, which depends not only on the probability limit of the weight matrix, a fact first pointed out by \citeasnoun{Hall2003} for misspecified parametric estimating equations models, but also on the chosen evaluation point $u$, which is in stark contrast with the correctly specified case, where neither dependency is present. \textbf{A2}(i) is not innocuous under misspecification, because the population objective function can be flat in some directions. Assumption \textbf{A3} replaces the compactness assumption often made in the nonparametric and semiparametric estimation literature (see for example \citeasnoun{Wong1991}, \citeasnoun{Carrol1997}, \citeasnoun{Lewbel07} and more recently \citeasnoun{Bravo2022}); by Proposition \ref{sobolev} it implies that the parameter space is compact and that every $h\in\mathcal{H}$ is twice continuously differentiable. Assumption \textbf{A4}(i)-(ii) is a standard smoothness condition, see for example \citeasnoun{Cai2003}, \citeasnoun{Lewbel07} and \citeasnoun{Bravo2022}; \textbf{A4}(iii) is the condition that determines the order of the bias: under misspecification $\mu(h_\ast(w),w)\neq0$, so the bias cannot be obtained by expanding $h_\ast(U_t)$ around $u$ as in the correctly specified case, and is determined instead by the second derivatives of the conditional moments with respect to the conditioning variable at fixed $h$; Assumption \textbf{A5} is a standard dominance condition that is used to prove the uniform consistency of the LLIGMM estimator. Assumption \textbf{A6}(i) implies the nonsingularity of the population weight matrix uniformly in $h \in \mathcal{H}_C$ and $u \in \mathcal{U}$ whereas \textbf{A6}(ii) is a standard full rank assumption sufficient for the identification of the pseudo-true parameter, and it implies the nonsingularity of $Q(h,u)^\tau W(\alpha,u)^{-1} Q(h,u)$ uniformly in $h,\alpha \in \mathcal{H}_C$ and $u \in \mathcal{U}$. Assumptions \textbf{A7} and \textbf{A8} are standard in the nonparametric estimation literature, see for example \citeasnoun{Cai00b}; they are sufficient truncation and blocking conditions for the uniform kernel bound in Lemma \ref{ULLN1}; the pointwise CLT in Theorem \ref{normality} uses only (i)--(ii). For example, if $b\asymp n^{-1/4}$ or $n^{-1/5}$, $s=4$ and dependence is geometrically strong mixing, one may take $M_n=n^{1/4}$. Polynomial mixing is also permitted when its exponent is large enough for (iii).  Uniform stochastic rates additionally require \textbf{A8}(iii). Assumption \textbf{A9} is the local analog of Assumption 1.6 of \citeasnoun{Hansen2021} and defines the mild misspecification of the NPEE model as discussed in the Introduction. It holds trivially under correct specification, where $J(g(\alpha,u),\alpha,u)=0$. Unlike its parametric counterpart, \textbf{A9} must hold uniformly in $u\in\mathcal{U}_0$. Writing $\bar m(h,u)=E(m(Z_t,h)\mid U_t=u)$ and $V(\alpha,u)=E(v(Z_t,\alpha)^{\otimes2}\mid U_t=u)$ gives $J(h,\alpha,u)=f(u)\bar m(h,u)^\tau V(\alpha,u)^{-1}\bar m(h,u)/\nuK$. Thus the population map at fixed $u$ does not depend on the common multiplier $f(u)$, holding the conditional moments fixed. The density does affect the sufficient uniform bounds and the effective sample size. For the uniform stochastic bounds, \textbf{A8}(iii) separately controls the truncation error and the mixing remainder after a union bound over the covering grid. Finally, \textbf{A10}(i) implies that $H(u)$ and $\Sigma(u)$ are uniformly nonsingular; note that the positive definiteness of the symmetric slope block guarantees local minimization of the fixed-weight criterion, not merely identification of a stationary point, while \textbf{A10}(ii) supplies the curvature needed for global sample contraction; it implies positivity of the slope half-Hessian (up to the positive constant $\muK$) along the entire fixed-weight population profile, not only at the fixed point. In particular, (ii) follows from \textbf{A9} if $\muK\nuK/\nuKK\geq1$: the matrix in (ii) is the level half-Hessian plus $(\muK\nuK/\nuKK-1)Q^\tau W^{-1}Q$. For the Epanechnikov kernel, this ratio is $7/5$.

\begin{proposition}\label{popprob}
Let $J_b(\theta,\widetilde{\theta},u)=E(\overline{\mathbf{m}}_n(\theta,u))^\tau E(\overline{\mathbf{W}}_n(\widetilde{\theta},u))^{-1}E(\overline{\mathbf{m}}_n(\theta,u))$ denote the population version of $(\ref{Jn})$, with $\theta=[\alpha^\tau,b\beta^\tau]^\tau$, and let $\theta_b(u)=[\alpha_b(u)^\tau,b\beta_b(u)^\tau]^\tau$ denote a fixed point of $\widetilde{\theta}\mapsto\arg\min_{\theta}J_b(\theta,\widetilde{\theta},u)$. Under \textbf{A2}-\textbf{A4}, \textbf{A6}, \textbf{A7}, \textbf{A9} and \textbf{A10}, $\alpha_b(u)=\alpha_\ast(u)+b^2B_\alpha(u)+o(b^2)$, with $B_\alpha(u)$ defined in $(\ref{bias_a})$, and $\beta_b(u)=\beta_\ast(u)+O(b^2)$ uniformly in $u\in\mathcal{U}_0$, where $(\alpha_\ast,\beta_\ast)$ are defined in $(\ref{fixed-pt})$-$(\ref{slope-eq})$.
\end{proposition}

\begin{proposition}\label{slope}
Assume \textbf{A2}-\textbf{A4}, \textbf{A6}, \textbf{A7}(iii) and \textbf{A9}, with $u$ in the interior of $\mathcal{U}_0$. (i) If the model is correctly specified in a neighborhood of $u$, that is $\mu(h_0(w),w)=0$ for $w$ near $u$, then $\beta_\ast(u)=h_0^\prime(u)$. (ii) In general, $h_\ast$ is differentiable at $u$ and $h_\ast^\prime(u)$ solves
\begin{equation}\label{hstar-prime}
\begin{split}
&Q(\alpha_\ast,u)^\tau W(\alpha_\ast,u)^{-1}\dot{\mu}(\alpha_\ast,h_\ast^\prime(u),u)+\dot{Q}(\alpha_\ast,h_\ast^\prime(u),u)^\tau W(\alpha_\ast,u)^{-1}\mu(\alpha_\ast,u)\\
&\qquad+Q(\alpha_\ast,u)^\tau\,\dot{\mathcal{W}}(u)\,\mu(\alpha_\ast,u)=0,
\end{split}
\end{equation}
where $\dot{\mathcal{W}}(u)=d\,W(\alpha_\ast(w),w)^{-1}/dw|_{w=u}$. Hence $\beta_\ast(u)=h_\ast^\prime(u)$ whenever $\mu(\alpha_\ast(u),u)=0$, but not in general: $(\ref{slope-eq})$ and $(\ref{hstar-prime})$ differ by the factor $\muK\nuK/\nuKK$ multiplying the first term and by the term involving $\dot{\mathcal{W}}(u)$.
\end{proposition}
Proposition \ref{slope} shows that the LLIGMM slope estimates $\beta_\ast(u)$ coincides with the derivative of the pseudo-true function when the estimating equations hold at $u$, but need not coincide under misspecification. This matters for the interpretation of the estimated slope, and for the bias of the level estimator (Theorem \ref{normality}). 

\begin{theorem}\label{fixed}
Under assumptions \textbf{A2}-\textbf{A4}, \textbf{A6}, \textbf{A7}(iii) and \textbf{A9}
\[
\sup_{\alpha \in \mathcal{H}_C}\left \Vert \frac{\partial g(\alpha,u)}{\partial \alpha^\tau}\right \Vert < 1
\]
uniformly in $u \in \mathcal{U}_0$.
\end{theorem}

Theorem $\ref{fixed}$ implies that $g(\alpha,u)$ is a contraction mapping and therefore there exists a unique fixed point, $\alpha_\ast(u)$, uniformly in $u \in \mathcal{U}_0$; given $\alpha_\ast(u)$, $\beta_\ast(u)$ is then uniquely determined by \textbf{A2}(ii). This result is extremely important because without it the iteration $\theta_{(s)}= g(\theta_{(s-1)},u)$ might diverge, multiple fixed points might exist but could be unstable, meaning that a small perturbation to the starting point could lead to large changes in the limit of the sequence of iterations. The following corollary shows that the sample mapping inherits the contraction property, so that the iteration converges from any starting value.
\begin{corollary}\label{contr}
Under assumptions \textbf{A1}-\textbf{A10} (in particular \textbf{A8}(iii) and \textbf{A10}(ii)), there exist $\rho<1$ and $\eta>0$ such that, with probability approaching one, $\Vert g_n(\theta_1,u)-g_n(\theta_2,u)\Vert_\eta\leq\rho\Vert\theta_1-\theta_2\Vert_\eta$ for all $\theta_1,\theta_2\in\Theta_C$ and $u\in\mathcal{U}_0$, where $\Vert[a^\tau,c^\tau]^\tau\Vert_\eta=\Vert a\Vert+\eta\Vert c\Vert$. Hence the LLIGMM estimator $\widehat{\theta}$ exists and is unique with probability approaching one, and $\Vert\widehat{\theta}_{(s)}-\widehat{\theta}\Vert_\eta\leq\rho^s\Vert\widehat{\theta}_{(0)}-\widehat{\theta}\Vert_\eta$.
\end{corollary}
Next, we establish the uniform convergence rates of $\widehat{\alpha}$ and $\widehat{\beta}$.

\begin{theorem}\label{unif}
Under the assumptions of Corollary \ref{contr}, including \textbf{A8}(iii) and \textbf{A10}(ii), uniformly in $u \in \mathcal{U}_0$
\[
\Vert \widehat{\alpha}(u)-h_\ast(u) \Vert=O_p\left((\frac{\ln n}{nb})^{1/2}+b^2\right);
\]
if, in addition, $\ln n/(nb^3)=o(1)$,
\[
\Vert \widehat{\beta}(u)-\beta_\ast(u) \Vert =O_p\left((\frac{\ln n}{nb^3})^{1/2}+b^2\right).
\]
\end{theorem}
An interesting feature of this result is that misspecification does not change the uniform convergence rates of the estimator compared to the case of correctly specified NPEE models (see \citeasnoun{Bravo2022} for more details). The reason is that misspecification only introduces additional bias terms - see $(\ref{bias_a})$ below- which have the standard $b^2$ rate under assumptions \textbf{A4}(iii) and \textbf{A8}. Note, however, that by Proposition \ref{slope} the slope estimator converges to $\beta_\ast(u)$, which differs in general from $h_\ast^\prime(u)$.\\
\noindent Let $\delta_\ast(u)=W(\alpha_\ast,u)^{-1}\mu(\alpha_\ast,u)$, let all functions be evaluated at $\theta_\ast(u)$ (so that, for example, $Q(u)=Q(\alpha_\ast(u),u)$ and $\ddot{\mu}(u)=\ddot{\mu}(\theta_\ast(u),u)$), and define
\begin{align}
B_m(u)&=\frac{\muK}{2}\ddot{\mu}(u),\qquad B_Q(u)=\frac{\muK}{2}\ddot{Q}(u),\qquad B_W(u)=\frac{\nuKK}{2\nuK}\ddot{W}(u),\nonumber\\
B_s(u)&=\muK^2\,\dot{Q}(u)^\tau W^{(1)}(u)^{-1}\dot{\mu}(u),\nonumber\\
\mathrm{bias}_{\alpha}(u)&=Q(u)^\tau W(u)^{-1} B_m(u)+B_Q(u)^\tau\delta_\ast(u)-Q(u)^\tau W(u)^{-1}B_W(u)\delta_\ast(u)+B_s(u),\label{bias_a}\\
B_\alpha(u)&=-H(u)^{-1}\mathrm{bias}_\alpha(u),\nonumber\\
H(u)&=Q(u)^\tau W(u)^{-1}Q(u)+(\delta_\ast(u)^\tau\otimes I_k)R_Q(u)-Q(u)^\tau(\delta_\ast(u)^\tau\otimes W(u)^{-1})S(u),\label{H-u}\\
R_Q(u)&=\frac{\partial\,\mathrm{vec}(Q(\alpha,u)^\tau)}{\partial\alpha^\tau}\Big|_{\alpha=\alpha_\ast(u)},\nonumber\\
\Sigma(u)&=f(u)\Big\{\nuK E\left(a_t(u)^{\otimes 2}|U_t=u\right)-\int K^3(v)dv\,E\left(a_t(u)c_t(u)^\tau+c_t(u)a_t(u)^\tau|U_t=u\right)\nonumber\\
&\qquad\qquad+\int K^4(v)dv\,E\left(c_t(u)^{\otimes 2}|U_t=u\right)\Big\},\label{Sigma-u}
\end{align}
where
\[
\begin{aligned}a_t(u)&=Q(u)^\tau W(u)^{-1}m(Z_t,\alpha_\ast)+\left(\frac{\partial m(Z_t,\alpha_\ast)}{\partial h^\tau}\right)^\tau\delta_\ast(u),\\ c_t(u)&=Q(u)^\tau W(u)^{-1}v(Z_t,\alpha_\ast)v(Z_t,\alpha_\ast)^\tau\delta_\ast(u).\end{aligned}
\] The score $a_t(u)K_t$ combines sampling variation in $\overline{m}_n$ and $\overline{Q}_n$, while $c_t(u)K_t^2$ accounts for the estimated weight matrix $\overline{W}_n$; the three terms of $\Sigma(u)$ are the two score variances and their cross-covariance. For the slope, let
\begin{align}
H_{\beta\beta}(u)&=\muK\,Q(u)^\tau W^{(1)}(u)^{-1}Q(u)+(\delta_\ast(u)^\tau\otimes I_k)R_Q(u),\nonumber\\
\Sigma_{\beta\beta}(u)&=\frac{\nuKK f(u)}{\muK^2}E\left(e_t(u)^{\otimes 2}|U_t=u\right),\label{Hbb}
\end{align}
where
\[
e_t(u)=\left(\frac{\partial m(Z_t,\alpha_\ast)}{\partial h^\tau}\right)^\tau\delta_\ast(u)+\muK\,Q(u)^\tau W^{(1)}(u)^{-1}m(Z_t,\alpha_\ast),
\]
and $\Omega_{\beta\beta}(u)=H_{\beta\beta}(u)^{-1}\Sigma_{\beta\beta}(u)H_{\beta\beta}(u)^{-1\tau}$. The estimated weight matrices do not contribute to $\Sigma_{\beta\beta}(u)$, because in the slope first order conditions they multiply terms of order $O(b)$. The following theorem establishes the asymptotic normality of the LLIGMM estimator:
\begin{theorem}\label{normality}
Under assumptions \textbf{A1}-\textbf{A7}, \textbf{A8}(i)--(ii), \textbf{A9} and \textbf{A10}(i), including \textbf{A5}(iv), suppose that $nb^5=O(1)$ and $nb^3\rightarrow\infty$. At each fixed $u\in\mathcal{U}_0$ a locally unique interior LLIGMM fixed point exists with probability approaching one, and
\[
(nb)^{1/2}(\widehat{\alpha}(u)-h_\ast(u) -b^2 B_\alpha(u)) \overset{d}{\rightarrow}N(0,\Omega_{\alpha \alpha}(u)),
\]
where $\Omega_{\alpha \alpha}(u)=H(u)^{-1} \Sigma(u) H(u)^{-1 \tau}$. Moreover 
\[
(nb^3)^{1/2}(\widehat{\beta}(u)-\beta_\ast(u))\overset{d}{\rightarrow}N(0,\Omega_{\beta\beta}(u)),
\]
with $\Omega_{\beta\beta}(u)$ defined after $(\ref{Hbb})$, and the two limits are independent.
\end{theorem}
Because the off-diagonal derivatives of the fixed-point score in the scaled coordinates $(\alpha,\beta^b)$ are $o_p(1)$ and the slope and level have the same rate in these coordinates, the first-order distribution of $\widehat{\alpha}$ does not depend on that of $\widehat{\beta}$. The slope estimator converges at the slower rate $(nb^3)^{1/2}$; its bias is $O(b^2)$ (Proposition \ref{popprob}) and is asymptotically negligible because $nb^7\rightarrow 0$ when $nb^5=O(1)$. The level and slope estimators are asymptotically independent because the level first order conditions are even and the slope ones odd in $(U_t-u)/b$, so that their covariance is proportional to $\int vK(v)^2dv=\int vK(v)^3dv=0$.
\begin{remark}[Bias under misspecification]\label{bias-rem}
Under correct specification $\mu(h_0(w),w)=0$ for all $w$; since $h_0(w)=h_0(u)+h_0^\prime(u)(w-u)+h_0^{\prime\prime}(u)(w-u)^2/2+o((w-u)^2)$ and $\beta_\ast=h_0^\prime$ (Proposition \ref{slope}), differentiating twice gives $\ddot{\mu}(u)=-Q(u)h_0^{\prime\prime}(u)$, so that $B_m(u)=-(\muK/2)Q(u)h_0^{\prime\prime}(u)$, the familiar local linear bias, while $\delta_\ast=0$ and $\dot{\mu}(u)=0$ eliminate $B_Q$, $B_W$ and $B_s$; then $B_\alpha(u)=\muK h_0^{\prime\prime}(u)/2$. Under misspecification $\ddot{\mu}(u)$ is not proportional to $h_\ast^{\prime\prime}(u)$: the bias depends on the curvature of the conditional moments in the conditioning variable at fixed $h$, which is why \textbf{A4}(iii) replaces the smoothness of $h$.
\end{remark}
Theorem $\ref{normality}$ clearly illustrates the differences between correctly specified and misspecified NPEE models: first the asymptotic bias, albeit being of order $O(b^2)$, contains three additional terms, $B_Q(u)$, $B_W(u)$ and $B_s(u)$, and $B_m(u)$ differs from its correctly specified counterpart (Remark \ref{bias-rem}), which are direct consequence of the misspecification . Second, the matrix $H(u)$ contains the matrix $Q(u)^\tau W(u)^{-1}Q(u)$, which for $W(u)=E(m(Z_t,h(U_t))^{\otimes 2}|U_t=u)f(u) \int K^2(v) dv$, corresponds to the efficient asymptotic variance under correct specification, see for example \citeasnoun{Bravo2022}. The "closeness" of $H(u)$ to the efficient asymptotic variance depends on the degree of misspecification, the curvature of the estimating equations and the sensitivity of the weight matrix to the parameters, captured, by $\mu$, $R_Q$ and $S$, respectively. \\
\begin{remark}[Long run variance]\label{HAC}
Theorem \ref{normality} requires no long run (HAC) variance estimator, unlike the parametric GMM estimator considered by \citeasnoun{Hall2003}. Under \textbf{A1} and \textbf{A5}(iv), the split-lag covariance bound in the proof of Theorem \ref{normality} shows that the nonzero-lag covariances of the kernel-weighted scores, after normalization by $b$, sum to $o(1)$. The limiting variance is therefore determined by the one-observation conditional moments in $(\ref{Sigma-u})$ and $(\ref{Hbb})$. 
\end{remark}
Theorem \ref{normality} implies that the asymptotic integrated mean squared error of $\widehat{\alpha}$ with a weight function $w(u)$ on $\mathcal{U}_0$ is
\begin{equation}\label{AIMSE}
\mathrm{AIMSE}(\widehat{\alpha})=b^4\int\Vert B_\alpha(u)\Vert^2w(u)du+\frac{1}{nb}\int\mathrm{tr}\,\Omega_{\alpha\alpha}(u)w(u)du,
\end{equation}
so that the optimal bandwidth is
\[
b^\ast=\left(\frac{\int\mathrm{tr}\,\Omega_{\alpha\alpha}(u)w(u)du}{4\int\Vert B_\alpha(u)\Vert^2w(u)du}\right)^{1/5}n^{-1/5},
\]
that is $b^\ast\propto n^{-1/5}$ and $\widehat{\alpha}(u)$ converges at the rate $n^{-2/5}$. Section \ref{COMP} uses $(\ref{AIMSE})$ to construct a plug-in bandwidth selector. With $b\propto n^{-1/5}$, the pointwise condition $\ln n/(n^\epsilon b)=o(1)$ in \textbf{A8}(ii) holds if $\epsilon>1/5$, that is if $d_{\mathrm{mix}}>(3s-2)/(s-2)$ in \textbf{A1} (for example $d_{\mathrm{mix}}>5$ when $s=4$); with the undersmoothed bandwidth $b\propto n^{-1/4}$ it requires $d_{\mathrm{mix}}>(10s-7)/(3(s-2))$. The pointwise joint limit in Theorem \ref{normality} requires $nb^3\to\infty$; the stronger condition $\ln n/(nb^3)=o(1)$ is used for uniform slope convergence in Theorems \ref{unif} and \ref{Th5}. Both slope bandwidth conditions hold for these two bandwidth choices, and more generally for any $b\propto n^{-a}$ with $0<a<1/3$; the uniform results also require the separate mixing and truncation restrictions in \textbf{A8}(iii). \\
In order to make (pointwise) inferences about the pseudo-true values we need a consistent estimator for $\Omega_{\alpha \alpha}(u)$; assume that:
\begin{enumerate}
\item[\textbf{A11}] (i) $m(Z_t, h(u))$ is three times continuously differentiable in $h(u) \in \mathcal{H}_C$; (ii) $v(Z_t, \theta)$ is twice continuously differentiable in $\theta \in \mathcal{H}_C$, (iii) $E(\sup_{h \in \mathcal{H}_C} \Vert \partial^3 m(Z_t, h)/ \partial h^\tau \partial h_i \partial h_j^\prime \Vert |U_t=u)f(u)< C$ $(i,j=1,...,k)$, $E(\sup_{\theta \in \mathcal{H}_C} \Vert \partial ^2 v(Z_t, \theta) / \partial \theta_i \partial \theta_ j v(Z_t, \theta)^\tau \Vert |U_t=u)f(u) < C$ $(i,j=1,...,2k)$, \\ $ E(\sup_{\theta \in \mathcal{H}_C} \Vert \partial v(Z_t, \theta)/ \partial \theta^\tau (\partial v(Z_t, \theta)/ \partial \theta^\tau)^\tau |U_t=u)f(u) < C$;
(iv) for the uniform covariance estimation result, the bounds in \textbf{A5}(iv) hold with $G_t$ replaced by $G_t^2$, that is,
\[
\begin{gathered}
\sup_{w\in\mathcal U_1} E(G_t^{2s}\mid U_t=w)f(w)<\infty,\\
\sup_{j\geq1;w_1,w_2\in\mathcal U_1} E(G_t^2G_{t+j}^2\mid U_t=w_1,U_{t+j}=w_2)f_j(w_1,w_2)<\infty.
\end{gathered}
\]
This sufficient condition ensures valid uniform bounds for all products of the score primitives, including the fourth-order terms when $v=m$. The uniform cross-moment continuity follows from the conditional cross-moment continuity specified in \textbf{A5}(iv) and the common Lipschitz envelope.
\end{enumerate}
let $\overline{\Omega}_n(\widehat{\theta},u)=\overline{H}_n(\widehat{\theta},u)^{-1} \overline{ \Sigma}_n(\widehat{\theta},u) \overline{H}_n(\widehat{\theta},u)^{-1 \tau}$, denote the sample analog of $\Omega_{\alpha\alpha}(u)$, where
\begin{align*}
\overline{H}_n(\widehat{\theta},u)&=\overline{Q}_n^\tau\overline{W}_n^{-1}\overline{Q}_n+(\widehat{\delta}_n^\tau\otimes I_k)\overline{R}_{Qn}-\overline{Q}_n^\tau(\widehat{\delta}_n^\tau\otimes\overline{W}_n^{-1})\overline{S}_n,\qquad \widehat{\delta}_n=\overline{W}_n^{-1}\overline{m}_n,\\
\overline{\Sigma}_n(\widehat{\theta},u)&=\frac{1}{nb}\sum_{t=1}^n\left(\widehat{a}_tK_t-\widehat{c}_tK_t^2\right)^{\otimes 2},
\end{align*}
all quantities are evaluated at $(\widehat{\theta},u)$, $\overline{R}_{Qn}$ and $\overline{S}_n$ are the derivatives of $\mathrm{vec}(\overline{Q}_n^\tau)$ and $\mathrm{vec}(\overline{W}_n)$ with respect to $\alpha^\tau$, and $\widehat{a}_t$, $\widehat{c}_t$ are $a_t(u)$, $c_t(u)$ in $(\ref{Sigma-u})$ with population quantities replaced by sample ones; the next theorem establishes the uniform consistency of $\overline{\Omega }_n(\widehat{\theta},u)$.
\begin{theorem}\label{asy-var}
Under the assumptions of Corollary \ref{contr} and \textbf{A11}, including \textbf{A11}(iv),
\[
\Vert \overline{\Omega}_n(\widehat{\theta},u) - \Omega_{\alpha\alpha}(u) \Vert=o_p(1)
\]
uniformly in $u \in \mathcal{U}_0$.
\end{theorem}
The slope variance $\Omega_{\beta\beta}(u)$ is estimated analogously by $\overline{H}_{\beta\beta,n}^{-1}\overline{\Sigma}_{\beta\beta,n}\overline{H}_{\beta\beta,n}^{-1\tau}$, where $\overline H_{\beta\beta,n}=\muK\overline Q_n^\tau(\overline W_n^{(1)})^{-1}\overline Q_n+(\widehat\delta_n^\tau\otimes I_k)\overline R_{Qn}$, with $\overline{\Sigma}_{\beta\beta,n}=(nb)^{-1}\muK^{-2}\sum_t\widehat{e}_t^{\otimes 2}((U_t-u)/b)^2K_t^2$, and its uniform consistency follows from the same arguments when, in addition, $\ln n/(nb^3)=o(1)$. Note that $\overline{\Sigma}_n$ involves fourth order sample moments of the moment functions (through $\widehat{c}_t$), so that its finite sample precision depends on the tails of $m(Z_t,\theta)$; with heavy-tailed data, such as asset returns, robust standard errors should therefore be interpreted with some caution.
Given Theorem \ref{asy-var}, it is easy to show that
\[
\overline{\Omega}_{n \; \alpha \alpha}(\widehat{\theta},u) ^{-1/2} (nb)^{1/2}(\widehat{\alpha}-h_\ast (u) -b^2 B_\alpha(u)) \overset{d}{\rightarrow}N(0,I_k),
\]
from which conventional $t$ and Wald statistics have asymptotic standard distributions, as the following proposition shows; let $\mathrm{s.e.}(\widehat{h}(u)_{j})=(\overline{\Omega}_{n \;\alpha \alpha}(\widehat{\theta},u)_{jj}/(nb))^{1/2}$ $(j=1,...,k)$ denote the standard error of the $j$-th element of $\widehat{h}(u)$, let $L$ denote a $p \times k$ matrix of constants with $p \leq k$, and consider the set of linear restrictions $H_0: Lh_\ast(u)=r(u)$ for a known $p$-vector $r(u)$
\begin{proposition}\label{inference}
Under assumptions \textbf{A1}-\textbf{A11}, $nb^3\rightarrow\infty$, the undersmoothing condition $nb^{5} \rightarrow 0$, and $\rank(L)=p$, under $H_0$
\begin{align*}
t_j(u)&=\frac{\widehat{h}(u)_j-h_\ast(u)_j}{\mathrm{s.e.}(\widehat{h}(u)_{j})} \overset{d}{\rightarrow} N(0,1) \\
W(u)&=(nb)(L \widehat{h}(u)-r(u))^\tau(L \overline{\Omega}_{n \;\alpha \alpha}(\widehat{\theta},u) L^\tau)^{-1} (L \widehat{h}(u)-r(u)) \overset{d}{\rightarrow} \chi^2(p).
\end{align*}
\end{proposition}
In practice the undersmoothed bandwidth $\widehat{b}_{us}=\widehat{b}\,n^{-1/20}$ of Section \ref{COMP} can be used, which changes the rate $n^{-1/5}$ into $n^{-1/4}$ so that $nb^5\rightarrow0$; undersmoothing avoids estimating the bias and gives confidence intervals with more accurate coverage than direct bias estimation.
\begin{remark}[Conventional versus robust variance]\label{conv-rob}
With the efficient weight matrix, the conventional variance is $(Q^\tau W^{-1}Q)^{-1}$. This is valid under correct specification, when $\mu(h_\ast(u),u)=0$ and $\delta_\ast(u)=0$. Under misspecification, it is not generally valid; $\Omega_{\alpha\alpha}(u)$ accounts for the additional terms and reduces to the conventional variance under correct specification. As in \citeasnoun{Hansen2021}, inference based on the conventional variance is distorted under misspecification, so $\overline{\Omega}_{n\,\alpha\alpha}(\widehat{\theta},u)$ should be used.
\end{remark}
\subsubsection*{Centering, pseudo-true values and the failure of exact invariance}
We next analyze the effect of centering the two kernel weight matrices in $(\ref{centering})$. The distinction between exact invariance of the estimators, equality of their pseudo-true values, and first-order asymptotic equivalence is central to the comparison with \citeasnoun{Hansen2021}.

Let $A(a,u)=E(v(Z_t,a)\mid U_t=u)f(u)$ and $V_0(a,u)=A(a,u)/f(u)$. For $j=0,1$, write $x_t=(U_t-u)/b$ and define
\[
\kappa_j=\frac1{nb}\sum_t x_t^{2j}K_t^2,\qquad
\varpi_j(\theta)=\frac1{nb}\sum_t v_t(\theta)x_t^{2j}K_t^2.
\]
We use the shorthand $\overline W_j=\overline W_n^{(j)}$, $\overline m_j=\overline m_n^{(j)}$, where superscript $(0)$ denotes the first block. The centered weight is
$\overline W_j^c=\overline W_j-\varpi_j\varpi_j^\tau/\kappa_j$; $J_n^c$ and $g_n^c$ are the criterion and iteration map obtained by replacing both blocks in $(\ref{Jn})$ and $(\ref{map})$. Their limiting weights are
\[
\begin{aligned}
 W^c(a,u)&=W(a,u)-\nuK A(a,u)A(a,u)^\tau/f(u)\\
 &=\nuK f(u)\Var(v(Z_t,a)\mid U_t=u),\\
 W^{(1)c}(a,u)&=(\nuKK/\nuK)W^c(a,u).
\end{aligned}
\]
The limiting level criterion and map $J^c,g^c$ are defined as in $(\ref{J-pop})$, using $W^c$. The centered targets $(\alpha_\ast^c,\beta_\ast^c)$ are defined by $(\ref{fixed-pt})$--$(\ref{slope-eq})$ with $g,W,W^{(1)}$ replaced by $g^c,W^c,W^{(1)c}$. In particular, the slope target is determined by the second block and the curvature of the first block, and is not imposed to equal $\beta_\ast$.

\noindent\textbf{A12 (centered weights).} (i) $A(a,u)$ is three times continuously differentiable, with uniformly bounded derivatives on the same neighbourhood as in \textbf{A4}(iii). The centered matrix $W^c$ is uniformly positive definite, i.e. satisfies \textbf{A6}(i) with $W^c$ replacing $W$. (ii) The centered analogues of \textbf{A2}, \textbf{A9} and \textbf{A10}(i) hold with the centered limiting criterion, map, targets, weight and score matrices defined here. (iii) For global sample contraction and the uniform results, the centered analogue of \textbf{A10}(ii) also holds. As for the uncentered criterion, (iii) follows from centered \textbf{A9} when $\muK\nuK/\nuKK\geq1$, which includes the Epanechnikov kernel. These assumptions are additional to the uncentered conditions: nonsingularity of an uncentered second moment does not imply nonsingularity of a covariance, and the uncentered contraction bound does not automatically imply its centered counterpart. For $v=m$, the smoothness condition on $A=\mu$ is already contained in \textbf{A4}(iii). By the proof of Theorem \ref{fixed} applied to $J^c$, centered \textbf{A2} and \textbf{A9} imply that $g^c$ is a contraction with a unique population fixed point.

For the centered analogues of $(\ref{bias_a})$--$(\ref{Hbb})$, evaluate every population function along $(\alpha_\ast^c,\beta_\ast^c)$, and replace $W,W^{(1)},\delta_\ast,S$ by $W^c,W^{(1)c},\delta_\ast^c=(W^c)^{-1}\mu$, and $S^c=\partial\,\mathrm{vec}(W^c)/\partial a^\tau$. Explicitly, with $K_{ll}$ the commutation matrix,
\[
S^c=S-\frac{\nuK}{f}(I_{l^2}+K_{ll})(A\otimes I_l)
\frac{\partial A}{\partial a^\tau}.
\]
In the level bias replace $B_W$ by
\begin{equation}\label{BW-centered}
B_W^c=\frac{\nuKK}{2\nuK}\ddot W-
\frac{\nuKK}{2}\left[
\frac{\ddot A A^\tau+A\ddot A^\tau}{f}
-\frac{AA^\tau f''}{f^2}\right].
\end{equation}
All dotted quantities here use the centered pseudo-true slope. Equivalently, $B_W^c=(\nuKK/(2\nuK))\ddot W^c+\nuKK f\dot V_0\dot V_0^\tau$: the bias comes from centering within the local window, not simply from smoothing the pointwise conditional covariance. Thus $B_\alpha^c=-(H^c)^{-1}\mathrm{bias}_\alpha^c$, with the formulas in $(\ref{bias_a})$ including $B_s$ evaluated at the centered target. The numerical values of $B_m,B_Q,B_s$ can also change because the centered pseudo-true slope can differ.

For the stochastic terms, put $v_t^c=v(Z_t,\alpha_\ast^c)-V_0(\alpha_\ast^c,u)$ and define the centered scores
\begin{align*}
a_t^c&=Q^\tau (W^c)^{-1}m(Z_t,\alpha_\ast^c)+D_t(\alpha_\ast^c)^\tau\delta_\ast^c,\\
c_t^c&=Q^\tau(W^c)^{-1}v_t^c(v_t^c)^\tau\delta_\ast^c,\\
e_t^c&=D_t(\alpha_\ast^c)^\tau\delta_\ast^c+
\muK Q^\tau(W^{(1)c})^{-1}m(Z_t,\alpha_\ast^c),
\end{align*}
where $D_t(a)=\partial m(Z_t,a)/\partial a^\tau$. The moment functions in $a_t^c$ and $e_t^c$ are not centered. Define $\Sigma^c,\Sigma_{\beta\beta}^c$ by $(\ref{Sigma-u})$ and $(\ref{Hbb})$ with these scores and let $\Omega_{\alpha\alpha}^c=(H^c)^{-1}\Sigma^c(H^c)^{-1\tau}$ and $\Omega_{\beta\beta}^c=(H_{\beta\beta}^c)^{-1}\Sigma_{\beta\beta}^c(H_{\beta\beta}^c)^{-1\tau}$.

\begin{proposition}\label{invariance}
(i) (Finite-sample identity.) At a fixed $u$, suppose the two weight blocks and their centered analogues at the fixed argument $\theta'$ are positive definite, and $\kappa_j>0$. Define
\[
d_j(\theta')=\kappa_j-\varpi_j(\theta')^\tau\overline W_j(\theta')^{-1}\varpi_j(\theta'),\quad
\delta_j(\theta,\theta')=\overline m_j(\theta)^\tau\overline W_j(\theta')^{-1}\varpi_j(\theta').
\]
Then $d_j(\theta')>0$ and
\[
J_n^c(\theta,\theta',u)=J_n(\theta,\theta',u)+
\sum_{j=0}^1\frac{\delta_j(\theta,\theta')^2}{d_j(\theta')}.
\]
If $\delta_j=0$ for both blocks at a minimizer of $J_n(\cdot,\theta',u)$, that minimizer also minimizes $J_n^c(\cdot,\theta',u)$. At an interior common fixed point $\widehat\theta=\widehat\theta^c$, necessarily
\begin{equation}\label{dg}
\sum_{j=0}^1\frac{\delta_j(\widehat\theta,\widehat\theta)
\Gamma_j(\widehat\theta,\widehat\theta)}{d_j(\widehat\theta)}=0,
\qquad
\Gamma_j(\theta,\theta')=\frac{\partial\delta_j(\theta,\theta')}{\partial\theta}.
\end{equation}
Conversely this condition at an interior uncentered fixed point is sufficient if the centered fixed criterion there is convex in the minimizing argument and the centered fixed point is unique (e.g., convexity holds for linear $m$). The condition is not an automatic consequence of the uncentered first order conditions.

(ii) (Population targets.) Suppose $v=m$ and the identification and contraction conditions of Theorem \ref{fixed} and \textbf{A12}(i)--(ii) hold. Let
\[
q(a,u)=1-\nuK J(a,a,u)/f(u)>0.
\]
Then
\begin{equation}\label{same-level}
W^c(a,u)^{-1}\mu(a,u)=W(a,u)^{-1}\mu(a,u)/q(a,u),
\qquad \alpha_\ast^c(u)=\alpha_\ast(u).
\end{equation}
At this common level put $q=q(\alpha_\ast,u)$ and $\delta=\delta_\ast$. The slope difference satisfies the exact population identity
\begin{equation}\label{centered-slope-gap}
\beta_\ast^c-\beta_\ast=-(q^{-1}-1)
(H_{\beta\beta}^c)^{-1}\dot Q(\alpha_\ast,\beta_\ast,u)^\tau\delta.
\end{equation}
In particular, correct specification at $u$ implies equality of both targets; under misspecification equality of slopes requires the right-hand side to vanish. If $m$ is affine in the level argument, $R_Q=0$, so $H_{\beta\beta}^c=H_{\beta\beta}$ at the common level and $\dot Q=\partial Q/\partial u$. The change in slope then comes entirely from the rescaling of the term $(\partial Q/\partial u)^\tau\delta$.

(iii) (Paired asymptotic distribution.) In addition to (ii), assume the conditions of the pointwise part of Theorem \ref{Th5} and Theorem \ref{normality}, using the same sample and bandwidth for both estimators. Let $\mathcal J=J(\alpha_\ast,\alpha_\ast,u)$ and $L(x)=K(x)^2-\nuK K(x)$. At a fixed $u$,
\begin{equation}\label{centered-diff-clt}
\sqrt{nb}\big[\widehat\alpha^c-\widehat\alpha-
 b^2(B_\alpha^c-B_\alpha)\big]\overset d\longrightarrow N(0,V_\Delta),
\end{equation}
where
\[
V_\Delta=\frac{\mathcal J^2}{f(u)}\int L(x)^2dx\;
H^{-1}Q^\tau W^{-1}E(m_tm_t^\tau\mid U_t=u)W^{-1}QH^{-1\tau},
\]
with $m_t=m(Z_t,\alpha_\ast)$. This statement permits zero covariance in the correctly specified case. For the slopes,
\begin{equation}\label{centered-slope-clt}
\sqrt{nb^3}\big[(\widehat\beta^c-\widehat\beta)-
(\beta_\ast^c-\beta_\ast)\big]\overset d\longrightarrow N(0,V_{\Delta,\beta}),
\end{equation}
where, writing $z_t=(H_{\beta\beta}^c)^{-1}e_t^c-H_{\beta\beta}^{-1}e_t$,
\[
 V_{\Delta,\beta}=\frac{\nuKK f(u)}{\muK^2}E(z_tz_t^\tau\mid U_t=u).
\]
The two difference limits are jointly normal and independent.

(iv) (Correct specification.) Under (iii), if $\mu(\alpha_\ast,u)=0$, then $\sqrt{nb}(\widehat\alpha^c-\widehat\alpha)\to_p0$ and $\sqrt{nb^3}(\widehat\beta^c-\widehat\beta)\to_p0$, even if the moment restrictions fail elsewhere.

(v) (Misspecification.) Under (iii), if $\mu(\alpha_\ast,u)\ne0$ and $\int L^2>0$, then $V_\Delta$ is positive definite. Consequently the level gap is $O_p((nb)^{-1/2}+b^2)$ but is not $o_p((nb)^{-1/2})$; the centered and uncentered level estimators are not first-order equivalent despite their common pseudo-true level. Their slope gap can instead converge to the nonzero constant in $(\ref{centered-slope-gap})$.
\end{proposition}
The finite-sample contrast with \citeasnoun[Theorem 1]{Hansen2021} is particularly transparent with $v=m$: the empirical measure in the uncentered moment equations uses $K_t$ (or $x_t K_t$), while the centering uses $K_t^2$ (or $x_t^2K_t^2$). The estimating equations therefore do not impose $(\ref{dg})$. More importantly, $(\ref{centered-diff-clt})$ is a paired result: it accounts for the common sample and demonstrates failure of first-order equivalence, rather than inferring it from two marginal variance formulas. For the Epanechnikov kernel, $\nuK=3/5$ and $\int L^2=9/875$. Writing $j_\ast=\nuK\mathcal J/f(u)$ for normalized misspecification, the paired variance simplifies to
\begin{equation}\label{epan-gap}
V_\Delta=\frac{j_\ast^2}{21}\,H^{-1}Q^\tau W^{-1}QH^{-1\tau}.
\end{equation}
This makes the dependence of the level gap on the degree of misspecification explicit. It also provides a finite-sample diagnostic for the Monte Carlo design, without implying equality or a ranking of the two marginal variances. This population and distributional comparison is for the choice $v=m$; equality of level targets is not asserted for arbitrary $v$.

\begin{theorem}\label{Th5}
Under the pointwise assumptions of Theorem \ref{normality} and \textbf{A12}(i)--(ii), at a fixed $u\in\mathcal U_0$ a locally unique interior centered LLIGMM fixed point exists w.p.a.1, and
\[
\begin{bmatrix}
\sqrt{nb}(\widehat\alpha^c-\alpha_\ast^c-b^2 B_\alpha^c)\\
\sqrt{nb^3}(\widehat\beta^c-\beta_\ast^c)
\end{bmatrix}
\overset d\longrightarrow N\left(0,
\begin{bmatrix}\Omega_{\alpha\alpha}^c&0\\0&\Omega_{\beta\beta}^c\end{bmatrix}\right).
\]
If instead the assumptions of Corollary \ref{contr} and \textbf{A12}(i)--(iii) hold, its global sample contraction and uniqueness conclusion also holds for $g_n^c$. Uniformly in $u\in\mathcal U_0$, the centered level rate is $O_p(r_n+b^2)$ and, if $r_n/b=o(1)$, the centered slope rate is $O_p(r_n/b+b^2)$, where $r_n=(\ln n/(nb))^{1/2}$. Under the latter uniform contraction conditions and \textbf{A11}, including (iv), the centered plug-in sandwich estimators are uniformly consistent (with $r_n/b=o(1)$ additionally sufficient for uniform slope consistency).
\end{theorem}
For the centered plug-in estimators use the formulas preceding Theorem \ref{asy-var}, with both sample weights replaced by $\overline W_j^c$, and with $\overline S_n^c=\partial\,\mathrm{vec}(\overline W_0^c)/\partial\alpha^\tau$ (differentiate the centering correction as well). In the covariance term corresponding to $c_t^c$, use $v_t(\widehat\theta^c)-\varpi_0(\widehat\theta^c)/\kappa_0$. All quantities are evaluated at the centered estimate. The slope sandwich is obtained analogously from $e_t^c$ and $H_{\beta\beta}^c$. The paired variance in $(\ref{centered-diff-clt})$ can likewise be estimated by plugging in the uncentered level, its robust Jacobian and weight, the kernel integral, the normalized moment quadratic $\overline m_0^\tau\overline W_0^{-1}\overline m_0$, and a consistent estimate of $f$ and of the conditional second moment of $m_t$. Under undersmoothing, $nb^5\to0$, the bias correction in $(\ref{centered-diff-clt})$ becomes asymptotically negligible.

\begin{remark}[Local linear and higher-order polynomial approximations]\label{rem-localpoly}
Theorem \ref{fixed}, the existence of the pseudo-true level $h_\ast(u)$, the form of the robust variance, the invariance results and the test of Proposition \ref{specJ} do not depend on the local linear approximation, because they concern the population criterion at a given $u$, and they hold for any local estimator, including local constant GMM. The augmented estimating equations, the pseudo-true slope $\beta_\ast(u)$, the block diagonal structure of the weight matrix, the fact that the second block of $(\ref{gbar})$ affects the level estimator only through the bias term $B_s(u)$, and the asymptotic independence of the level and slope estimators depend instead on the local linear approximation, through $\int vK(v)^2dv=0$. Local constant GMM avoids the pseudo-true slope, but its bias contains the design term in $f^\prime(u)/f(u)$, which under misspecification interacts with the variation of $\mu(h_\ast(\cdot),\cdot)$ within the kernel window. For local polynomials of order $p\geq2$, augment the moment vector with powers of the scaled regressor up to order $p$. Existence, consistency, asymptotic normality and the form of the robust variance should carry over, and the pseudo-true coefficients of order $j\geq1$ would differ in general from the derivatives of $h_\ast$. However, the weight matrix is no longer block diagonal, because $\int v^2K(v)^2dv\neq0$, so that the contraction condition involves the level and the even order coefficients jointly; moreover, the part of the bias due to the variation of the weight matrix within the kernel window, $B_W(u)$, is not absorbed by a higher order polynomial in $h$, so that the usual reduction of the order of the bias from $b^2$ to $b^{p+1}$ is not guaranteed under misspecification. A formal treatment is left for future research.
\end{remark}

\paragraph{Estimated state variable.}
In many applications, including that of Section \ref{EA}, the conditioning variable is the probability integral transform $U_t=F(D_t)$ of an observed state $D_t$ with unknown continuous distribution function $F$. Then $U_t$ is uniform on $[0,1]$ and the natural feasible state is the empirical (rank) transform
\[
\widehat U_t=\widehat F_n(D_t)=\frac{1}{n+1}\sum_{s=1}^n 1(D_s\le D_t).
\]
Let $\widehat\theta^G(u)=(\widehat\alpha^G(u)^\tau,b\widehat\beta^G(u)^\tau)^\tau$ denote the LLIGMM fixed point computed with $\widehat U_t$ in place of $U_t$ in every kernel weight and in the local linear term, with the same bandwidth, and let $\widehat\theta^{cG}(u)$ be its centered counterpart. Assume:
\begin{enumerate}
\item[\textbf{A13}] (i) $U_t=F(D_t)$, where $F$ is continuous and strictly increasing on the support of $D_t$, and $\{Z_t^\tau,D_t\}$ satisfies \textbf{A1}; (ii) $K$ is Lipschitz on $\mathbb{R}$, and its derivative $K'$ is of bounded variation; (iii) for $\psi_t\in\{m(Z_t,\alpha_\ast),\,\partial m(Z_t,\alpha_\ast)/\partial h^\tau,\,v(Z_t,\alpha_\ast)^{\otimes2}\}$ the function $w\mapsto E(\psi_t\mid U_t=w)$ is continuously differentiable in a neighbourhood of $u$.
\end{enumerate}
\textbf{A13}(ii) holds for the Epanechnikov kernel, whose derivative has jumps at $\pm1$. Since $F$ is a measurable function of $D_t$, \textbf{A13}(i) implies that $U_t$ inherits the mixing properties of $D_t$.

\begin{proposition}\label{genU}
Suppose that $v=m$, that the assumptions of Theorem \ref{normality} and \textbf{A13} hold, and that $u\in\mathcal U_0$. Use the same deterministic bandwidth sequence for both estimators. Then a locally unique interior generated-state fixed point exists with probability approaching one, and
\[
(nb)^{1/2}\big(\widehat\alpha^G(u)-\widehat\alpha(u)\big)=o_p(1),\qquad (nb^3)^{1/2}\big(\widehat\beta^G(u)-\widehat\beta(u)\big)=o_p(1).
\]
If in addition the pointwise assumptions of Theorem \ref{Th5} hold, the corresponding generated-state centered fixed point exists and the same equivalences hold for the centered estimators. Consequently the pointwise limiting distributions of Theorems \ref{normality} and \ref{Th5} and the paired limits of Proposition \ref{invariance}(iii) are unaffected by estimating $F$. When the additional assumptions for the consistency of the corresponding oracle variance estimators hold (Theorems \ref{asy-var} and \ref{Th5}, including \textbf{A11}(iv) and the slope bandwidth condition for slope variances), the generated-state plug-in variance estimators are also consistent at $u$. Under the additional assumptions of Proposition \ref{specJ}, including $nb^5\to0$, the generated-state maximum statistic at a finite number of fixed points in $\mathcal U_0$ has the same null limiting distribution and is consistent against the same fixed alternatives.
\end{proposition}

\begin{remark}[Why the generated state is negligible under misspecification]\label{rem-genU2}
The proof distinguishes the conditional mean and innovation components of the perturbation of a marked kernel average. On a neighbourhood of width $O(b)$ around the evaluation point the empirical distribution function has error $O_p(n^{-1/2})$, so the direct kernel perturbation can be of order $O_p(n^{-1/2}b^{-1})$, which is larger than $(nb)^{-1/2}$. When the mark has a continuously differentiable conditional mean that vanishes at the evaluation point, the mean part is instead $O_p(n^{-1/2})$ and the innovation part is negligible by a dyadic chaining argument that does not require independence of the estimated state and the marks. In general the raw conditional moment is nonzero at the pseudo-true level, so its kernel average need not be first-order equivalent to the oracle average. The essential fact is that the three influence-score marks $a_t(u)$, $c_t(u)$ and $e_t(u)$ in (\ref{Sigma-u}) and (\ref{Hbb}) have zero conditional means at $u$ by the population fixed-point condition $Q(u)^\tau\delta_\ast(u)=0$. The corresponding identities hold at the centered target. Under correct specification the raw moment itself also has zero conditional mean at $u$, which is why the feasible specification test has the oracle null limit. Under fixed misspecification, consistency of the test instead follows from convergence of the feasible moment and weight averages to their population counterparts. The proposition is a pointwise result for a common bandwidth sequence, not a uniform-in-state or finite-sample assertion.
\end{remark}

\subsection{A test of correct specification}
Under mild misspecification the over identifying restrictions are violated at every $u$ where $\mu(h_\ast(u),u)\neq0$. A test of correct specification with closed form critical values can be based on the level block of the augmented estimating equations evaluated at the LLIGMM estimator with the efficient weight matrix ($v=m$). Let $u_1,\dots,u_M$ be points in the interior of $\mathcal{U}$ and
\[
\mathcal{J}_M=\max_{1\leq j\leq M}\,nb\,\overline{m}_n(\widehat{\theta},u_j)^\tau\,\overline{W}_n(\widehat{\theta},u_j)^{-1}\,\overline{m}_n(\widehat{\theta},u_j).
\]
\begin{proposition}\label{specJ}
Let $M$ be fixed, $v=m$ and let the $u_j$ be fixed distinct points in $\mathcal{U}_0$, so $|u_j-u_k|/b\rightarrow\infty$ for $j\neq k$. Under \textbf{A1}-\textbf{A11}, $nb^3\rightarrow\infty$ and $nb^5\rightarrow 0$: (i) if the model is correctly specified, $\Pr(\mathcal{J}_M\leq c)\rightarrow F_{\chi^2(l-k)}(c)^M$, so that the $\alpha$-level critical value is the $(1-\alpha)^{1/M}$ quantile of the $\chi^2(l-k)$ distribution and the $p$-value is $1-F_{\chi^2(l-k)}(\mathcal{J}_M)^M$; (ii) if $\mu(h_\ast(u_j),u_j)\neq0$ for some $j$, then $\mathcal{J}_M\overset{p}{\rightarrow}\infty$.
\end{proposition}
In practice the evaluation points should be more than $2b$ apart (so that the kernel windows do not overlap) and away from the boundary of $\mathcal{U}$, for example quantiles of $U_t$ between the 15th and the 85th percentiles, and the test should use the undersmoothed bandwidth of Section \ref{COMP}. Increasing $M$ increases the critical value but allows departures at more locations to be detected. With fixed $M$ the test is consistent against departures at one or more of the selected points, not against every alternative in Definition \ref{def-missp}. The slope estimator does not affect the limit distribution, so the degrees of freedom are $l-k$ rather than $2(l-k)$ (see the proof).

\paragraph{Constancy of the pseudo-true function.} The same asymptotic independence gives a test of whether the pseudo-true function changes with the state. Let $A$ be a $q\times k$ matrix of full row rank ($A=I_k$ for the whole level, or a row vector selecting one coefficient), let $\widehat{\boldsymbol\alpha}=(\widehat\alpha(u_1)^\tau,\dots,\widehat\alpha(u_M)^\tau)^\tau$, let $\Delta_A$ be the $q(M-1)\times kM$ matrix whose $j$-th block row is $(0,\dots,0,A,-A,0,\dots,0)$, with $A$ in block $j$ and $-A$ in block $j+1$, and let $\widehat V_M=\mathrm{blockdiag}\{\overline\Omega_n(\widehat\theta,u_j)\}_{j=1}^M/(nb)$. Define
\[
\mathcal W_M=(\Delta_A\widehat{\boldsymbol\alpha})^\tau(\Delta_A\widehat V_M\Delta_A^\tau)^{-1}\Delta_A\widehat{\boldsymbol\alpha}.
\]
\begin{proposition}\label{constancy}
Let $M$ be fixed and let the $u_j$ be fixed distinct points in $\mathcal{U}_0$. Under the assumptions of Theorems \ref{normality} and \ref{asy-var} and $nb^5\rightarrow0$: (i) if $Ah_\ast(u_1)=\dots=Ah_\ast(u_M)$, then $\mathcal W_M\overset{d}{\rightarrow}\chi^2(q(M-1))$; (ii) if $Ah_\ast(u_j)\neq Ah_\ast(u_{j'})$ for some $j,j'$, then $\mathcal W_M\overset{p}{\rightarrow}\infty$.
\end{proposition}
The hypothesis concerns the pseudo-true function and allows misspecification at every $u_j$, so the misspecification-robust variance must be used; the conventional variance is valid only under correct specification. Under misspecification a constant local pseudo-true function need not equal the parametric pseudo-true value, so constancy is tested with local estimates rather than against the parametric estimate. Under the conditions of Proposition \ref{genU} and the corresponding variance-consistency conditions, the same limits hold with the rank-transformed state.

\section{Computation and bandwidth selection}\label{COMP}
\subsection{Computation}
The LLIGMM estimator is computed on a grid $u_1<\dots<u_G$ in $\mathcal{U}_0$ as follows.
\begin{algorithm}\label{alg}
(i) At $u_1$, compute a starting value $\widehat{\theta}_{(0)}$ by local linear GMM with $\overline{\mathbf{W}}_n=I_{2l}$. (ii) Given $\widehat{\theta}_{(s-1)}$, form $\overline{\mathbf{W}}_n(\widehat{\theta}_{(s-1)},u_g)$ (centered or uncentered) and compute $\widehat{\theta}_{(s)}=g_n(\widehat{\theta}_{(s-1)},u_g)$ by Gauss-Newton or (box constrained) quasi-Newton over $\Theta_C$. (iii) Stop when $\Vert\widehat{\theta}_{(s)}-\widehat{\theta}_{(s-1)}\Vert<\mathrm{tol}$ and record the number of iterations; by Corollary \ref{contr} the error contracts geometrically, so a cap of about 50 iterations would suffice in general. (iv) At $u_g$, $g\geq2$, start both from $\widehat{\theta}(u_{g-1})$ and from the local linear GMM estimator at $u_g$, and, if the two iterations converge to different fixed points, keep the one with the smaller value of $J_n(\widehat{\theta},\widehat{\theta},u_g)$. (v) Flag $u_g$ if the iteration has not converged or $\widehat{\theta}(u_g)$ lies on the boundary of $\Theta_C$.
\end{algorithm}
Non-convergence at $u_g$ is also an informal diagnostic that the mild misspecification assumption \textbf{A9} fails at $u_g$. In the linear example of Section \ref{NPEEE} the iteration converged in all but 2 of the 144{,}000 estimations in the original simulation experiment, with a median of 13 iterations and about 3 milliseconds per grid point for $n=2000$.

\subsection{Bandwidth selection}
By $(\ref{AIMSE})$ the optimal bandwidth is proportional to $n^{-1/5}$. We consider three data driven selectors.
(i) Rule of thumb: $\widehat{b}_{rot}=C_K\,\mathrm{sd}(U_t)\,n^{-1/5}$, with the normal reference constant $C_K$ ($C_K=2.34$ for the Epanechnikov kernel).
(ii) Plug-in: given a pilot bandwidth $b_p$, estimate $B_\alpha(u)$ by $\widehat{B}_\alpha(u)=(\widehat{\alpha}_{2b_p}(u)-\widehat{\alpha}_{b_p}(u))/(3b_p^2)$, since the bias at $2b_p$ is four times that at $b_p$, and $\Omega_{\alpha\alpha}(u)$ by $\overline{\Omega}_{n\,\alpha\alpha}(\widehat{\theta},u)$ at $b_p$; minimizing the estimated AIMSE over a grid gives $\widehat{b}_{pi}=\{\sum_g\mathrm{tr}\,\overline{\Omega}_{n\,\alpha\alpha}(u_g)/(4n\sum_g\Vert\widehat{B}_\alpha(u_g)\Vert^2)\}^{1/5}$. This avoids estimating $B_m$, $B_Q$, $B_W$ and $B_s$ directly.
(iii) Sample splitting \cite{Yao1998}: the first $n_1=0.7n$ observations are used to estimate $\widehat{\theta}_b(u_g)$ for each $b$ in a grid $\{c\,C_K\mathrm{sd}(U_t)n_1^{-1/5}:c=0.4,0.6,\dots,1.6\}$, and the remaining observations to evaluate the out of sample criterion $CV(b)=(n-n_1)^{-1}\sum_{t>n_1}m(Z_t,\widehat{\alpha}_b(U_t))^\tau\widehat{\Sigma}_0^{-1}m(Z_t,\widehat{\alpha}_b(U_t))$, where $\widehat{\alpha}_b(U_t)$ is obtained by linear interpolation over the grid and $\widehat{\Sigma}_0$ is a fixed standardization from a pilot fit; the selected bandwidth is $\widehat{b}=\widehat{b}_{n_1}(n_1/n)^{1/5}$. A gap of $\ell$ observations between the two subsamples can be left out to reduce the effect of dependence, as in the leave-$(2\ell+1)$-out method of \citeasnoun{Hart1990} and \citeasnoun{Hardle1992}.
For inference we use the undersmoothed bandwidth $\widehat{b}_{us}=\widehat{b}\,n^{-1/20}$, which changes the rate $n^{-1/5}$ into $n^{-1/4}$, so that $n\widehat{b}_{us}^5\rightarrow0$.

\section{Monte Carlo evidence}\label{MC}
In this section we consider a misspecified linear NPEE model, which is designed in a way that it is possible to analytically calculate the population pseudo-true values, which is important because it makes the simulations used to illustrate the finite sample properties of the proposed estimator and test statistics meaningful, easy to interpret and evaluate.
\subsection{Linear NPEE with endogeneity}\label{NPEEE}
Consider the smooth coefficients model
\begin{align*}
Y_t &= h_{10}(U_t)+X_t h_{20}(U_t)+\varepsilon_t,\qquad X_t = \rho X_{t-1}+\zeta_t,\qquad U_t = \Phi(\gamma X_t+\nu_t),\\
\begin{bmatrix}\varepsilon_t\\\zeta_t\end{bmatrix}
&\overset{\rm iid}{\sim} N\!\left(\begin{bmatrix}0\\0\end{bmatrix},
\begin{bmatrix}\sigma_\varepsilon^2 & \sigma_{\varepsilon\zeta}\\
\sigma_{\varepsilon\zeta} & \sigma_\zeta^2\end{bmatrix}\right),
\end{align*}
where $\Phi$ is the standard normal CDF, $\nu_t\overset{\rm iid}{\sim}N(0,1)$ is independent of all other variables, $|\rho|<1$ and $\sigma_X^2=\mathrm{Var}(X_t)=\sigma_\zeta^2/(1-\rho^2)$. The estimating equations use the instruments $I_t=[1,X_t,X_t^2,X_{t-1},X_{t-1}^2]^\tau$,
\begin{equation}\label{mom1}
m(Z_t,h(U_t))=I_t\left(Y_t-h_1(U_t)-X_th_2(U_t)\right),
\end{equation}
so that $l=5$ and $k=2$; since $\mathrm{Cov}(\varepsilon_t,X_t)=\sigma_{\varepsilon\zeta}$, $X_t$ is endogenous when $\sigma_{\varepsilon\zeta}\neq0$. Because $\Phi$ is a strictly increasing function, conditioning on $U_t=u$ is equivalent to conditioning on $V_t=\gamma X_t+\nu_t=z$, with $z=\Phi^{-1}(u)$, and $(X_t,X_{t-1},\varepsilon_t,V_t)$ is jointly normal. Writing $\delta^\alpha=h_0(u)-\alpha$ for $\alpha=[\alpha_1,\alpha_2]^\tau$, the conditional moments are
\[
\begin{aligned}
\mu(\alpha,u)&=f(u)\left(A_{\mathrm{eff}}(u)\delta^\alpha-b(u)\right),\\
A_{\mathrm{eff}}(u)&=E(Z_t[1,X_t]|U_t=u),\qquad b(u)=-E(Z_t\varepsilon_t|U_t=u).
\end{aligned}
\]
where $f(u)=\phi(z/s_V)/(s_V\phi(z))$, $s_V^2=\gamma^2\sigma_X^2+1$, is the density of $U_t$. Appendix \ref{A1} shows that the entries of $A_{\mathrm{eff}}(u)$ and $b(u)$ are polynomials in $z$ whose coefficients depend on the five constants
\[
c_1=\tfrac{\gamma\sigma_{\varepsilon\zeta}}{\gamma^2\sigma_X^2+1},\;
c_2=\tfrac{\gamma\sigma_X^2}{\gamma^2\sigma_X^2+1},\;
c_3=\tfrac{\sigma_{\varepsilon\zeta}}{\gamma^2\sigma_X^2+1},\;
c_4=\tfrac{\gamma\rho\sigma_X^2}{\gamma^2\sigma_X^2+1},\;
c_5=\tfrac{\gamma^2\rho\sigma_X^2\sigma_{\varepsilon\zeta}}{\gamma^2\sigma_X^2+1}.
\]
\begin{proposition}\label{misspec}
Let $\sigma_{\varepsilon\zeta}\neq0$. If $\rho\neq0$, then $\rank(A_{\mathrm{eff}}(u))=2<3=\rank([A_{\mathrm{eff}}(u)\mid b(u)])$ for every $u\in(0,1)$, so that $\mu(\alpha,u)\neq0$ for all $\alpha$ and the model is misspecified at every $u$. If $\rho=0$, then $A_{\mathrm{eff}}(u)\delta^\alpha=b(u)$ has the solution $\delta^\alpha=[0,-\sigma_{\varepsilon\zeta}/\sigma_X^2]^\tau$ for every $u$.
\end{proposition}
When $\rho=0$ the lagged instruments are independent of $(\varepsilon_t,X_t,V_t)$ and the remaining ones cannot detect the endogeneity of $X_t$: the conditional moment restrictions hold, but at $h_{20}(u)+\sigma_{\varepsilon\zeta}/\sigma_X^2$ rather than at the structural value. The next proposition shows that the pseudo-true values have a simple closed form.
\begin{proposition}\label{ptrue-lin}
Under the identification and contraction assumptions of Theorem \ref{fixed} and \textbf{A12}(i)--(ii), let $\rho\sigma_{\varepsilon\zeta}\neq0$ and $v=m$, and let $\beta_X=\sigma_{\varepsilon\zeta}/\sigma_X^2$, $\sigma_\xi^2=\sigma_X^2(1-\rho^2)$, $\lambda=-\rho\sigma_{\varepsilon\zeta}/\sigma_\xi^2$ and $\sigma_\eta^2=\sigma_\varepsilon^2-\beta_X^2\sigma_X^2-\lambda^2\sigma_\xi^2$. For every $u\in(0,1)$:
\begin{description}
\item[$(\mathrm{i})$] $h_\ast(u)=h_\ast^c(u)=[h_{10}(u),\,h_{20}(u)+\beta_X]^\tau$, that is $\delta_\ast^\alpha(u)=[0,-\beta_X]^\tau$;
\item[$(\mathrm{ii})$] $\nuK J(h_\ast,h_\ast,u)/f(u)=j_\ast:=\lambda^2\sigma_\xi^2/(3\lambda^2\sigma_\xi^2+\sigma_\eta^2)<1/3$, and the corresponding value for the centered criterion is $j_\ast/(1-j_\ast)$.
\item[$(\mathrm{iii})$] Under the identification conditions for the level and slope targets in Proposition \ref{invariance}(ii), $Q_u^\tau\delta_\ast=0$, where $Q_u=\partial Q(h_\ast(u),w)/\partial w|_{w=u}$; consequently the centered and uncentered slopes coincide: $\beta_\ast^c(u)=\beta_\ast(u)$.
\end{description}
\end{proposition}
The pseudo-true level bias does not depend on $u$ or on $\gamma$ (it depends on the persistence through $\beta_X$ under the parameterization of the simulation): at $\delta^\alpha=[0,-\beta_X]^\tau$ the residual $\varepsilon_t-\beta_XX_t$ is independent of $(X_t,V_t)$, so that only the moment conditions involving $X_{t-1}$ are violated, and the efficient weight matrix makes them orthogonal to the columns of $A_{\mathrm{eff}}(u)$ (see the proof in Appendix \ref{A1}). The normalized criterion $j_\ast$, which measures the degree of misspecification, is also constant in $u$. The pseudo-true value depends on the weight matrix: with $\overline{W}_n=I_5$, for example, the level bias varies with $u$ (for $\rho=0.5$ and $\mathrm{Corr}(\varepsilon_t,\zeta_t)=0.5$ it is $[0.017,-0.345]^\tau$ at $u=0.25$ and $[0,-0.325]^\tau$ at $u=0.5$, against $[0,-0.433]^\tau$ for the efficient weight matrix). Finally, although $h_\ast^\prime(u)=h_0^\prime(u)$, the slope pseudo-true value $\beta_\ast(u)$ defined by $(\ref{slope-eq})$ differs from $h_\ast^\prime(u)$, in line with Proposition \ref{slope}: for example, for $\rho=r=0.9$ in the design below, $\beta_{1\ast}(0.5)=1.028$ whereas $h_{10}^\prime(0.5)=0.907$.

\paragraph{Design.} We set $\gamma=0.5$, $h_{10}(u)=\sin(\pi u/3)$, $h_{20}(u)=\cos(\pi u/4)$, $\sigma_\varepsilon^2=1$, $\sigma_\zeta^2=1-\rho^2$ and $\sigma_{\varepsilon\zeta}=r\sqrt{1-\rho^2}$, so that $\sigma_X^2=1$, $r=\mathrm{Corr}(\varepsilon_t,\zeta_t)$ and $\beta_X=\mathrm{Corr}(\varepsilon_t,X_t)=r\sqrt{1-\rho^2}$. We consider $r\in\{0,0.5,0.9\}$, where $r=0$ corresponds to correct specification, $\rho\in\{0.5,0.9\}$, $n\in\{500,2000\}$ and $1000$ replications (with $200$ burn-in observations for $X_t$). The LLIGMM estimators with the uncentered and centered efficient weight matrices ($v=m$) are computed with Algorithm \ref{alg} at $u\in\{0.25,0.5,0.75\}$, which lie between the 27th and the 73rd percentiles of $U_t$, with the Epanechnikov kernel. Point estimates use the rule of thumb bandwidth $\widehat{b}_{rot}$ of Section \ref{COMP} (on average $0.21$ for $n=500$ and $0.16$ for $n=2000$); confidence intervals, $t$ tests and the specification test of Proposition \ref{specJ} use $\widehat{b}_{us}=\widehat{b}_{rot}n^{-1/20}$. The results in Tables \ref{tab:lin1}, \ref{tab:lin2} and \ref{tab:lin3} are averaged over the three evaluation points, since by Proposition \ref{ptrue-lin} the pseudo-true bias does not depend on $u$ and the results vary little across $u$. The paired comparison of the centered and uncentered estimators in Tables \ref{tab:lin4}-\ref{tab:lin6} also uses $n=8000$, and $n=32000$ for $\rho=r=0.9$, because the slope estimators converge slowly; there all estimates and confidence intervals use $\widehat{b}_{us}$, the two estimators are computed from the same data with the same bandwidth in each replication, and Tables \ref{tab:lin4} and \ref{tab:lin6} report results at $u=0.5$; disaggregated results at all three points, and a table for the generated-state experiment below, are provided in the supplementary Monte Carlo tables. All code is available from the author upon request. Marginal summaries exclude unsuccessful fits for that estimator; paired summaries require both fits to be successful.

\paragraph{Results.} Table \ref{tab:lin1} reports the results for the uncentered estimator. The bias with respect to the pseudo-true value $h_\ast(u)$ is negligible and the Monte Carlo standard deviation is close to the asymptotic one implied by Theorem \ref{normality}, so the LLIGMM estimator is accurately described by its asymptotic distribution around $h_\ast(u)$, not $h_0(u)$. Confidence intervals based on the robust variance of Theorem \ref{asy-var} have coverage between 91\% and 95\% in all designs except the most misspecified one ($\rho=r=0.9$), where coverage is between 86\% and 91\% and improves with $n$. Intervals based on the conventional variance have similar coverage under correct specification but are increasingly undersized as misspecification increases, with coverage as low as 60\%, as predicted by Remark \ref{conv-rob}. The last columns of each block report the rejection rates of the $t$ test of the structural hypothesis $H_0:h_j(u)=h_{j0}(u)$: since $h_{1\ast}=h_{10}$, the test for $h_1$ has approximately correct size, whereas the test for $h_2$ rejects with probability approaching one, which is the power against $\beta_X$. A researcher who ignores misspecification would therefore reject the structural value of $h_{20}$, while correctly not rejecting that of $h_{10}$.

\[
\mathrm{Table \; \ref{tab:lin1}\;  approx.\;  here}
\]

Table \ref{tab:lin2} compares the uncentered and centered estimators. Under correct specification the standard deviation of their difference is below 1\% of the standard deviation of the estimators and decreases with $n$, in line with the first order equivalence in Proposition \ref{invariance}(iv). Under misspecification it is between 2\% and 18\% and decreases only slowly with $n$, which reflects the fact that the difference is of the same order as the sampling error (Proposition \ref{invariance}(v)). In this design, however, the effect on accuracy is negligible: the ratio of the root mean squared errors (with respect to $h_\ast$) is between $0.99$ and $1.01$ and the coverage of the centered intervals is very close to that of the uncentered ones. The specification test of Proposition \ref{specJ}, with $M=3$, is conservative under correct specification (rejection rates between 2\% and 4\% at the 5\% level) and has high power, which is 82\% for the least misspecified design with $n=500$ and 100\% otherwise. 
\[
\mathrm{Table \; \ref{tab:lin2}\;  approx.\;  here}
\]

\paragraph{Paired comparison of the centered and uncentered estimators.}
Proposition \ref{invariance}(iii)--(v) provides a direct comparison on the same simulated data. Under undersmoothing the level bias adjustment is asymptotically negligible, and the Epanechnikov paired covariance is given by $(\ref{epan-gap})$. For the affine moments in $(\ref{mom1})$, $H_{\beta\beta}^c=H_{\beta\beta}=\muK Q^\tau(W^{(1)})^{-1}Q$ and $(W^{(1)c})^{-1}$ and $(W^{(1)})^{-1}$ agree after premultiplication by $Q^\tau$ at the common level. Thus the slope covariance in Proposition \ref{invariance}(iii) reduces to
\[
V_{\Delta,\beta}=\frac{\nuKK f(u)}{\muK^2}
\left(\frac{j_\ast}{1-j_\ast}\right)^2
H_{\beta\beta}^{-1}E\left[D_t^\tau\delta_\ast\delta_\ast^\tau D_t\mid U_t=u\right]H_{\beta\beta}^{-1\tau},
\quad D_t=\frac{\partial m(Z_t,h_\ast(u))}{\partial h^\tau}.
\]
The two covariance matrices are zero under correct specification and positive definite under misspecification in this design: $D_t^\tau\delta_\ast$ is a nonzero constant multiple of $\xi_t[1,X_t]^\tau$, and $\xi_t$ is independent of $(X_t,U_t)$ with positive variance. The population quantities are computed by Gaussian quadrature of the conditional polynomial moments. The slope targets are obtained from $(\ref{slope-eq})$ and Proposition \ref{ptrue-lin}(iii); the resulting targets and paired standard deviations agree with the independent population calculations used to construct Tables \ref{tab:lin4}--\ref{tab:lin5} at their reported precision.

Table \ref{tab:lin4} reports the Monte Carlo standard deviations of the scaled paired differences relative to their population counterparts when $r>0$, and the standard deviations of the scaled differences when $r=0$. Under correct specification, across both values of $\rho$ and all three evaluation points, the scaled standard deviations fall from $0.008$--$0.015$ to $0.0008$--$0.0011$ for the levels and from $0.022$--$0.033$ to $0.0022$--$0.0031$ for the slopes as $n$ increases from $500$ to $8000$. Under misspecification, the MC-to-asymptotic SD ratios fall from $1.45$--$2.68$ at $n=500$ to $1.06$--$1.25$ at $n=8000$ for the levels, and from $1.45$--$3.42$ to $1.05$--$1.29$ for the slopes. For $n=32000$ (only $\rho=r=0.9$), the respective ranges are $1.00$--$1.10$ and $1.00$--$1.06$. These results support the paired asymptotic approximations, although relatively large samples are required, especially when $j_\ast$ is small. The differences are small relative to the marginal variability of the estimators: the level SDs differ by at most about $1.2\%$ across all designs, and centering increases the marginal slope SDs by up to $10\%$.

Table \ref{tab:lin5} reports the slope pseudo-true values. Under misspecification $\beta_{1\ast}(u)$ exceeds $h_{1\ast}^\prime(u)=h_{10}^\prime(u)$ by between $0.012$ and $0.152$, whereas $\beta_{2\ast}(u)=h_{2\ast}^\prime(u)$. Proposition \ref{slope} is therefore not an empty statement even in this simple design. However, by Proposition \ref{ptrue-lin}(iii), $Q_u^\tau\delta_\ast=0$ exactly, so the two slope pseudo-true values coincide. Differences in finite samples reflect sampling variation and potentially different smoothing biases, rather than a difference in limiting estimands. The general slope-target identity $(\ref{centered-slope-gap})$ permits different estimands in other designs.

\[
\mathrm{Tables \; \ref{tab:lin4}- \ref{tab:lin5} \; approx. \; here}
\]

\begin{figure}[htbp]
\centering
\resizebox{0.96\linewidth}{!}{%
\begingroup\setlength{\unitlength}{1pt}%
\begin{picture}(650,291)
\linethickness{0.5pt}
\color[gray]{0.87}
\qbezier(57,79.456)(181.5,79.456)(306,79.456)
\qbezier(57,187.157)(181.5,187.157)(306,187.157)
\qbezier(65,66)(65,159)(65,252)
\qbezier(181.5,66)(181.5,159)(181.5,252)
\qbezier(298,66)(298,159)(298,252)
\color[gray]{0}
\linethickness{0.7pt}
\qbezier(57,66)(181.5,66)(306,66)
\qbezier(57,66)(57,159)(57,252)
\qbezier(54,79.456)(55.5,79.456)(57,79.456)
\put(51,79.456){\makebox(0,0)[r]{\footnotesize $10^{-3}$}}
\qbezier(54,187.157)(55.5,187.157)(57,187.157)
\put(51,187.157){\makebox(0,0)[r]{\footnotesize $10^{-2}$}}
\color[gray]{0.93}\linethickness{0.4pt}\qbezier(57,111.877)(181.5,111.877)(306,111.877)\color[gray]{0}\linethickness{0.7pt}%
\qbezier(54,111.877)(55.5,111.877)(57,111.877)
\put(51,111.877){\makebox(0,0)[r]{\scriptsize $2\times10^{-3}$}}
\color[gray]{0.93}\linethickness{0.4pt}\qbezier(57,154.736)(181.5,154.736)(306,154.736)\color[gray]{0}\linethickness{0.7pt}%
\qbezier(54,154.736)(55.5,154.736)(57,154.736)
\put(51,154.736){\makebox(0,0)[r]{\scriptsize $5\times10^{-3}$}}
\color[gray]{0.93}\linethickness{0.4pt}\qbezier(57,219.578)(181.5,219.578)(306,219.578)\color[gray]{0}\linethickness{0.7pt}%
\qbezier(54,219.578)(55.5,219.578)(57,219.578)
\put(51,219.578){\makebox(0,0)[r]{\scriptsize $2\times10^{-2}$}}
\qbezier(65,66)(65,64.5)(65,63)
\put(65,53){\makebox(0,0){\footnotesize 500}}
\qbezier(181.5,66)(181.5,64.5)(181.5,63)
\put(181.5,53){\makebox(0,0){\footnotesize 2,000}}
\qbezier(298,66)(298,64.5)(298,63)
\put(298,53){\makebox(0,0){\footnotesize 8,000}}
\put(181.5,271){\makebox(0,0){\normalsize \textbf{Correct specification}}}
\put(181.5,35){\makebox(0,0){\small Sample size}}
\put(12,159){\makebox(0,0){\rotatebox{90}{\small Scaled MC SD}}}
\linethickness{0.5pt}
\color[gray]{0.87}
\qbezier(385,77.625)(510,77.625)(635,77.625)
\qbezier(385,100.875)(510,100.875)(635,100.875)
\qbezier(385,124.125)(510,124.125)(635,124.125)
\qbezier(385,147.375)(510,147.375)(635,147.375)
\qbezier(385,170.625)(510,170.625)(635,170.625)
\qbezier(385,193.875)(510,193.875)(635,193.875)
\qbezier(385,217.125)(510,217.125)(635,217.125)
\qbezier(385,240.375)(510,240.375)(635,240.375)
\qbezier(393,66)(393,159)(393,252)
\qbezier(471,66)(471,159)(471,252)
\qbezier(549,66)(549,159)(549,252)
\qbezier(627,66)(627,159)(627,252)
\color[gray]{0}
\linethickness{0.7pt}
\qbezier(385,66)(510,66)(635,66)
\qbezier(385,66)(385,159)(385,252)
\qbezier(382,77.625)(383.5,77.625)(385,77.625)
\put(379,77.625){\makebox(0,0)[r]{\footnotesize 1.0}}
\qbezier(382,100.875)(383.5,100.875)(385,100.875)
\put(379,100.875){\makebox(0,0)[r]{\footnotesize 1.2}}
\qbezier(382,124.125)(383.5,124.125)(385,124.125)
\put(379,124.125){\makebox(0,0)[r]{\footnotesize 1.4}}
\qbezier(382,147.375)(383.5,147.375)(385,147.375)
\put(379,147.375){\makebox(0,0)[r]{\footnotesize 1.6}}
\qbezier(382,170.625)(383.5,170.625)(385,170.625)
\put(379,170.625){\makebox(0,0)[r]{\footnotesize 1.8}}
\qbezier(382,193.875)(383.5,193.875)(385,193.875)
\put(379,193.875){\makebox(0,0)[r]{\footnotesize 2.0}}
\qbezier(382,217.125)(383.5,217.125)(385,217.125)
\put(379,217.125){\makebox(0,0)[r]{\footnotesize 2.2}}
\qbezier(382,240.375)(383.5,240.375)(385,240.375)
\put(379,240.375){\makebox(0,0)[r]{\footnotesize 2.4}}
\qbezier(393,66)(393,64.5)(393,63)
\put(393,53){\makebox(0,0){\footnotesize 500}}
\qbezier(471,66)(471,64.5)(471,63)
\put(471,53){\makebox(0,0){\footnotesize 2,000}}
\qbezier(549,66)(549,64.5)(549,63)
\put(549,53){\makebox(0,0){\footnotesize 8,000}}
\qbezier(627,66)(627,64.5)(627,63)
\put(627,53){\makebox(0,0){\footnotesize 32,000}}
\put(510,271){\makebox(0,0){\normalsize \textbf{Misspecification}}}
\put(510,35){\makebox(0,0){\small Sample size}}
\put(340,159){\makebox(0,0){\rotatebox{90}{\small MC SD / asymptotic SD}}}
\color[gray]{0}
\linethickness{0.65pt}
\qbezier(385,77.625)(385.6,77.625)(386.2,77.625)
\qbezier(388.5,77.625)(389.1,77.625)(389.7,77.625)
\qbezier(392,77.625)(392.6,77.625)(393.2,77.625)
\qbezier(395.5,77.625)(396.1,77.625)(396.7,77.625)
\qbezier(399,77.625)(399.6,77.625)(400.2,77.625)
\qbezier(402.5,77.625)(403.1,77.625)(403.7,77.625)
\qbezier(406,77.625)(406.6,77.625)(407.2,77.625)
\qbezier(409.5,77.625)(410.1,77.625)(410.7,77.625)
\qbezier(413,77.625)(413.6,77.625)(414.2,77.625)
\qbezier(416.5,77.625)(417.1,77.625)(417.7,77.625)
\qbezier(420,77.625)(420.6,77.625)(421.2,77.625)
\qbezier(423.5,77.625)(424.1,77.625)(424.7,77.625)
\qbezier(427,77.625)(427.6,77.625)(428.2,77.625)
\qbezier(430.5,77.625)(431.1,77.625)(431.7,77.625)
\qbezier(434,77.625)(434.6,77.625)(435.2,77.625)
\qbezier(437.5,77.625)(438.1,77.625)(438.7,77.625)
\qbezier(441,77.625)(441.6,77.625)(442.2,77.625)
\qbezier(444.5,77.625)(445.1,77.625)(445.7,77.625)
\qbezier(448,77.625)(448.6,77.625)(449.2,77.625)
\qbezier(451.5,77.625)(452.1,77.625)(452.7,77.625)
\qbezier(455,77.625)(455.6,77.625)(456.2,77.625)
\qbezier(458.5,77.625)(459.1,77.625)(459.7,77.625)
\qbezier(462,77.625)(462.6,77.625)(463.2,77.625)
\qbezier(465.5,77.625)(466.1,77.625)(466.7,77.625)
\qbezier(469,77.625)(469.6,77.625)(470.2,77.625)
\qbezier(472.5,77.625)(473.1,77.625)(473.7,77.625)
\qbezier(476,77.625)(476.6,77.625)(477.2,77.625)
\qbezier(479.5,77.625)(480.1,77.625)(480.7,77.625)
\qbezier(483,77.625)(483.6,77.625)(484.2,77.625)
\qbezier(486.5,77.625)(487.1,77.625)(487.7,77.625)
\qbezier(490,77.625)(490.6,77.625)(491.2,77.625)
\qbezier(493.5,77.625)(494.1,77.625)(494.7,77.625)
\qbezier(497,77.625)(497.6,77.625)(498.2,77.625)
\qbezier(500.5,77.625)(501.1,77.625)(501.7,77.625)
\qbezier(504,77.625)(504.6,77.625)(505.2,77.625)
\qbezier(507.5,77.625)(508.1,77.625)(508.7,77.625)
\qbezier(511,77.625)(511.6,77.625)(512.2,77.625)
\qbezier(514.5,77.625)(515.1,77.625)(515.7,77.625)
\qbezier(518,77.625)(518.6,77.625)(519.2,77.625)
\qbezier(521.5,77.625)(522.1,77.625)(522.7,77.625)
\qbezier(525,77.625)(525.6,77.625)(526.2,77.625)
\qbezier(528.5,77.625)(529.1,77.625)(529.7,77.625)
\qbezier(532,77.625)(532.6,77.625)(533.2,77.625)
\qbezier(535.5,77.625)(536.1,77.625)(536.7,77.625)
\qbezier(539,77.625)(539.6,77.625)(540.2,77.625)
\qbezier(542.5,77.625)(543.1,77.625)(543.7,77.625)
\qbezier(546,77.625)(546.6,77.625)(547.2,77.625)
\qbezier(549.5,77.625)(550.1,77.625)(550.7,77.625)
\qbezier(553,77.625)(553.6,77.625)(554.2,77.625)
\qbezier(556.5,77.625)(557.1,77.625)(557.7,77.625)
\qbezier(560,77.625)(560.6,77.625)(561.2,77.625)
\qbezier(563.5,77.625)(564.1,77.625)(564.7,77.625)
\qbezier(567,77.625)(567.6,77.625)(568.2,77.625)
\qbezier(570.5,77.625)(571.1,77.625)(571.7,77.625)
\qbezier(574,77.625)(574.6,77.625)(575.2,77.625)
\qbezier(577.5,77.625)(578.1,77.625)(578.7,77.625)
\qbezier(581,77.625)(581.6,77.625)(582.2,77.625)
\qbezier(584.5,77.625)(585.1,77.625)(585.7,77.625)
\qbezier(588,77.625)(588.6,77.625)(589.2,77.625)
\qbezier(591.5,77.625)(592.1,77.625)(592.7,77.625)
\qbezier(595,77.625)(595.6,77.625)(596.2,77.625)
\qbezier(598.5,77.625)(599.1,77.625)(599.7,77.625)
\qbezier(602,77.625)(602.6,77.625)(603.2,77.625)
\qbezier(605.5,77.625)(606.1,77.625)(606.7,77.625)
\qbezier(609,77.625)(609.6,77.625)(610.2,77.625)
\qbezier(612.5,77.625)(613.1,77.625)(613.7,77.625)
\qbezier(616,77.625)(616.6,77.625)(617.2,77.625)
\qbezier(619.5,77.625)(620.1,77.625)(620.7,77.625)
\qbezier(623,77.625)(623.6,77.625)(624.2,77.625)
\qbezier(626.5,77.625)(627.1,77.625)(627.7,77.625)
\qbezier(630,77.625)(630.6,77.625)(631.2,77.625)
\qbezier(633.5,77.625)(634.1,77.625)(634.7,77.625)
\color[rgb]{0.141,0.353,0.553}
\linethickness{1.3pt}
\qbezier(65,187.384)(123.25,156.455)(181.5,125.525)
\qbezier(181.5,125.525)(239.75,100.132)(298,74.739)
\put(65,187.384){\circle*{6}}
\put(181.5,125.525){\circle*{6}}
\put(298,74.739){\circle*{6}}
\color[rgb]{0.141,0.353,0.553}
\linethickness{1.3pt}
\qbezier(65,202.12)(68.104,200.504)(71.209,198.888)
\qbezier(74.757,197.041)(77.861,195.425)(80.966,193.808)
\qbezier(84.514,191.961)(87.618,190.345)(90.723,188.729)
\qbezier(94.271,186.882)(97.375,185.265)(100.48,183.649)
\qbezier(104.028,181.802)(107.132,180.186)(110.237,178.57)
\qbezier(113.785,176.723)(116.889,175.106)(119.994,173.49)
\qbezier(123.542,171.643)(126.646,170.027)(129.751,168.411)
\qbezier(133.299,166.563)(136.403,164.947)(139.508,163.331)
\qbezier(143.056,161.484)(146.16,159.868)(149.265,158.251)
\qbezier(152.813,156.404)(155.917,154.788)(159.022,153.172)
\qbezier(162.569,151.325)(165.674,149.709)(168.778,148.092)
\qbezier(172.326,146.245)(175.431,144.629)(178.535,143.013)
\qbezier(181.5,141.469)(184.592,139.83)(187.685,138.191)
\qbezier(191.219,136.318)(194.312,134.679)(197.404,133.04)
\qbezier(200.938,131.166)(204.031,129.527)(207.123,127.888)
\qbezier(210.658,126.015)(213.75,124.376)(216.842,122.737)
\qbezier(220.377,120.863)(223.469,119.224)(226.562,117.585)
\qbezier(230.096,115.712)(233.188,114.073)(236.281,112.434)
\qbezier(239.815,110.56)(242.907,108.921)(246,107.282)
\qbezier(249.534,105.409)(252.627,103.77)(255.719,102.131)
\qbezier(259.253,100.258)(262.346,98.618)(265.438,96.979)
\qbezier(268.973,95.106)(272.065,93.467)(275.157,91.828)
\qbezier(278.692,89.955)(281.784,88.315)(284.877,86.676)
\qbezier(288.411,84.803)(291.503,83.164)(294.596,81.525)
\put(65,202.12){\makebox(0,0){\rule{6pt}{6pt}}}
\put(181.5,141.469){\makebox(0,0){\rule{6pt}{6pt}}}
\put(298,79.721){\makebox(0,0){\rule{6pt}{6pt}}}
\color[rgb]{0.604,0.251,0.122}
\linethickness{1.3pt}
\qbezier(65,234.541)(123.25,204.949)(181.5,175.357)
\qbezier(181.5,175.357)(239.75,149.179)(298,123.002)
\put(65,234.541){\makebox(0,0){\footnotesize$\blacktriangle$}}
\put(181.5,175.357){\makebox(0,0){\footnotesize$\blacktriangle$}}
\put(298,123.002){\makebox(0,0){\footnotesize$\blacktriangle$}}
\color[rgb]{0.604,0.251,0.122}
\linethickness{1.3pt}
\qbezier(65,242.527)(68.094,240.89)(71.188,239.254)
\qbezier(74.724,237.383)(77.817,235.747)(80.911,234.11)
\qbezier(84.447,232.24)(87.541,230.604)(90.635,228.967)
\qbezier(94.171,227.097)(97.265,225.46)(100.358,223.824)
\qbezier(103.894,221.954)(106.988,220.317)(110.082,218.681)
\qbezier(113.618,216.81)(116.712,215.174)(119.805,213.538)
\qbezier(123.341,211.667)(126.435,210.031)(129.529,208.394)
\qbezier(133.065,206.524)(136.159,204.888)(139.253,203.251)
\qbezier(142.788,201.381)(145.882,199.744)(148.976,198.108)
\qbezier(152.512,196.238)(155.606,194.601)(158.7,192.965)
\qbezier(162.235,191.094)(165.329,189.458)(168.423,187.822)
\qbezier(171.959,185.951)(175.053,184.315)(178.147,182.678)
\qbezier(181.5,180.905)(184.732,179.561)(187.963,178.217)
\qbezier(191.657,176.681)(194.889,175.337)(198.12,173.993)
\qbezier(201.814,172.457)(205.045,171.114)(208.277,169.77)
\qbezier(211.97,168.234)(215.202,166.89)(218.434,165.546)
\qbezier(222.127,164.01)(225.359,162.666)(228.591,161.322)
\qbezier(232.284,159.787)(235.516,158.443)(238.748,157.099)
\qbezier(242.441,155.563)(245.673,154.219)(248.904,152.875)
\qbezier(252.598,151.339)(255.829,149.995)(259.061,148.652)
\qbezier(262.755,147.116)(265.986,145.772)(269.218,144.428)
\qbezier(272.911,142.892)(276.143,141.548)(279.375,140.204)
\qbezier(283.068,138.668)(286.3,137.325)(289.532,135.981)
\qbezier(293.225,134.445)(295.613,133.452)(298,132.459)
\put(65,242.527){\makebox(0,0){\footnotesize$\blacklozenge$}}
\put(181.5,180.905){\makebox(0,0){\footnotesize$\blacklozenge$}}
\put(298,132.459){\makebox(0,0){\footnotesize$\blacklozenge$}}
\color[rgb]{0.141,0.353,0.553}
\linethickness{1.3pt}
\qbezier(393,182.204)(432,142.416)(471,102.628)
\qbezier(471,102.628)(510,96.008)(549,89.388)
\qbezier(549,89.388)(588,86.214)(627,83.041)
\put(393,182.204){\circle*{6}}
\put(471,102.628){\circle*{6}}
\put(549,89.388){\circle*{6}}
\put(627,83.041){\circle*{6}}
\color[rgb]{0.141,0.353,0.553}
\linethickness{1.3pt}
\qbezier(393,237.093)(394.858,234.127)(396.715,231.16)
\qbezier(398.838,227.77)(400.696,224.804)(402.554,221.838)
\qbezier(404.677,218.448)(406.534,215.481)(408.392,212.515)
\qbezier(410.515,209.125)(412.373,206.158)(414.23,203.192)
\qbezier(416.354,199.802)(418.211,196.836)(420.069,193.869)
\qbezier(422.192,190.479)(424.05,187.513)(425.907,184.547)
\qbezier(428.03,181.157)(429.888,178.19)(431.746,175.224)
\qbezier(433.869,171.834)(435.726,168.868)(437.584,165.901)
\qbezier(439.707,162.511)(441.565,159.545)(443.422,156.578)
\qbezier(445.545,153.188)(447.403,150.222)(449.261,147.256)
\qbezier(451.384,143.866)(453.241,140.899)(455.099,137.933)
\qbezier(457.222,134.543)(459.08,131.577)(460.938,128.61)
\qbezier(463.061,125.22)(464.918,122.254)(466.776,119.288)
\qbezier(468.899,115.897)(469.949,114.22)(471,112.543)
\qbezier(471,112.543)(474.428,111.837)(477.856,111.131)
\qbezier(481.774,110.325)(485.202,109.619)(488.63,108.913)
\qbezier(492.548,108.107)(495.976,107.401)(499.404,106.695)
\qbezier(503.322,105.889)(506.75,105.183)(510.178,104.477)
\qbezier(514.096,103.671)(517.524,102.965)(520.953,102.259)
\qbezier(524.87,101.453)(528.298,100.747)(531.727,100.041)
\qbezier(535.644,99.235)(539.073,98.529)(542.501,97.823)
\qbezier(546.419,97.017)(547.709,96.751)(549,96.485)
\qbezier(549,96.485)(552.475,96.066)(555.95,95.646)
\qbezier(559.921,95.167)(563.395,94.747)(566.87,94.328)
\qbezier(570.841,93.848)(574.316,93.428)(577.791,93.009)
\qbezier(581.762,92.529)(585.237,92.11)(588.712,91.69)
\qbezier(592.683,91.211)(596.157,90.791)(599.632,90.371)
\qbezier(603.603,89.892)(607.078,89.472)(610.553,89.053)
\qbezier(614.524,88.573)(617.999,88.154)(621.474,87.734)
\qbezier(625.445,87.254)(626.222,87.161)(627,87.067)
\put(393,237.093){\makebox(0,0){\rule{6pt}{6pt}}}
\put(471,112.543){\makebox(0,0){\rule{6pt}{6pt}}}
\put(549,96.485){\makebox(0,0){\rule{6pt}{6pt}}}
\put(627,87.067){\makebox(0,0){\rule{6pt}{6pt}}}
\color[rgb]{0.604,0.251,0.122}
\linethickness{1.3pt}
\qbezier(393,170.943)(432,132.95)(471,94.956)
\qbezier(471,94.956)(510,90.377)(549,85.799)
\qbezier(549,85.799)(588,84.201)(627,82.603)
\put(393,170.943){\makebox(0,0){\footnotesize$\blacktriangle$}}
\put(471,94.956){\makebox(0,0){\footnotesize$\blacktriangle$}}
\put(549,85.799){\makebox(0,0){\footnotesize$\blacktriangle$}}
\put(627,82.603){\makebox(0,0){\footnotesize$\blacktriangle$}}
\color[rgb]{0.604,0.251,0.122}
\linethickness{1.3pt}
\qbezier(393,209.717)(395.046,206.877)(397.092,204.038)
\qbezier(399.43,200.792)(401.476,197.953)(403.522,195.113)
\qbezier(405.861,191.868)(407.907,189.028)(409.953,186.188)
\qbezier(412.291,182.943)(414.337,180.103)(416.383,177.263)
\qbezier(418.721,174.018)(420.767,171.178)(422.813,168.339)
\qbezier(425.152,165.093)(427.198,162.254)(429.244,159.414)
\qbezier(431.582,156.169)(433.628,153.329)(435.674,150.489)
\qbezier(438.012,147.244)(440.058,144.404)(442.104,141.564)
\qbezier(444.443,138.319)(446.489,135.479)(448.535,132.64)
\qbezier(450.873,129.394)(452.919,126.555)(454.965,123.715)
\qbezier(457.303,120.47)(459.349,117.63)(461.395,114.79)
\qbezier(463.733,111.545)(465.779,108.705)(467.825,105.865)
\qbezier(470.164,102.62)(470.582,102.04)(471,101.46)
\qbezier(471,101.46)(474.452,100.879)(477.903,100.299)
\qbezier(481.848,99.637)(485.3,99.057)(488.751,98.477)
\qbezier(492.696,97.814)(496.147,97.234)(499.599,96.654)
\qbezier(503.544,95.991)(506.995,95.411)(510.447,94.831)
\qbezier(514.392,94.168)(517.843,93.588)(521.295,93.008)
\qbezier(525.239,92.345)(528.691,91.765)(532.143,91.185)
\qbezier(536.087,90.522)(539.539,89.942)(542.991,89.362)
\qbezier(546.935,88.699)(547.968,88.526)(549,88.352)
\qbezier(549,88.352)(552.472,87.912)(555.944,87.472)
\qbezier(559.913,86.969)(563.385,86.528)(566.857,86.088)
\qbezier(570.825,85.585)(574.298,85.145)(577.77,84.705)
\qbezier(581.738,84.202)(585.21,83.761)(588.682,83.321)
\qbezier(592.651,82.818)(596.123,82.378)(599.595,81.938)
\qbezier(603.563,81.435)(607.035,80.994)(610.508,80.554)
\qbezier(614.476,80.051)(617.948,79.611)(621.42,79.171)
\qbezier(625.389,78.668)(626.194,78.565)(627,78.463)
\put(393,209.717){\makebox(0,0){\footnotesize$\blacklozenge$}}
\put(471,101.46){\makebox(0,0){\footnotesize$\blacklozenge$}}
\put(549,88.352){\makebox(0,0){\footnotesize$\blacklozenge$}}
\put(627,78.463){\makebox(0,0){\footnotesize$\blacklozenge$}}
\color[rgb]{0.141,0.353,0.553}
\linethickness{1.3pt}
\qbezier(105,13)(118,13)(131,13)
\put(118,13){\circle*{6}}
\color[gray]{0}
\put(136,13){\makebox(0,0)[l]{\small Level 1}}
\color[rgb]{0.141,0.353,0.553}
\linethickness{1.3pt}
\qbezier(220,13)(223.5,13)(227,13)
\qbezier(231,13)(234.5,13)(238,13)
\qbezier(242,13)(244,13)(246,13)
\put(233,13){\makebox(0,0){\rule{6pt}{6pt}}}
\color[gray]{0}
\put(251,13){\makebox(0,0)[l]{\small Level 2}}
\color[rgb]{0.604,0.251,0.122}
\linethickness{1.3pt}
\qbezier(335,13)(348,13)(361,13)
\put(348,13){\makebox(0,0){\footnotesize$\blacktriangle$}}
\color[gray]{0}
\put(366,13){\makebox(0,0)[l]{\small Slope 1}}
\color[rgb]{0.604,0.251,0.122}
\linethickness{1.3pt}
\qbezier(450,13)(453.5,13)(457,13)
\qbezier(461,13)(464.5,13)(468,13)
\qbezier(472,13)(474,13)(476,13)
\put(463,13){\makebox(0,0){\footnotesize$\blacklozenge$}}
\color[gray]{0}
\put(481,13){\makebox(0,0)[l]{\small Slope 2}}
\color[gray]{0}
\end{picture}%
\endgroup}%
\caption{Scaled paired differences between centered and uncentered LLIGMM estimators at $u=0.5$ and $\rho=0.9$. Left: Monte Carlo standard deviations of the scaled level and slope differences under correct specification ($r=0$), on a logarithmic vertical axis. Right: ratios of Monte Carlo to theoretical asymptotic standard deviations under misspecification ($r=0.9$); the horizontal dotted line denotes one. Based on $1000$ replications per sample size, using the same data and bandwidth in both estimators.}
\label{fig:paired-mc}
\end{figure}
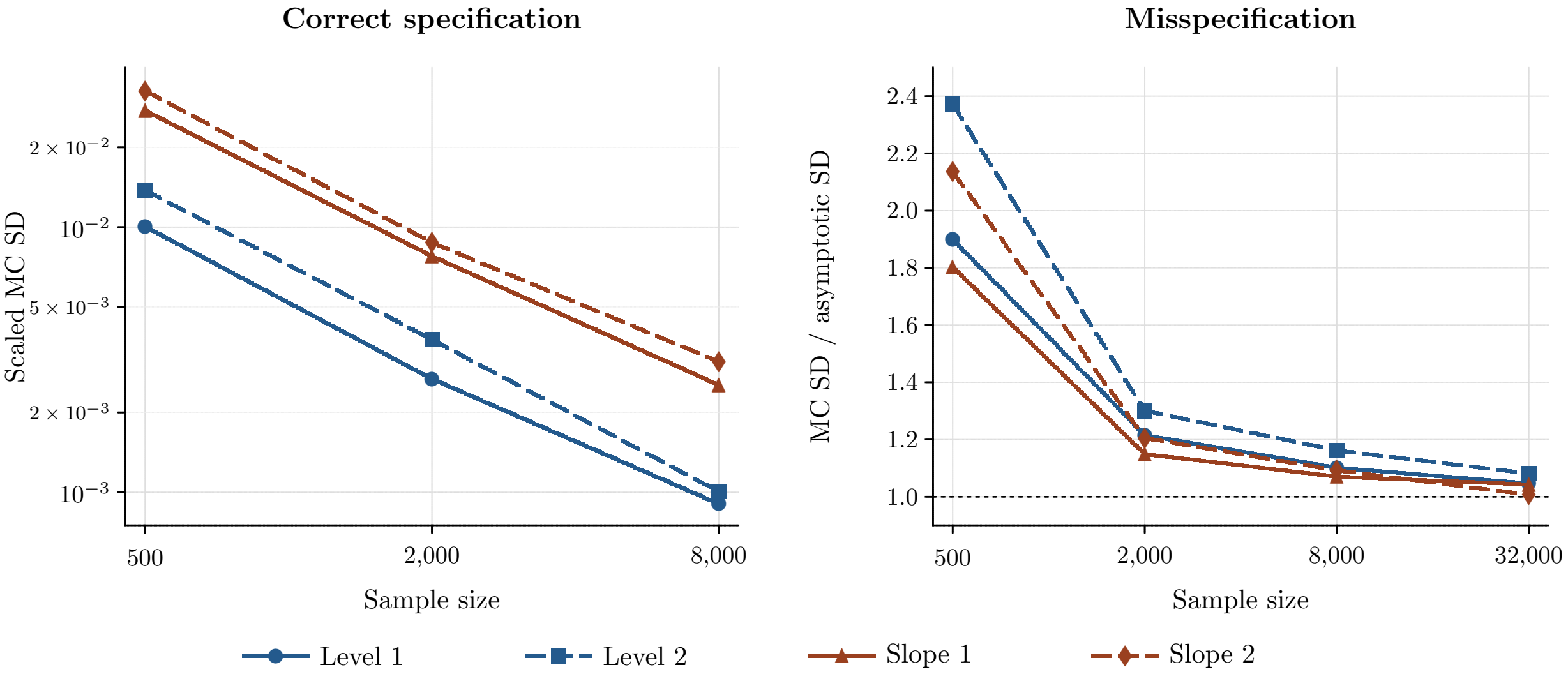

Figure \ref{fig:paired-mc} summarizes the paired comparison at $u=0.5$ and $\rho=0.9$: under correct specification (left panel) the Monte Carlo standard deviations of the scaled level and slope differences decline roughly linearly in $n$ on the logarithmic scale, while under misspecification with $r=0.9$ (right panel) the ratios of Monte Carlo to theoretical standard deviations fall towards one as $n$ increases, from $1.90$ and $2.37$ at $n=500$ to $1.05$ and $1.08$ at $n=32000$ for the two levels.

Table \ref{tab:lin6} reports coverage using the robust variance formulas of Theorems \ref{asy-var} and \ref{Th5}. For the reported robust variance calculation, the Jacobian differentiates the weight matrix and, for the centered estimator, the centering correction. Standard errors are $(\overline{\Omega}_{n\,\alpha\alpha,jj}/(nb))^{1/2}$ and $(\overline{\Omega}_{n\,\beta\beta,jj}/(nb^3))^{1/2}$. Over all evaluation points, parameters, designs and both estimators, median coverage is approximately $93.8\%$, $94.4\%$, $94.7\%$ and $94.8\%$ at $n=500$, $2000$, $8000$ and $32000$, respectively; the MC standard error near $95\%$ is $0.69$ percentage points. Slope coverage ranges from $92.0\%$ to $96.1\%$. For the level in the most misspecified design, coverage is $86.7$--$90.5\%$ at $n=500$ and $92.7$--$95.7\%$ at $n=32000$. The two estimators' intervals have similar coverage. The supplementary tables in the additional online Appendix report the MC means, biases, SDs, RMSEs, average estimated SEs, coverage, and the scaled paired means and covariance matrices at each evaluation point.
\[
\mathrm{Table \; \ref{tab:lin6} \: approx. \; here}
\]

It is worth pointing out that Algorithm \ref{alg} converged in all $57000$ centered fits and in $56997$ of $57000$ uncentered fits. The three nonconvergences occurred at $n=500$ and $\rho=r=0.9$, where the centered algorithm converged on the same data. In that design the median iteration counts were $24$ and $37$, respectively. These are finite-sample computational diagnostics rather than a verification of the uniform population contraction conditions.

\paragraph{Comparison with non-iterated estimators.} Table \ref{tab:lin3} compares LLIGMM with two non-iterated estimators based on the same augmented moments $(\ref{gbar})$: LLGMM($I$), which uses $\overline{\mathbb{W}}_n=I_{10}$, and the two-step estimator LLGMM(2S), which uses the efficient weight matrix evaluated at LLGMM($I$). Under misspecification the three estimators converge to different pseudo-true values, which we compute analytically as in Proposition \ref{ptrue-lin}, and each estimator is evaluated with respect to its own pseudo-true value. Confidence intervals for LLGMM($I$) use the misspecification robust variance obtained as in Theorem \ref{asy-var} with a fixed weight matrix (so that $c_t=0$ and $S=0$); for LLGMM(2S), whose robust variance should also account for the estimation of the first step and is not derived here, we use the conventional variance $(\overline{Q}_n^\tau\overline{W}_n^{-1}\overline{Q}_n)^{-1}$, as is common in practice. Three features of the results are worth noting :First, the iterated estimator does not depend on arbitrary choices. If $X_t$ is measured in different units, say $10X_t$, the instrument vector is transformed into $\mathrm{diag}(1,10,100,10,100)Z_t$; LLIGMM is exactly equivariant to this nonsingular linear transformation of the moment conditions, so its estimates of $h(u)$ in the original units, and its pseudo-true value, are unchanged. The pseudo-true values of LLGMM($I$) and LLGMM(2S), instead, change by up to $0.46$ and $0.25$ respectively (column $\Delta h_{j\ast}$), and the estimates themselves change on average by between one and ten Monte Carlo standard deviations for LLGMM($I$), even under correct specification, and by up to three standard deviations for LLGMM(2S) (column Unit). Under misspecification, therefore, the function estimated by the non-iterated estimators depends on the units of measurement of the instruments and, for LLGMM(2S), on the first-step weight matrix, whereas $h_\ast(u)$ is uniquely defined by the moment conditions; this is the local analogue of the argument of \citeasnoun{Hansen2021} for iterated GMM. Second, under correct specification ($r=0$) all three estimators are consistent for $h_0(u)$, and LLIGMM and LLGMM(2S) have the same standard deviation, which is about 15\% smaller than that of LLGMM($I$) for both sample sizes. Under misspecification the standard deviations refer to different pseudo-true values, and the efficiency ranking need not hold: for $\rho=r=0.9$, LLGMM($I$) has the smallest standard deviation. Third, the conventional confidence intervals of LLGMM(2S) are undersized under misspecification, with coverage between 86\% and 93\%, whereas the robust intervals of LLIGMM and LLGMM($I$) have coverage close to the nominal level. Finally, in this design the pseudo-true value of LLIGMM is not closer to the structural function than those of the non-iterated estimators: it is equal to $h_{10}(u)$ for $h_1$, but further from $h_{20}(u)$ for $h_2$. The advantage of LLIGMM under misspecification is thus not a smaller pseudo-true bias, but a well defined estimand together with a valid theory of inference for it.

\[
\mathrm{Table \; \ref{tab:lin3} \; approx. \; here}
\]

\paragraph{Estimated state.} To illustrate Proposition \ref{genU}, we re-estimate each sample with the state replaced by its rank transform $\widehat U_t=\mathrm{rank}(U_t)/(n+1)$, and compare with the estimator based on the ideal state $F(U_t)$, where $F$ is the distribution function of $U_t$ in the design; both use the same data and the bandwidth $2.34(1/12)^{1/2}n^{-1/4}$. For $(\rho,r)\in\{(0.9,0),(0.9,0.9),(0.5,0.9)\}$, $n\in\{500,2000,8000,32000\}$ (2000 replications) and $n=128000$ for $\rho=0.9$ (1000 replications), the standard deviation of the scaled difference $(nb)^{1/2}(\widehat\alpha^G-\widehat\alpha)$, relative to that of $(nb)^{1/2}\widehat\alpha$, has median (over $u$ and components) 0.52, 0.38, 0.25, 0.18 and 0.14 for the uncentered estimator in the most misspecified design, and 0.47, 0.34, 0.25, 0.18 and 0.15 under correct specification; for the slopes the corresponding values are 0.68, 0.49, 0.34, 0.26 and 0.20, and 0.67, 0.47, 0.36, 0.26 and 0.19. The ratios decline at approximately the rate $n^{-0.21}$ to $n^{-0.24}$ in all designs, for both estimators, and at similar rates under correct specification and misspecification, consistent with the asymptotic equivalence in Proposition \ref{genU} (which does not specify these numerical rates). The mean of the scaled difference never exceeds 0.03 standard deviations, and the ratio of the standard deviations of the rank-based and ideal estimators is between 0.97 and 1.08 at $n=500$ and between 0.99 and 1.03 for $n\ge32000$, indicating similar marginal Monte Carlo dispersion even where the two estimates differ visibly in a given sample. These comparisons are of the estimates, not of confidence-interval coverage or specification-test calibration.

\section{Empirical application}\label{EA}
We illustrate the LLIGMM estimator with a conditional linear stochastic discount factor (SDF) model, that is, Example 1 with the market return as the observed pricing factor and the dividend-price ratio as the state variable. The local SDF is
\[
M_{t+1}(u)=a(u)-b(u)R_{m,t+1},
\]
where $R_{m,t+1}$ is the gross market return, and the estimating equations are
\begin{equation}
m(Z_t,h(U_t))=\left(a(U_t)-b(U_t)R_{m,t+1}\right)R_{t+1}-1_J. \label{sdf-mom}
\end{equation}
Here $R_{t+1}$ is the vector of gross returns on the 25 \citeasnoun{Fama1993} portfolios formed on size and book-to-market and on the one-month Treasury bill, so that $J=l=26$ and $k=2$. Under correct specification $E(m(Z_t,h_0(U_t))\mid U_t=u)=0$, and (\ref{sdf-mom}) represents a conditional version of the CAPM. The CAPM has difficulty pricing size and value portfolios; accordingly, we interpret $h_\ast(u)=[a_\ast(u),b_\ast(u)]^\tau$ as a pseudo-true SDF function, not as a correctly specified structural model. In particular, $b_\ast(u)$ is the market-return loading of the pseudo-true SDF and need not identify a structural price of risk under misspecification.

The data are monthly, from 1947:01 to 2025:12 ($n=948$). Value-weighted portfolio returns are from Kenneth French's data library (CRSP 202609 vintage); the market return (CRSP's calculation of the S\&P 500 return including dividends), the T-bill return and the dividend-price ratio ($D_{12}/P$) are from the \citeasnoun{Goyal2008} dataset, 2025 update. The estimation code is available from the author upon request. The state $D_t=\log(D/P)_t$ is measured at the end of month $t$, before the month-$t+1$ gross returns. We use $U_t=\mathrm{rank}(D_t)/(n+1)$ (average ranks for ties), so large $u$ corresponds to relatively high dividend yields. The constant is the only instrument: our aim is to study the conditional pricing moments themselves, avoiding the proliferation of nearly collinear moments within a kernel window.

\begin{remark}[Estimated state variable]\label{rem-genU}
Because the feasible state is the empirical rank transform of $D_t=\log(D/P)_t$, Proposition \ref{genU} provides a justification for using the oracle pointwise distributions, standard errors and specification-test critical values at fixed interior points, provided its mixing, joint-density, bandwidth and other regularity conditions are satisfied. This does not establish accurate finite-sample calibration in a highly persistent series. The two outermost grid points are close to the support boundary, where Proposition \ref{genU} is not claimed. The empirical transformation is descriptive, not an out-of-sample trading rule. As a sensitivity check we also estimate in the original log dividend-price ratio and evaluate at matched sample quantiles.
\end{remark}

\paragraph{Computation and parametric benchmark.}
We use the Epanechnikov kernel and the undersmoothed bandwidth $\widehat b_{us}=0.122$ of Section \ref{COMP} ($\widehat b_{rot}=0.171$). At the 17 grid points $u\in\{0.10,0.15,\ldots,0.90\}$, the uncentered Algorithm \ref{alg} converged in at most 38 iterations. Kernel windows contain 210--231 observations; their effective sample sizes, $(\sum_t K_t)^2/\sum_t K_t^2$, are approximately 185--192, with still smaller effective samples for the weight blocks. The two outermost windows are truncated at the support boundary; their estimates are included for descriptive completeness, with the interior grid used for sensitivity comparisons. Neither the substantial number of months nor convergence of the algorithm ensures an accurate asymptotic approximation: here $n\widehat b_{us}^3\simeq1.70$.

Analytic differentiation of the actual sample map in scaled local linear coordinates gives spectral radii from 0.24 to 0.62 at the uncentered fixed points. The Euclidean operator norms, by contrast, range from 1.17 to 6.43. Thus the radii are evidence of local stability of the computed fixed points, not verification of the global contraction assumptions. Re-estimation from two alternative starting vectors, and from the previous grid point where available, converged to the same fixed points for both centering choices (all 100 additional starts, to within $3\times10^{-8}$ in scaled coordinates). Both uncentered weight blocks are positive definite on the grid, but the largest condition number is $5.4\times10^4$. These diagnostics motivate caution when adding further assets or instruments; they do not establish the population nonsingularity or mild misspecification assumptions.

Table \ref{tab:emp-par} reports the parametric benchmark. The two-step and iterated GMM estimates are close, $(\widehat a,\widehat b)=(4.96,3.92)$ for the latter, and the overidentification statistic is $nJ=92.3$ (24 degrees of freedom). The lag-zero misspecification-robust standard errors of \citeasnoun{Hansen2021} are only about 3\% larger than the conventional ones, and the centered and uncentered iterated estimates coincide to numerical precision, as implied by Theorem 1 of \citeasnoun{Hansen2021}. The test based on the lag-zero weight alone does not account for general serial dependence in the parametric moments; below we consider a long-run covariance diagnostic.
\[
\mathrm{Table \; \ref{tab:emp-par} \; approx. \; here}
\]

\begin{figure}[htbp]
\centering
\includegraphics[width=\linewidth]{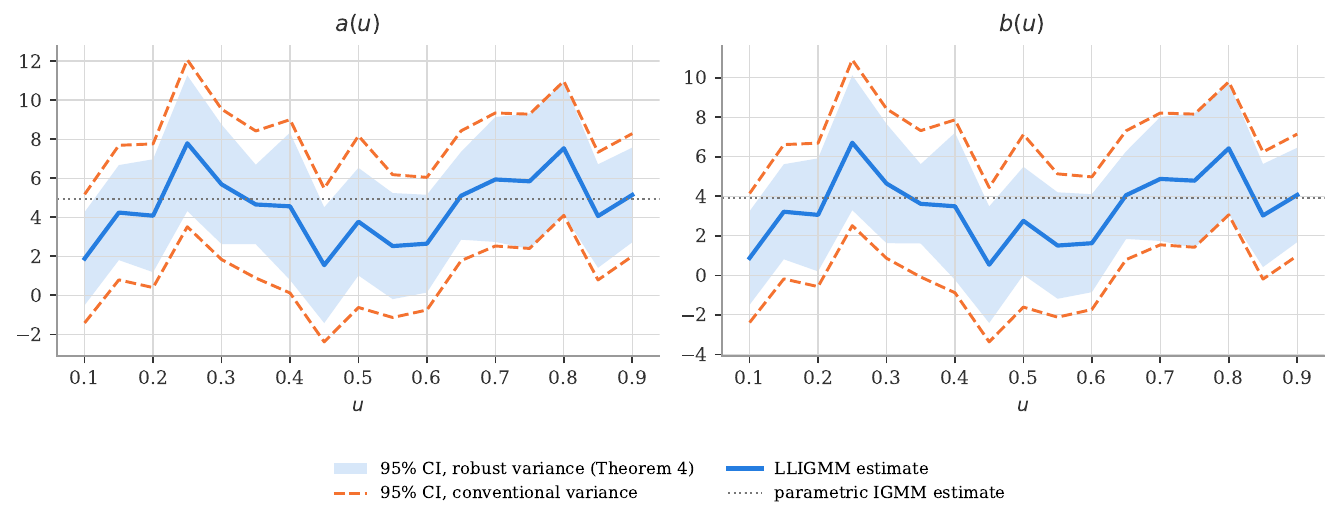}
\caption{LLIGMM estimates of $a(u)$ and $b(u)$ in the conditional linear SDF model, 25 size and book-to-market portfolios and the T-bill, monthly 1947:01--2025:12. $u$ is the rank-transformed lagged log dividend-price ratio. Shaded: nominal pointwise 95\% intervals based on the misspecification-robust variance (Theorem \ref{asy-var}); dashed: nominal pointwise 95\% intervals based on the conventional variance. Dotted: parametric iterated GMM estimate. Bandwidth $\widehat b_{us}=0.122$.}\label{fig:emp-ab}
\end{figure}

\paragraph{Estimates across states and inference.}
Figure \ref{fig:emp-ab} shows the LLIGMM estimates of $a(u)$ and $b(u)$ with nominal pointwise 95\% confidence intervals based on the misspecification-robust variance of Theorem \ref{asy-var} and on the conventional variance $(\overline Q_n^\tau\overline W_n^{-1}\overline Q_n)^{-1}$. The estimated loading $\widehat b(u)$ ranges from 0.54 to 6.71; it is low at intermediate dividend-price ratios ($u$ between 0.45 and 0.60) and high around $u=0.25$ and $u=0.80$, although these differences are not significant at separated states (see the constancy test below). The two coefficients vary largely together ($\widehat a(u)-\widehat b(u)$ ranges from 1.003 to 1.104). The robust standard error of $\widehat b(u)$ is between 0.54 and 1.01 times the conventional one (median 0.78). The corresponding intervals exclude zero at 12 of the 17 states, compared with 7 for the conventional intervals, and exclude the plotted parametric estimate at $u=0.10$ and $u=0.45$, where the conventional intervals do not. These are comparisons with the plotted estimate, not formal tests of equality with an estimated parametric coefficient. Unlike in Section \ref{MC}, the misspecification-robust intervals are generally narrower here: the misspecification corrections affect both $H(u)$ and $\Sigma(u)$ and therefore need not increase the variance. Since the sandwich involves fourth order moments of returns, the relative width of the intervals should be interpreted with caution. Nearby estimates use overlapping windows and the intervals are not simultaneous confidence bands.

Centering the weights changes the local estimate of $b(u)$ by as much as 0.68, despite the numerical equality of the parametric centered and uncentered estimates. The maximum difference is 0.66 times the corresponding marginal uncentered robust standard error. This illustrates the finite-sample contrast underlying Proposition \ref{invariance}; comparison with marginal standard errors is descriptive and does not establish first-order equivalence. A paired comparison must instead account for the dependence of the estimates computed on the same observations.

\begin{figure}[htbp]
\centering
\includegraphics[width=0.6\linewidth]{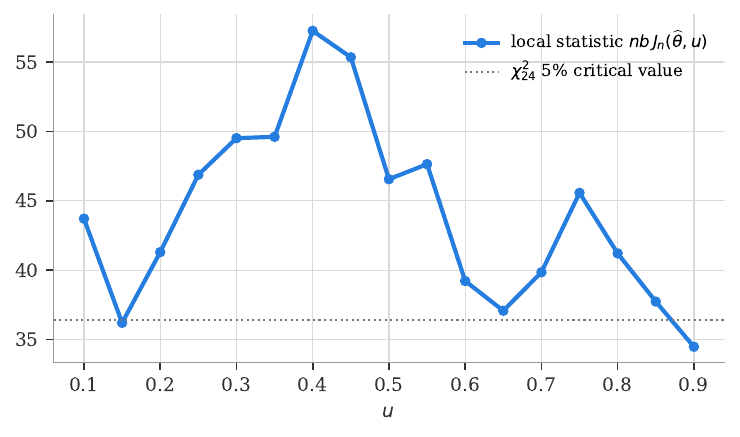}
\caption{Local overidentification statistic $nb\,J_n(\widehat\theta,u)$ across states, with the nominal pointwise 5\% critical value of the $\chi^2_{24}$ distribution. The test $\mathcal J_4$ of Proposition \ref{specJ} uses the four non-overlapping states $u\in\{0.125,0.375,0.625,0.875\}$, which are not on this grid. See the text for the serial-dependence qualifications.}\label{fig:emp-J}
\end{figure}

\paragraph{Specification diagnostics.}
Figure \ref{fig:emp-J} reports the local overidentification statistic $nb\,J_n(\widehat\theta,u)$, with the pointwise 5\% critical value of $\chi^2_{24}$. The statistic ranges from 34.5 to 57.2 and exceeds that critical value at 15 of 17 states. The largest value occurs at $u=0.40$. The sample analogue of normalized misspecification, $\widehat j(u)=\nuK J_n(\widehat\theta,u)/\widehat f(u)$ with $\widehat f(u)=(nb)^{-1}\sum_t K_t$, ranges from 0.184 to 0.298. It measures the fitted criterion, not the population discrepancy without sampling error. The root mean square kernel-weighted pricing error evaluated along the fitted local path, $\|\overline m_n(\widehat\theta,u)/\widehat f(u)\|/\sqrt{l}$, ranges from 0.0021 to 0.0266 in gross-return pricing-moment units; its ranking across states need not coincide with that of the weighted criterion.

For the four states $u\in\{0.125,0.375,0.625,0.875\}$, which are not on the grid of Figure \ref{fig:emp-J}, the kernel windows do not overlap. The statistic of Proposition \ref{specJ} is $\mathcal J_4=48.45$; its asymptotic 5\% critical value is 42.05 and the nominal $p$-value is 0.00885. A Bonferroni calculation gives 0.00888 using the same marginal $\chi^2_{24}$ approximation. These calculations illustrate the proposed critical-value rule, but nonoverlap alone does not guarantee finite-sample independence in a persistent time series. Possible serial dependence in the moments also qualifies this evidence. Proposition \ref{genU} establishes asymptotic equivalence under its assumptions, not equality of the oracle and empirical-rank statistics in this finite sample.

Whether the pseudo-true SDF changes with the state can be tested at the same four non-overlapping states with Proposition \ref{constancy}. The estimates of $b(u)$ at $u=0.125,0.375,0.625,0.875$ are 2.64, 3.79, 2.78 and 2.56, with robust standard errors 1.19, 1.49, 1.09 and 1.23. With the misspecification-robust variance, the joint test of equal $(a(u),b(u))$ gives $\mathcal W_4=5.22$ (6 degrees of freedom, $p=0.52$), and the test of equal $b(u)$ gives 0.49 (3 degrees of freedom, $p=0.92$); with the conventional variance the statistics are 5.11 and 0.25. Equality of the local pseudo-true SDF across these separated states is therefore not rejected, although $\mathcal J_4$ rejects correct specification. The variation of $\widehat b(u)$ along the overlapping grid of Figure \ref{fig:emp-ab} is descriptive: the local evidence is of pricing errors at the separated states, not of a market-return loading that changes with the state.

\begin{figure}[htbp]
\centering
\includegraphics[width=0.9\linewidth]{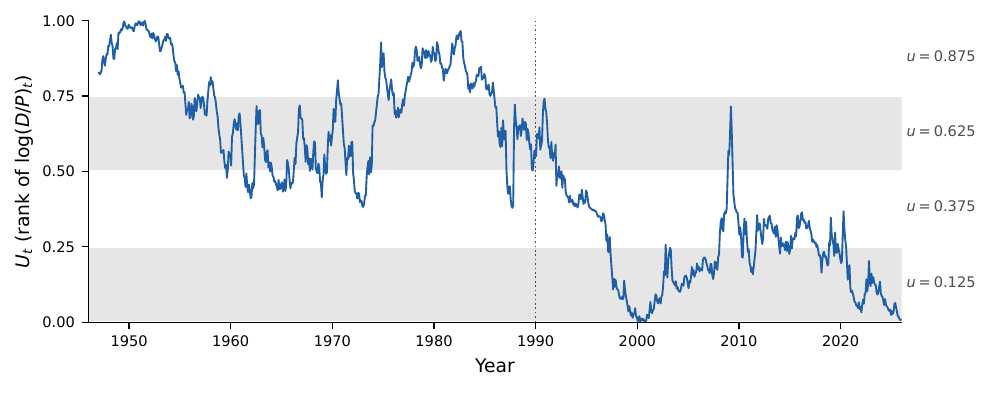}
\caption{Rank-transformed state $U_t=\mathrm{rank}(\log(D/P)_t)/(n+1)$, monthly 1947:01--2025:12. Horizontal bands: kernel windows $u\pm\widehat b_{us}$ at the four states $u\in\{0.125,0.375,0.625,0.875\}$ used for $\mathcal J_4$ and the constancy test (shaded at $u=0.125$ and $0.625$; the bands at $0.375$ and $0.875$ are the white bands between them). Dotted line: 1990.}\label{fig:emp-U}
\end{figure}

\paragraph{State persistence.} Figure \ref{fig:emp-U} plots $U_t$. Because $D_t$ is highly persistent, the kernel windows correspond to few historical episodes: grouping the months in a window into episodes separated by more than twelve months, the windows at the 17 grid points contain between 3 and 11 episodes. All months in the windows for $u\le0.25$ are after 1990, and at least 99\% of those in the windows for $u\ge0.85$ are before it; 93\% of the months after 1990 have $U_t<0.5$, against 14\% before. State and calendar time are therefore closely aligned, and differences across states cannot be separated from changes over time without further structure. Where both periods are represented ($u=0.40,0.45,0.50$, with 61 to 169 observations in each subsample window), re-estimating with the pre-1990 and the post-1990 observations alone, with the full-sample state and bandwidth, gives loadings that differ by 8.44, 4.74 and 3.73, with robust $t$-statistics for the difference of $-1.73$, $-1.69$ and $1.24$. The local overidentification statistic rejects at the 5\% level in both subsamples at $u=0.40$ and $u=0.45$ (largest $p$-value 0.019) and in the pre-1990 subsample at $u=0.50$ ($p=0.033$; post-1990 $p=0.19$, with 61 observations). The misspecification evidence is therefore not confined to one period, but the subsample windows are small.

\paragraph{Sensitivity to bandwidth, state and test assets.}
Table \ref{tab:emp-sensitivity} compares the estimators on a common interior grid $u=0.20,0.25,\ldots,0.80$. For the rank transformation and 25 portfolios, the bandwidths 0.100, 0.122, 0.150 and 0.171 give similar patterns of nominal overidentification rejections and of the median robust-to-conventional standard error ratio. Larger bandwidths smooth the estimated loading, rather than reproducing it exactly. At the rule-of-thumb bandwidth the largest difference from the undersmoothed estimate is 2.34, or 1.56 times the corresponding baseline marginal standard error. In the untransformed log dividend-price ratio we use its own rule-of-thumb undersmoothed bandwidth (0.195) and matched sample quantiles. The estimated loading is more variable, from $-0.22$ to 9.39, and can differ substantially from the rank-based estimate (by 4.74 at the 30th percentile). The rejection pattern persists with the original lag-zero statistic. This comparison concerns finite-sample smoothing and does not prove equivalence of the two procedures.

To assess sensitivity to the choice and number of pricing moments, we replace the 25 size and book-to-market portfolios with ten industry portfolios, retaining the T-bill. This is a different set of test assets and may define a different pseudo-true function. At the baseline rank bandwidth the uncentered industry specification has no nominal rejections on the common interior grid (the centered version has three); the median standard error ratio is 0.94, and the largest centered--uncentered loading gap is 0.13. The maximum weight-block condition number falls from about $5.4\times10^4$ to $3.5\times10^3$ (full baseline grid and common industry grid, respectively). These findings suggest that the magnitude of the inference and centering effects is related to the choice of pricing moments: it is greater for the size and value assets, for which the model has more difficulty satisfying its restrictions.

\paragraph{Sensitivity to serial dependence.}
The sample autocorrelations of $D_t$ at one and twelve months are 0.996 and 0.938. The short-run covariance of a shrinking-window score is the population quantity in the local theory under its joint-density and mixing conditions; nevertheless, the use of a non-negligible bandwidth with persistent data motivates a finite-sample check. We retain the original fixed points and replace the lag-zero covariance of their estimated influence scores by Bartlett long-run covariance estimates with truncation lags 6, 12 and 24 months. For the parametric benchmark at lag 12 the robust standard errors are 1.007 and 0.992, compared with 0.897 and 0.883 at lag zero. For the baseline local loading, the median ratio of the lag-12 to lag-zero robust standard errors is 1.054 (range 0.959--1.226), and the median ratio of the lag-12 robust to the original conventional standard errors is 0.81. Hence the difference between the two kinds of standard error is not simply eliminated by this covariance adjustment.

For the parametric benchmark the same adjustment can be applied to the specification test. Let $B$ have orthonormal columns spanning the orthogonal complement of the sample Jacobian, put $x_t=B^\tau m_t(\widehat h)$, and let $\widehat S_L$ be the Bartlett covariance estimate of $x_t$ with lag truncation $L$. The statistic $n\overline x^\tau\widehat S_L^{-1}\overline x$ projects out first-order estimation effects and allows for serial covariance in the moments. At lag 12 it remains large for the size--value specification (97.0, nominal $p=9.6\times10^{-11}$), while for the industry specification it is 12.1 (9 degrees of freedom, nominal $p=0.21$).

We do not report the analogous long-run covariance version of the local statistic. With $x_t=B^\tau K_tm_t(\widehat\theta)$, misspecification implies that $m_t$ has a nonzero conditional mean $\mu(u)$ within the window, so that $x_t-\overline x$ contains $(K_t-\overline K)B^\tau\mu(u)$. Because $D_t$ is highly persistent, so are the kernel weights: at $u=0.5$ the sample autocorrelation of $K_t$ is 0.90 at one month and 0.40 at twelve months. A Bartlett estimator with a positive truncation lag then treats the misspecification itself as long-run variance and removes the power of the statistic precisely under the alternative; with this construction the size--value statistic has no nominal rejections at lags 6, 12 or 24, against 16 at lag zero. Computing the covariance from residuals about a local estimate of the conditional mean instead gives rejections at all 17 states for every lag considered. The outcome of a long-run covariance version of the local test therefore depends on how the conditional mean is removed, and neither calculation is supported by the present theory. In contrast, the influence scores used for the standard errors have mean zero by construction, so the standard-error comparison above is not affected. We therefore regard the local specification evidence as qualified by the persistence of $D_t$, rather than overturned by serial covariance; a time-series calibration of the local specification test that accounts for persistent kernel weights warrants further study.

\section{Concluding remarks}\label{CR}
This paper has studied the local linear iterated GMM estimator for nonparametric estimating equations models that are misspecified in the sense of \citeasnoun{Hansen2021}, that is, with misspecification that does not vanish with the sample size but is bounded, when the observations are weakly dependent. Augmenting the kernel-weighted moment conditions with their first-order counterparts makes the slope part of the estimator well defined, and the estimator is characterized as the fixed point of a contraction mapping. Its probability limit is a pseudo-true function, whose slope differs in general from the derivative of the pseudo-true level, and the estimator has a uniform convergence rate and an asymptotic normal distribution whose bias and variance contain terms that are specific to misspecification. The paper provides a consistent estimator of the asymptotic variance and a test of correct specification, and shows that, unlike in the parametric case, centering the weight matrix does not leave the estimator invariant: with $v=m$, the centered and uncentered estimators have the same pseudo-true level and are first-order equivalent under correct specification. Under misspecification the level gap has a nondegenerate paired limiting distribution for the Epanechnikov kernel, while the two pseudo-true slopes may differ. When the conditioning variable is the rank transform of an observed state, estimating its distribution function does not affect these first-order results, because the influence functions have zero conditional mean at the evaluation point.

The simulation study documents convergence of the scaled paired differences to the predicted variability under misspecification and their degeneracy under correct specification. In its Gaussian design, the slope targets coincide exactly even though they differ from the derivative of the common pseudo-true level. The study also shows that the estimator is accurately described by its asymptotic distribution around the pseudo-true function, that confidence intervals based on the conventional variance can be severely undersized under misspecification, and that, unlike non-iterated local linear GMM estimators, the iterated estimator does not depend on arbitrary choices such as the units of measurement of the instruments. The empirical application to a conditional linear stochastic discount factor model illustrates state-specific pseudo-true estimates, whose equality across separated states is not rejected,, the finite-sample effect of centering, and material differences between conventional and misspecification-robust confidence intervals. The sensitivity of the estimates to the state transformation and of the specification evidence to the choice of test assets, together with the persistence of the dividend-price ratio, underscores the distinction between these empirical illustrations and the asymptotic benchmarks.

Two issues deserve further research. First, the robust variance involves fourth order moments of the moment functions, so that its estimator can be imprecise with heavy-tailed data; inference that is less sensitive to the tails, possibly based on resampling, would be useful but requires further theory. Second, the efficient weight matrix of the local estimator is estimated from a small number of effective observations, which limits the number of moment conditions that can be used in practice; extending the results to settings with many moment conditions, for example through regularization of the weight matrix, is a natural next step.

\section*{Declaration of generative AI use}
During the preparation of this work the author used Claude (Claude Opus 5.5, Anthropic) to check the mathematical derivations and to assist with the Monte Carlo simulations and the empirical application.  All proofs and codes were reviewed and edited by the author, who takes full responsibility for the content of the article.

\bibliographystyle{plainnat}
\bibliography{LLIGMM}
\newpage
\section{Tables}

\begin{table}[htbp]
\centering
\caption{Linear NPEE: LLIGMM with the uncentered efficient weight matrix}\label{tab:lin1}
\resizebox{\linewidth}{!}{%
\begin{tabular}{cccc r rrrrrr rrrrrr}
\toprule
 & & & & & \multicolumn{6}{c}{$h_1$} & \multicolumn{6}{c}{$h_2$}\\
\cmidrule(lr){6-11}\cmidrule(lr){12-17}
$\rho$ & $r$ & $\beta_X$ & $j_\ast$ & $n$ & Bias & SD & ASD & Cov & Cov$_{\rm conv}$ & Rej & Bias & SD & ASD & Cov & Cov$_{\rm conv}$ & Rej\\
\midrule
0.5 & 0.0 & 0.000 & 0.000 & 500 & -0.004 & 0.085 & 0.082 & 92.5 & 91.3 & 7.5 & -0.003 & 0.096 & 0.089 & 91.7 & 89.5 & 8.3 \\
 & & & & 2000 & -0.001 & 0.048 & 0.047 & 94.1 & 93.9 & 5.9 & -0.002 & 0.051 & 0.051 & 94.4 & 93.6 & 5.6 \\
\addlinespace
0.5 & 0.5 & 0.433 & 0.067 & 500 & -0.003 & 0.083 & 0.080 & 93.1 & 89.5 & 6.9 & -0.006 & 0.090 & 0.087 & 91.3 & 87.1 & 97.2 \\
 & & & & 2000 & -0.001 & 0.046 & 0.046 & 94.6 & 92.3 & 5.4 & -0.003 & 0.049 & 0.050 & 94.0 & 91.6 & 100.0 \\
\addlinespace
0.5 & 0.9 & 0.779 & 0.254 & 500 & -0.006 & 0.071 & 0.071 & 92.6 & 78.6 & 7.4 & -0.015 & 0.093 & 0.103 & 88.5 & 71.1 & 99.2 \\
 & & & & 2000 & -0.002 & 0.041 & 0.041 & 93.7 & 81.1 & 6.3 & -0.007 & 0.056 & 0.059 & 92.0 & 72.2 & 100.0 \\
\addlinespace
0.9 & 0.0 & 0.000 & 0.000 & 500 & -0.001 & 0.086 & 0.082 & 93.5 & 92.3 & 6.5 & -0.001 & 0.097 & 0.089 & 92.2 & 89.8 & 7.8 \\
 & & & & 2000 & -0.002 & 0.048 & 0.047 & 93.2 & 92.9 & 6.8 & -0.003 & 0.052 & 0.051 & 93.6 & 92.9 & 6.4 \\
\addlinespace
0.9 & 0.5 & 0.218 & 0.149 & 500 & -0.002 & 0.103 & 0.101 & 93.1 & 85.0 & 6.9 & -0.002 & 0.115 & 0.112 & 90.6 & 82.5 & 44.9 \\
 & & & & 2000 & \phantom{-}0.000 & 0.059 & 0.058 & 93.4 & 87.0 & 6.6 & -0.005 & 0.064 & 0.064 & 93.0 & 85.5 & 81.2 \\
\addlinespace
0.9 & 0.9 & 0.392 & 0.304 & 500 & -0.008 & 0.144 & 0.151 & 87.3 & 64.4 & 12.7 & -0.022 & 0.165 & 0.194 & 86.0 & 63.5 & 60.5 \\
 & & & & 2000 & -0.002 & 0.086 & 0.086 & 91.0 & 64.9 & 9.0 & -0.016 & 0.102 & 0.111 & 89.8 & 60.1 & 88.7 \\
\bottomrule
\end{tabular}}
\par\vspace{1ex}
\begin{minipage}{\linewidth}\footnotesize
Notes: $1000$ replications; all entries are averages over $u\in\{0.25,0.5,0.75\}$. $\beta_X=h_{2\ast}(u)-h_{20}(u)$ and $j_\ast$ are given in Proposition \ref{ptrue-lin}. Bias and SD: mean and standard deviation of $\widehat{\alpha}_j(u)-h_{j\ast}(u)$ with $\widehat{b}_{rot}$; ASD: $(\Omega_{\alpha\alpha}(u)_{jj}/(n\widehat{b}_{rot}))^{1/2}$ from Theorem \ref{normality}. Cov and Cov$_{\rm conv}$: coverage (\%) of the nominal 95\% confidence interval for $h_{j\ast}(u)$ with $\widehat{b}_{us}$ and the robust standard error of Theorem \ref{asy-var} or the conventional one, $((\overline{Q}_n^\tau\overline{W}_n^{-1}\overline{Q}_n)^{-1}_{jj}/(n\widehat{b}_{us}))^{1/2}$. Rej: rejection rate (\%) of the 5\% $t$ test of $H_0:h_j(u)=h_{j0}(u)$ with the robust standard error.
\end{minipage}
\end{table}

\begin{table}[htbp]
\centering
\caption{Linear NPEE: centered versus uncentered LLIGMM, and specification test}\label{tab:lin2}
\begin{tabular}{ccr rr rr rr r}
\toprule
 & & & \multicolumn{2}{c}{$100\,\frac{\mathrm{SD}(\widehat{\alpha}^c_j-\widehat{\alpha}_j)}{\mathrm{SD}(\widehat{\alpha}_j)}$} & \multicolumn{2}{c}{$\frac{\mathrm{RMSE}(\widehat{\alpha}^c_j)}{\mathrm{RMSE}(\widehat{\alpha}_j)}$} & \multicolumn{2}{c}{Cov$^c$} & \\
\cmidrule(lr){4-5}\cmidrule(lr){6-7}\cmidrule(lr){8-9}
$\rho$ & $r$ & $n$ & $h_1$ & $h_2$ & $h_1$ & $h_2$ & $h_1$ & $h_2$ & $\mathcal{J}_3$\\
\midrule
0.5 & 0.0 & 500 & 0.7 & 0.9 & 1.001 & 1.000 & 92.5 & 91.8 & 2.1 \\
 & & 2000 & 0.2 & 0.3 & 1.000 & 1.000 & 94.1 & 94.4 & 3.4 \\
\addlinespace
0.5 & 0.5 & 500 & 2.6 & 3.2 & 1.003 & 1.002 & 93.0 & 91.4 & 81.7 \\
 & & 2000 & 1.9 & 2.4 & 1.004 & 1.003 & 94.6 & 94.1 & 100.0 \\
\addlinespace
0.5 & 0.9 & 500 & 9.2 & 12.2 & 1.004 & 0.995 & 92.6 & 88.7 & 100.0 \\
 & & 2000 & 7.2 & 8.8 & 1.010 & 1.000 & 93.8 & 92.2 & 100.0 \\
\addlinespace
0.9 & 0.0 & 500 & 0.7 & 0.9 & 1.001 & 1.001 & 93.4 & 92.2 & 1.9 \\
 & & 2000 & 0.2 & 0.3 & 1.000 & 1.000 & 93.2 & 93.6 & 4.2 \\
\addlinespace
0.9 & 0.5 & 500 & 5.1 & 6.7 & 1.005 & 1.001 & 93.1 & 90.3 & 100.0 \\
 & & 2000 & 4.1 & 5.2 & 1.005 & 1.003 & 93.4 & 93.0 & 100.0 \\
\addlinespace
0.9 & 0.9 & 500 & 12.5 & 17.6 & 1.003 & 0.991 & 87.8 & 86.0 & 100.0 \\
 & & 2000 & 8.6 & 11.1 & 1.000 & 0.994 & 91.3 & 90.3 & 100.0 \\
\bottomrule
\end{tabular}
\par\vspace{1ex}
\begin{minipage}{\linewidth}\footnotesize
Notes: $1000$ replications; averages over $u\in\{0.25,0.5,0.75\}$. SD and RMSE (with respect to $h_\ast(u)=h^c_\ast(u)$) with $\widehat{b}_{rot}$. Cov$^c$: coverage (\%) of the nominal 95\% robust confidence interval based on the centered estimator (Theorem \ref{Th5}) with $\widehat{b}_{us}$. $\mathcal{J}_3$: rejection rate (\%) of the 5\% specification test of Proposition \ref{specJ} at $u\in\{0.25,0.5,0.75\}$ with $\widehat{b}_{us}$. The model is correctly specified for $r=0$.
\end{minipage}
\end{table}

\begin{table}[htbp]
\centering\small
\caption{Linear NPEE: paired differences between centered and uncentered LLIGMM, $u=0.5$}\label{tab:lin4}
\textbf{Panel A: Misspecification ($r>0$)}\par\smallskip
\resizebox{\linewidth}{!}{%
\begin{tabular}{cccr rr rr c rr rr}
\toprule
 & & & & \multicolumn{4}{c}{Levels: $(nb)^{1/2}(\widehat{\alpha}_j^c-\widehat{\alpha}_j)$} & & \multicolumn{4}{c}{Slopes: $(nb^3)^{1/2}(\widehat{\beta}_j^c-\widehat{\beta}_j)$}\\
\cmidrule(lr){5-8}\cmidrule(lr){10-13}
 & & & & \multicolumn{2}{c}{asymptotic SD} & \multicolumn{2}{c}{MC SD / asy. SD} & & \multicolumn{2}{c}{asymptotic SD} & \multicolumn{2}{c}{MC SD / asy. SD}\\
\cmidrule(lr){5-6}\cmidrule(lr){7-8}\cmidrule(lr){10-11}\cmidrule(lr){12-13}
$\rho$ & $r$ & $j_\ast$ & $n$ & $j=1$ & $j=2$ & $j=1$ & $j=2$ & & $j=1$ & $j=2$ & $j=1$ & $j=2$\\
\midrule
0.5 & 0.5 & 0.067 & 500 & 0.012 & 0.014 & 2.05 & 2.47 & & 0.017 & 0.019 & 2.94 & 3.21\\
 & &  & 2000 &  &  & 1.32 & 1.52 & &  &  & 1.62 & 1.74\\
 & &  & 8000 &  &  & 1.11 & 1.14 & &  &  & 1.26 & 1.28\\
\addlinespace
0.5 & 0.9 & 0.254 & 500 & 0.043 & 0.065 & 1.57 & 1.77 & & 0.073 & 0.093 & 1.57 & 1.64\\
 & &  & 2000 &  &  & 1.21 & 1.30 & &  &  & 1.20 & 1.22\\
 & &  & 8000 &  &  & 1.08 & 1.17 & &  &  & 1.09 & 1.13\\
\addlinespace
0.9 & 0.5 & 0.149 & 500 & 0.036 & 0.041 & 1.61 & 1.95 & & 0.061 & 0.068 & 1.62 & 1.81\\
 & &  & 2000 &  &  & 1.21 & 1.33 & &  &  & 1.27 & 1.23\\
 & &  & 8000 &  &  & 1.07 & 1.12 & &  &  & 1.05 & 1.08\\
\addlinespace
0.9 & 0.9 & 0.304 & 500 & 0.111 & 0.143 & 1.90 & 2.37 & & 0.145 & 0.171 & 1.80 & 2.14\\
 & &  & 2000 &  &  & 1.22 & 1.30 & &  &  & 1.15 & 1.21\\
 & &  & 8000 &  &  & 1.10 & 1.16 & &  &  & 1.07 & 1.09\\
 & &  & 32000 &  &  & 1.05 & 1.08 & &  &  & 1.04 & 1.01\\
\bottomrule
\end{tabular}}
\par\vspace{0.8ex}
\textbf{Panel B: Correct specification ($r=0$); MC SDs of the scaled differences}\par\smallskip
\begin{tabular}{ccrrrr}
\toprule
$\rho$ & $n$ & Level 1 & Level 2 & Slope 1 & Slope 2\\
\midrule
0.5 & 500 & 0.0093 & 0.0124 & 0.0229 & 0.0317\\
0.5 & 2000 & 0.0030 & 0.0035 & 0.0075 & 0.0091\\
0.5 & 8000 & 0.0009 & 0.0010 & 0.0024 & 0.0031\\
0.9 & 500 & 0.0100 & 0.0138 & 0.0275 & 0.0327\\
0.9 & 2000 & 0.0027 & 0.0038 & 0.0078 & 0.0087\\
0.9 & 8000 & 0.0009 & 0.0010 & 0.0025 & 0.0031\\
\bottomrule
\end{tabular}
\par\vspace{1ex}
\begin{minipage}{\linewidth}\footnotesize
Notes: $1000$ replications; the two estimators use the same data and the bandwidth $\widehat{b}_{us}$. Asymptotic SD: square root of the diagonal of $V_\Delta$ in $(\ref{epan-gap})$ and of $V_{\Delta,\beta}$ in Proposition \ref{invariance}(iii), computed by exact quadrature. The slope pseudo-true values of the two estimators coincide in this design (Table \ref{tab:lin5}). Under correct specification ($r=0$) the asymptotic SD is zero; Panel B reports the MC SDs of the scaled differences. Paired summaries exclude nonconverged pairs.
\end{minipage}
\end{table}
\begin{table}[htbp]
\centering\small
\caption{Linear NPEE: pseudo-true slopes of the centered and uncentered LLIGMM estimators}\label{tab:lin5}
\begin{tabular}{cccc ccc c c}
\toprule
$\rho$ & $r$ & $j_\ast$ & $u$ & $h_{1\ast}^\prime(u)$ & $\beta_{1\ast}(u)$ & $\beta_{1\ast}^c(u)$ & $\beta_{1\ast}-h_{1\ast}^\prime$ & asy. SD of $\widehat{\beta}_1$\\
\midrule
0.5 & 0.5 & 0.067 & 0.25 & 1.012 & 1.026 & 1.026 & 0.015 & 1.50\\
 & &  & 0.5 & 0.907 & 0.918 & 0.918 & 0.012 & 1.47\\
 & &  & 0.75 & 0.740 & 0.755 & 0.755 & 0.015 & 1.50\\
\addlinespace
0.5 & 0.9 & 0.254 & 0.25 & 1.012 & 1.093 & 1.093 & 0.081 & 1.08\\
 & &  & 0.5 & 0.907 & 0.972 & 0.972 & 0.065 & 1.04\\
 & &  & 0.75 & 0.740 & 0.822 & 0.822 & 0.081 & 1.08\\
\addlinespace
0.9 & 0.5 & 0.149 & 0.25 & 1.012 & 1.054 & 1.054 & 0.043 & 1.72\\
 & &  & 0.5 & 0.907 & 0.941 & 0.941 & 0.034 & 1.69\\
 & &  & 0.75 & 0.740 & 0.783 & 0.783 & 0.043 & 1.72\\
\addlinespace
0.9 & 0.9 & 0.304 & 0.25 & 1.012 & 1.163 & 1.163 & 0.152 & 1.71\\
 & &  & 0.5 & 0.907 & 1.028 & 1.028 & 0.121 & 1.67\\
 & &  & 0.75 & 0.740 & 0.892 & 0.892 & 0.152 & 1.71\\
\bottomrule
\end{tabular}
\par\vspace{1ex}
\begin{minipage}{\linewidth}\footnotesize
Notes: $h_\ast^\prime(u)=h_0^\prime(u)$, $\beta_{2\ast}(u)=\beta^c_{2\ast}(u)=h_{2\ast}^\prime(u)$ in all designs, and $\beta_\ast(u)=h_\ast^\prime(u)$ under correct specification. Pseudo-true values from the population slope equation, computed by Gaussian quadrature. Asy. SD of $\widehat{\beta}_1$: asymptotic standard deviation of $(nb^3)^{1/2}(\widehat{\beta}_1-\beta_{1\ast}(u))$ for the uncentered estimator.
\end{minipage}
\end{table}
\begin{table}[htbp]
\centering\small
\caption{Linear NPEE: coverage (\%) of 95\% confidence intervals based on the misspecification robust variance, $u=0.5$}\label{tab:lin6}
\begin{tabular}{ccr rrrr c rrrr}
\toprule
 & & & \multicolumn{4}{c}{Uncentered} & & \multicolumn{4}{c}{Centered}\\
\cmidrule(lr){4-7}\cmidrule(lr){9-12}
$\rho$ & $r$ & $n$ & $\alpha_1$ & $\alpha_2$ & $\beta_1$ & $\beta_2$ & & $\alpha_1$ & $\alpha_2$ & $\beta_1$ & $\beta_2$\\
\midrule
0.5 & 0.0 & 500 & 94.7 & 94.8 & 95.2 & 94.8 & & 94.6 & 94.8 & 95.3 & 94.7\\
 &  & 2000 & 94.3 & 96.4 & 94.4 & 93.7 & & 94.2 & 96.3 & 94.4 & 93.6\\
 &  & 8000 & 94.8 & 94.8 & 93.2 & 94.8 & & 94.8 & 94.8 & 93.2 & 94.9\\
\addlinespace
0.5 & 0.5 & 500 & 93.8 & 94.3 & 93.9 & 93.1 & & 93.6 & 94.0 & 93.8 & 93.3\\
 &  & 2000 & 94.4 & 93.9 & 95.8 & 95.3 & & 94.4 & 94.0 & 95.7 & 95.2\\
 &  & 8000 & 94.8 & 94.9 & 93.6 & 94.7 & & 94.9 & 95.0 & 93.5 & 94.6\\
\addlinespace
0.5 & 0.9 & 500 & 92.9 & 90.6 & 94.2 & 95.0 & & 92.7 & 90.9 & 94.5 & 95.2\\
 &  & 2000 & 94.0 & 92.3 & 95.4 & 94.3 & & 93.9 & 92.4 & 95.2 & 94.3\\
 &  & 8000 & 94.5 & 94.5 & 94.4 & 93.8 & & 94.7 & 94.2 & 94.4 & 94.1\\
\addlinespace
0.9 & 0.0 & 500 & 94.6 & 94.2 & 94.1 & 93.7 & & 94.7 & 94.1 & 94.2 & 94.0\\
 &  & 2000 & 94.3 & 95.7 & 95.8 & 95.1 & & 94.3 & 95.7 & 95.9 & 95.2\\
 &  & 8000 & 94.4 & 95.4 & 94.7 & 93.7 & & 94.4 & 95.4 & 94.7 & 93.7\\
\addlinespace
0.9 & 0.5 & 500 & 94.9 & 93.5 & 95.2 & 95.2 & & 95.0 & 93.1 & 95.1 & 95.3\\
 &  & 2000 & 94.2 & 93.9 & 94.3 & 94.3 & & 94.1 & 93.6 & 94.5 & 94.4\\
 &  & 8000 & 93.8 & 94.6 & 95.1 & 95.0 & & 93.8 & 94.7 & 95.1 & 95.0\\
\addlinespace
0.9 & 0.9 & 500 & 90.5 & 88.7 & 94.0 & 92.0 & & 90.2 & 87.9 & 94.2 & 92.3\\
 &  & 2000 & 91.6 & 92.4 & 94.9 & 93.7 & & 91.7 & 92.4 & 94.9 & 94.0\\
 &  & 8000 & 93.7 & 92.7 & 94.7 & 94.5 & & 94.5 & 92.7 & 94.9 & 94.3\\
 &  & 32000 & 95.2 & 94.1 & 94.0 & 95.4 & & 95.4 & 94.1 & 93.8 & 95.5\\
\bottomrule
\end{tabular}
\par\vspace{1ex}
\begin{minipage}{\linewidth}\footnotesize
Notes: $1000$ replications; bandwidth $\widehat{b}_{us}$. Each estimator is evaluated with respect to its own pseudo-true value; the levels of the two estimators have the same pseudo-true value $h_\ast(u)$, and in this design so do the slopes. Standard errors $(\overline{\Omega}_{n\,\alpha\alpha,jj}/(nb))^{1/2}$ and $(\overline{\Omega}_{n\,\beta\beta,jj}/(nb^3))^{1/2}$ from Theorems \ref{asy-var} and \ref{Th5}. The Monte Carlo standard error of coverage near 95\% is about 0.7.
\end{minipage}
\end{table}

\begin{table}[htbp]
\centering
\caption{Linear NPEE: LLGMM($I$), two-step LLGMM and LLIGMM, $n=2000$}\label{tab:lin3}
\resizebox{\linewidth}{!}{%
\begin{tabular}{ccl rrrrr rrrrr}
\toprule
 & & & \multicolumn{5}{c}{$h_1$} & \multicolumn{5}{c}{$h_2$}\\
\cmidrule(lr){4-8}\cmidrule(lr){9-13}
$\rho$ & $r$ & Estimator & $|h_{1\ast}-h_{10}|$ & $\Delta h_{1\ast}$ & SD & Cov & Unit & $|h_{2\ast}-h_{20}|$ & $\Delta h_{2\ast}$ & SD & Cov & Unit\\
\midrule
0.5 & 0.0 & LLGMM($I$) & 0.000 & 0.000 & 0.055 & 94.6 & 123 & 0.000 & 0.000 & 0.056 & 94.6 & 217 \\
 & & LLGMM(2S) & 0.000 & 0.000 & 0.047 & 94.5 & 7 & 0.000 & 0.000 & 0.053 & 92.7 & 10 \\
 & & LLIGMM & 0.000 & 0.000 & 0.047 & 94.7 & 0 & 0.000 & 0.000 & 0.053 & 93.3 & 0 \\
\addlinespace
0.5 & 0.5 & LLGMM($I$) & 0.011 & 0.082 & 0.054 & 94.9 & 194 & 0.338 & 0.147 & 0.054 & 94.6 & 322 \\
 & & LLGMM(2S) & 0.001 & 0.010 & 0.045 & 92.8 & 29 & 0.421 & 0.019 & 0.050 & 91.6 & 49 \\
 & & LLIGMM & 0.000 & 0.000 & 0.045 & 94.4 & 0 & 0.433 & 0.000 & 0.051 & 93.5 & 0 \\
\addlinespace
0.5 & 0.9 & LLGMM($I$) & 0.020 & 0.148 & 0.051 & 94.4 & 317 & 0.609 & 0.264 & 0.046 & 95.0 & 563 \\
 & & LLGMM(2S) & 0.011 & 0.058 & 0.038 & 86.0 & 147 & 0.695 & 0.126 & 0.042 & 86.8 & 281 \\
 & & LLIGMM & 0.000 & 0.000 & 0.040 & 94.1 & 0 & 0.779 & 0.000 & 0.054 & 92.6 & 0 \\
\addlinespace
0.9 & 0.0 & LLGMM($I$) & 0.000 & 0.000 & 0.054 & 95.3 & 141 & 0.000 & 0.000 & 0.053 & 94.2 & 130 \\
 & & LLGMM(2S) & 0.000 & 0.000 & 0.047 & 94.0 & 5 & 0.000 & 0.000 & 0.052 & 92.9 & 7 \\
 & & LLIGMM & 0.000 & 0.000 & 0.047 & 94.2 & 0 & 0.000 & 0.000 & 0.052 & 93.4 & 0 \\
\addlinespace
0.9 & 0.5 & LLGMM($I$) & 0.020 & 0.181 & 0.053 & 96.0 & 505 & 0.099 & 0.253 & 0.052 & 95.3 & 478 \\
 & & LLGMM(2S) & 0.006 & 0.046 & 0.052 & 91.2 & 96 & 0.183 & 0.070 & 0.057 & 90.5 & 103 \\
 & & LLIGMM & 0.000 & 0.000 & 0.057 & 94.2 & 0 & 0.218 & 0.000 & 0.064 & 94.0 & 0 \\
\addlinespace
0.9 & 0.9 & LLGMM($I$) & 0.035 & 0.325 & 0.050 & 95.6 & 965 & 0.178 & 0.455 & 0.049 & 95.1 & 904 \\
 & & LLGMM(2S) & 0.021 & 0.149 & 0.056 & 86.7 & 272 & 0.264 & 0.248 & 0.057 & 88.7 & 327 \\
 & & LLIGMM & 0.000 & 0.000 & 0.086 & 91.0 & 0 & 0.392 & 0.000 & 0.101 & 89.8 & 0 \\
\bottomrule
\end{tabular}}
\par\vspace{1ex}
\begin{minipage}{\linewidth}\footnotesize
Notes: $1000$ replications; averages over $u\in\{0.25,0.5,0.75\}$. $h_{j\ast}$ is the pseudo-true value of each estimator. $\Delta h_{j\ast}$: change in the pseudo-true value when $X_t$ is replaced by $10X_t$ (expressed in the original units). SD: Monte Carlo standard deviation with $\widehat{b}_{rot}$. Cov: coverage (\%) of the nominal 95\% confidence interval for $h_{j\ast}(u)$ with $\widehat{b}_{us}$, based on the robust variance for LLGMM($I$) and LLIGMM and on the conventional variance for LLGMM(2S). Unit: $100\,E|\widehat{\alpha}_j^{(10X)}-\widehat{\alpha}_j|/\mathrm{SD}(\widehat{\alpha}_j)$, where $\widehat{\alpha}_j^{(10X)}$ is the estimate computed with $10X_t$, in the original units.
\end{minipage}
\end{table}

\clearpage
\begin{table}[htbp]
\centering
\caption{Parametric benchmark: linear SDF $M_{t+1}=a-bR_{m,t+1}$, 25 size and book-to-market portfolios and the T-bill, monthly 1947:01-2025:12}\label{tab:emp-par}
\begin{tabular}{lcccccc}
\toprule
 & $\widehat{a}$ & & $\widehat{b}$ & & $nJ$ & $p$-value\\
\midrule
Two-step GMM & 4.865 & (0.841) & 3.830 & (0.829) & 93.9 & $<10^{-9}$\\
Iterated GMM & 4.955 & (0.870) & 3.919 & (0.856) & 92.3 & $<10^{-9}$\\
 & & [0.897] & & [0.883] & & \\
Centered iterated GMM & 4.955 & (0.870) & 3.919 & (0.856) & 102.2 & $<10^{-9}$\\
 & & [0.897] & & [0.883] & & \\
\bottomrule
\end{tabular}
\par\vspace{1ex}
\begin{minipage}{0.9\linewidth}\footnotesize
Notes: $n=948$, $l=26$ moment conditions with the constant as instrument, 24 degrees of freedom. Conventional standard errors in parentheses; misspecification robust standard errors of \citeasnoun{Hansen2021} in brackets.
\end{minipage}
\end{table}

\clearpage
\begin{table}[htbp]
\centering
\caption{Sensitivity of the conditional SDF estimates on the common interior grid}\label{tab:emp-sensitivity}
\small
\begin{tabular}{lrrrrrr}
\toprule
Test assets / state & Bandwidth & Window & Range of $\widehat b(u)$ & SE ratio & Rej. (U/C) & Max gap\\
\midrule
25 size--value / rank & 0.100 & 189--190 & 0.35--6.25 & 0.79 & 12/13 & 1.05\\
25 size--value / rank & 0.122 & 230--231 & 0.54--6.71 & 0.79 & 13/13 & 0.68\\
25 size--value / rank & 0.150 & 284--285 & 1.64--6.28 & 0.80 & 13/13 & 0.47\\
25 size--value / rank & 0.171 & 325--326 & 2.08--5.61 & 0.83 & 13/13 & 0.46\\
25 size--value / raw & 0.195 & 178--339 & $-0.22$--9.39 & 0.88 & 13/13 & 0.92\\
10 industry / rank & 0.122 & 230--231 & 0.68--6.99 & 0.94 & 0/3 & 0.13\\
\bottomrule
\end{tabular}
\par\vspace{1ex}
\begin{minipage}{0.95\linewidth}\footnotesize
Notes: 13 common evaluation points $u=0.20,0.25,\ldots,0.80$; the raw-state specification is evaluated at the corresponding sample quantiles of the log dividend-price ratio and its bandwidth is expressed in log dividend-price units. All specifications include the Treasury bill. Window: number of observations with positive kernel weights; range and median robust-to-conventional standard error ratio are for the uncentered estimate of the loading $b(u)$. Rej. (U/C): number of nominal pointwise 5\% rejections out of 13 (at the baseline bandwidth the two full-grid non-rejections, $u=0.15$ and $u=0.90$, lie outside the common grid) for the uncentered and centered level-block statistics, respectively (24 degrees of freedom for the 25 size--value portfolios, 9 for the ten industries). Max gap: $\max_u|\widehat b^c(u)-\widehat b(u)|$. All fits converged. These counts are descriptive, not a joint test or serial-correlation-adjusted evidence.
\end{minipage}
\end{table}

\section{Appendix}
\subsection{Proofs of the theorems}\label{App 1}
This section contains all the proofs of the theorems and some additional technical results needed to prove them; the proofs of the propositions are in Section \ref{App-prop}. Throughout, CMT, CLT and w.p.a.1 denote the continuous mapping theorem, the central limit theorem and ``with probability approaching one''. The preliminary lemmas use the scaled local linear coordinates and treat the two moment blocks jointly.

\subsubsection{Preliminary lemmas}
Write $c=b\beta$, $x_t=(U_t-u)/b$, $r_n=(\ln n/(nb))^{1/2}$, and let $\mathcal{T}_n=\mathcal{H}_C\times b\mathcal{H}_C^\prime=\Theta_C$. Throughout these lemmas all suprema over $u$ are over $\mathcal{U}_0$ and all scaled local linear parameters belong to $\mathcal{T}_n$. Products with a kernel supported on $[-1,1]$ are defined to be zero outside its support, so that only local paths in $\mathcal{H}_C^+$ are evaluated.

\begin{lemma}\label{ULLN1}
Suppose \textbf{A1}, \textbf{A3}, \textbf{A5}(iv), \textbf{A7} and \textbf{A8}(i)--(iii) hold. Let $P_t(h)$ be any scalar entry of $\mathcal{P}_t(h)$, or the constant one. Let $L$ be a bounded Lipschitz function supported on $[-1,1]$. Then
\[
\sup_{\theta,u}\left|\frac{1}{nb}\sum_{t=1}^n P_t(\alpha+cx_t)L(x_t)-E\left[\frac{1}{nb}\sum_{t=1}^n P_t(\alpha+cx_t)L(x_t)\right]\right|=O_p(r_n).
\]
The conclusion also holds for products of two primitive entries and for $G_t^2$ under the product-envelope condition \textbf{A11}(iv).
\end{lemma}
\begin{proof}
We prove the result with envelope $E_t=G_t$; for products use $E_t=C G_t^2$, with constants absorbed in the bounds. For $Y_t=P_t(\alpha+cx_t)L(x_t)$ the conditional and joint-density bounds imply $E|Y_t|^s\leq Cb$ and $E|Y_tY_{t+j}|\leq Cb^2$, uniformly in the indices and $j\geq1$. These inequalities continue to hold after truncation at $E_t\leq M_n$ (or $G_t^2\leq M_n$ for products). Writing $d=d_{\mathrm{mix}}$ for the mixing exponent in \textbf{A1} and $p=(s-2)/s$, Davydov's inequality gives
\[
|\Cov(Y_t,Y_{t+j})|\leq C\min(b^2,b^{2/s}j^{-dp}).
\]
Splitting the sum at $\lfloor b^{-\kappa}\rfloor$, for $p/(dp-1)<\kappa<1$, gives $b^{-1}\sum_{j\geq1}|\Cov(Y_t,Y_{t+j})|=o(1)$ uniformly. Consequently the variance of every block of $m$ centered truncated summands is at most $Cmb$.

For the omitted terms, the supremum of the absolute uncentered and expected kernel averages together is bounded by
\[
\frac{C}{nb}\sum_{t=1}^n E_t\mathbf{1}(E_t>M_n,\ U_t\in\mathcal{U}_1)
+\frac{C}{b}E[E_t\mathbf{1}(E_t>M_n,\ U_t\in\mathcal{U}_1)].
\]
Its expectation is $O(b^{-1}M_n^{1-s})=o(r_n)$ by \textbf{A8}(iii), with an immaterial constant rescaling of $M_n$ for products. This controls the supremum of the discarded part by Markov's inequality, without interchanging a pointwise probability bound and a supremum.

Cover the compact parameter set with a grid whose mesh is at most $r_nb$ in each of the $2k$ parameter coordinates and $r_nb^2$ in $u$. Grid centers may be taken in the set. Its cardinality is bounded by $C N_n$, where $N_n=(r_nb)^{-2k}(r_nb^2)^{-1}$. On the grid the centered truncated summands have absolute bound $C M_n$ and block variance at most $C m b$. The strong-mixing Bernstein inequality (Liebscher's inequality as stated in \citeasnoun[Lemma 6]{Hansen2008}; see also \citeasnoun{Kristensen2009}) applied with block length $m_n$ of \textbf{A8}(iii) and threshold $\lambda=L_0\sqrt{nb\ln n}$ gives
\[
\Pr\left(\left|\sum_{t=1}^n(Y_t^{\mathrm{tr}}-EY_t^{\mathrm{tr}})\right|>\lambda\right)
\leq 4\exp\left(-\frac{\lambda^2}{C(nb+\lambda M_nm_n)}\right)
+4\frac{n}{m_n}\alpha_{\mathrm{mix}}(m_n).
\]
Here $\lambda M_nm_n=O(L_0 nb)$ and $m_n\leq\lambda/(C M_n)$ for all sufficiently large $n$. Since $N_n$ is at most polynomial in $n$, choose the fixed constant $L_0$ sufficiently large and use \textbf{A8}(iii) to make the sum of these bounds over the grid converge to zero.

Finally, for two points in the same grid cell, if either kernel is nonzero, both local arguments $x_t$ are bounded by $2$ for large $n$, and the paths differ by at most $C(r_nb+r_nb^2/b)$; outside the union of the two windows both terms are zero. Lipschitz continuity bounds the difference between their kernel averages by
\[
C(r_nb+r_nb^2/b)\frac{1}{nb}\sum_{t=1}^n E_t\mathbf{1}(U_t\in\mathcal{U}_1)=O_p(r_n),
\]
with the same bound for their expectations. The common envelope and the support restriction allow this estimate also when one of the kernels vanishes. This proves the asserted rate.
\end{proof}

\begin{lemma}\label{ULLN2}
Under the assumptions of Lemma \ref{ULLN1} and \textbf{A4}, the first-block sample moment and its derivative with respect to $\alpha$ satisfy
\[
\overline m_n(\theta,u)=\mu(\alpha,u)+O_p(r_n+b^2),\qquad
\overline Q_n(\theta,u)=Q(\alpha,u)+O_p(r_n+b^2).
\]
Furthermore $\overline P_n=(nb)^{-1}\sum_t D_t(\alpha+cx_t)x_tK_t$ is $b\muK\dot Q(\alpha,\beta,u)+O_p(r_n+b^3)$, where $D_t(h)=\partial m(Z_t,h)/\partial h^\tau$. All bounds are uniform.
\end{lemma}
\begin{proof}
Apply Lemma \ref{ULLN1} to $K$ and $xK(x)$. The expectation for any moment with conditional mean times density $A(h,w)$ is $\int A(\alpha+b\beta x,u+bx)L(x)\,dx$. For a smooth $A$, the even kernels retain the constant term with error $O(b^2)$ and the odd kernels retain the linear term with error $O(b^3)$, by \textbf{A4}(iii) and kernel symmetry. This yields the claims.
\end{proof}

\begin{lemma}\label{ULLN3}
Under the assumptions of Lemma \ref{ULLN2} and \textbf{A6}, uniformly,
\[
\overline W_n(\theta,u)^{-1}=W(\alpha,u)^{-1}+O_p(r_n+b^2),\quad
\overline W_n^{(1)}(\theta,u)^{-1}=W^{(1)}(\alpha,u)^{-1}+O_p(r_n+b^2).
\]
\end{lemma}
\begin{proof}
Use Lemma \ref{ULLN1} with $L=K^2,x^2K^2$ and the Taylor expansion in Lemma \ref{ULLN2}; the means converge to $W$ and $W^{(1)}=(\nuKK/\nuK)W$ with error $O(b^2)$. Uniform positive definiteness from \textbf{A6}(i) permits inversion.
\end{proof}

\begin{lemma}\label{ULLN5}
Under the assumptions of Lemma \ref{ULLN3}, uniformly,
\begin{align*}
\overline m_n^{(1)}&=b\muK\dot\mu(\alpha,\beta,u)+O_p(r_n+b^3),\
\frac{\partial\overline m_n^{(1)}}{\partial\alpha^\tau}&=\overline P_n,\
\overline Q_n^{(2)}&:=\frac{1}{nb}\sum_t D_t(\alpha+cx_t)x_t^2K_t\\
&=\muK Q(\alpha,u)+O_p(r_n+b^2).
\end{align*}
In addition, all second derivatives of the two moment blocks and first derivatives of the two weight blocks in the scaled coordinates have uniform limits given by replacing $P_t$ in Lemma \ref{ULLN1} by its conditional mean at $(\alpha,u)$ times $f(u)$ and by integrating the corresponding kernel.
\end{lemma}
\begin{proof}
The three displayed claims follow as in Lemma \ref{ULLN2} with $xK$ and $x^2K$. A derivative with respect to $c$ multiplies the corresponding primitive by $x$; a derivative with respect to $\alpha$ does not. Every second derivative of the moments and first derivative of the weights thus uses only primitives in \textbf{A5}(iv) and bounded Lipschitz kernels of the form $x^jK(x)$ or $x^jK(x)^2$. Lemma \ref{ULLN1} bounds their centered parts. The conditional means are continuous jointly in the parameters and $w$ by the Lipschitz envelope, continuity in $w$ and compactness, giving the claimed uniform expectation limits. In particular, odd kernels have zero limits.
\end{proof}

\begin{lemma}\label{ULLN4}
Under the assumptions of Lemma \ref{ULLN3},
\[
\sup_{\theta,\widetilde\theta,u}|J_n(\theta,\widetilde\theta,u)-J(\alpha,\widetilde\alpha,u)|=O_p(r_n+b^2).
\]
\end{lemma}
\begin{proof}
The first block differs from $J(\alpha,\widetilde\alpha,u)$ by $O_p(r_n+b^2)$ using Lemmas \ref{ULLN2}--\ref{ULLN3} and bounded population quantities; the second block is $O_p((r_n+b)^2)$ by Lemma \ref{ULLN5}. Since $r_n=o(1)$, this is of the required order.
\end{proof}

\begin{lemma}\label{UC}
Under the assumptions of Lemma \ref{ULLN4}, \textbf{A2}(i) and \textbf{A9}, every minimizer $\theta_n=(a_n^\tau,c_n^\tau)^\tau$ of the augmented fixed-weight criterion satisfies
\[
\sup_{\widetilde\theta,u}\|a_n-g(\widetilde\alpha,u)\|=O_p(r_n+b^2).
\]
\end{lemma}
\begin{proof}
Continuity, compactness and the unique interior minimizer in \textbf{A2}(i) imply continuity of $g$, uniform separation of $g$ from the boundary, and a strictly positive uniform objective gap outside every fixed neighbourhood of $g$. The compactness comparison with Lemma \ref{ULLN4} first gives $\sup\|a_n-g\|=o_p(1)$ (not the asserted rate). Thus the level first order condition holds w.p.a.1 even if $c_n$ is on its boundary. Define
\[
F_0(a,\widetilde\alpha,u)=Q(a,u)^\tau W(\widetilde\alpha,u)^{-1}\mu(a,u).
\]
By Lemmas \ref{ULLN2}, \ref{ULLN3} and \ref{ULLN5}, the level half-gradient of $J_n$ differs uniformly from $F_0$ by $O_p(r_n+b^2)$, so $F_0(a_n,\widetilde\alpha,u)=O_p(r_n+b^2)$. Its derivative in $a$ is the symmetric half-Hessian of $J$, uniformly positive definite at $g$ by \textbf{A9}. Continuity and compactness give a uniform positive lower bound throughout a sufficiently small neighbourhood. Integrating that derivative on the segment from $g$ to $a_n$ and using $F_0(g,\widetilde\alpha,u)=0$ yields the stated rate.
\end{proof}

\subsubsection{Proof of the main results}
\begin{proof}[Proof of Theorem \protect \ref{fixed} ]
Fix $u\in\mathcal{U}_0$. By \textbf{A2}(i), the population minimizer is interior, so
\begin{equation}\label{FOC}
F(h,\alpha,u)=\frac{\partial J(h,\alpha,u)}{\partial h}
=2Q(h,u)^\tau W(\alpha,u)^{-1}\mu(h,u)=0
\quad\text{at }h=g(\alpha,u).
\end{equation}
Let $D_J=\partial F/\partial h^\tau$ and $B_J=\partial F/\partial\alpha^\tau$, evaluated at $h=g(\alpha,u)$. The uniform lower bound $D_J\succeq\mathcal C_3 I_k$ in \textbf{A9}, rather than the full column rank condition alone, gives the implicit function theorem and
\begin{equation}\label{IF}
\frac{\partial g(\alpha,u)}{\partial\alpha^\tau}=-D_J^{-1}B_J.
\end{equation}
For a unit vector $z$, write $\dot W_z$ for the directional derivative of $W(\alpha,u)$ with respect to $\alpha$ in direction $z$, so $\mathrm{vec}(\dot W_z)=S(\alpha,u)z$. Differentiation of the inverse gives
\begin{equation}\label{B}
 B_Jz=-2Q^\tau W^{-1}\dot W_z W^{-1}\mu,
\end{equation}
where $Q$ and $\mu$ are evaluated at $g(\alpha,u)$, but $W$ and its derivative are evaluated at the weight argument $\alpha$. By Cauchy--Schwarz and the spectral/Frobenius norm inequality,
\[
\|B_Jz\|\leq 2\|Q^\tau W^{-1/2}\|\,\|W^{-1/2}\dot W_zW^{-1/2}\|_F\,\|W^{-1/2}\mu\|.
\]
The first factor is bounded by $\mathcal C_1^{1/2}$; the squared second factor is
$z^\tau S^\tau(W^{-1}\otimes W^{-1})Sz\leq\mathcal C_2$; and the squared third factor is $J(g(\alpha,u),\alpha,u)$. Consequently \textbf{A9} gives
\[
\sup_{u\in\mathcal{U}_0,\alpha\in\mathcal{H}_C}
\left\|\frac{\partial g(\alpha,u)}{\partial\alpha^\tau}\right\|
\leq
\frac{2}{\mathcal C_3}
\left(\mathcal C_1\mathcal C_2\sup_{u,\alpha}J(g(\alpha,u),\alpha,u)\right)^{1/2}<1.
\]
Since the domain is a closed convex ball, the derivative bound implies contraction with a common modulus. The implicit function theorem is applicable on a neighbourhood of each argument (with derivatives on the boundary interpreted by continuous extension). 
\end{proof}

\begin{proof}[Proof of Corollary \ref{contr}]
Write $\phi=(a,c)$ for the minimizing argument and $\psi=(\widetilde a,\widetilde c)$ for the weight argument, both in $\mathcal T_n$, and $F_n(\phi,\psi,u)=\frac12\partial J_n(\phi,\psi,u)/\partial\phi$. Put $D_n=\partial F_n/\partial\phi^\tau$ and $B_n=\partial F_n/\partial\psi^\tau$. In the following limits $a,\widetilde a$ need not coincide. Define
\[
\delta(a,\widetilde a,u)=W(\widetilde a,u)^{-1}\mu(a,u),\qquad
R_Q(a,u)=\frac{\partial\,\mathrm{vec}(Q(a,u)^\tau)}{\partial a^\tau}.
\]
By the primitive and derivative bounds in Lemmas \ref{ULLN1}--\ref{ULLN5}, uniformly on $\mathcal T_n\times\mathcal T_n\times\mathcal U_0$,
\[
D_n(\phi,\psi,u)=
\begin{bmatrix}D_0(a,\widetilde a,u)&0\\0&D_1(a,\widetilde a,u)\end{bmatrix}+o_p(1),
\qquad
B_n(\phi,\psi,u)=
\begin{bmatrix}B_0(a,\widetilde a,u)&0\\0&0\end{bmatrix}+o_p(1),
\]
where
\begin{align*}
D_0&=Q^\tau W^{-1}Q+(\delta^\tau\otimes I_k)R_Q,\\
D_1&=\muK^2 Q^\tau (W^{(1)})^{-1}Q+\muK(\delta^\tau\otimes I_k)R_Q,\\
B_0&=-Q^\tau(\delta^\tau\otimes W^{-1})S(\widetilde a,u).
\end{align*}
Here $Q,R_Q$ are evaluated at $(a,u)$ and $W,W^{(1)}$ at $(\widetilde a,u)$. Indeed the limiting moment blocks are $(\mu,0)$ and their first derivatives are block diagonal with blocks $Q,\muK Q$; the second $c$-derivative of the first moment block has limit $\muK$ times its second $a$-derivative. All mixed derivatives in $D_n$ vanish in the limit by symmetry. For $B_n$, the $\widetilde c$-derivatives of both weights have odd kernels and zero limits, and the second row also vanishes because it multiplies either the odd first derivative or the odd moment block.

At $a=g(\widetilde a,u)$, $D_0$ is uniformly positive definite by \textbf{A9}, $D_1$ is uniformly positive definite by \textbf{A10}(ii), and $\|D_0^{-1}B_0\|\leq\rho_0<1$ by Theorem \ref{fixed}. These limits are continuous on a compact set. Thus for a fixed sufficiently small neighbourhood of the profile $g(\widetilde a,u)$ the sample fixed-weight Hessian is uniformly positive definite w.p.a.1. Lemma \ref{UC} places every minimizer in a smaller such neighbourhood. The intersection of a ball around $g$ with $\mathcal H_C$, times the convex slope ball $b\mathcal H_C^\prime$, is convex. Hence strict convexity there and the localization of all global minimizers imply a unique global minimizer for each $\psi,u$. The level is interior, but the slope need not be.

We establish the Lipschitz bound without differentiating a constrained minimizer. Fix a small constant $e>0$. By the uniform derivative limits and uniform continuity of the population blocks, there is a deterministic $\zeta>0$ such that w.p.a.1 the following argument applies simultaneously to every pair $\psi_1,\psi_2$ with $\|\psi_1-\psi_2\|\leq\zeta$ and every $u$. Let $\phi_i=g_n(\psi_i,u)$, $d=\phi_1-\phi_2=(d_a,d_c)$ and $\Delta=\psi_1-\psi_2=(\Delta_a,\Delta_c)$. Along the segment joining $(\phi_1,\psi_1)$ and $(\phi_2,\psi_2)$, the diagonal blocks are arbitrarily close (within $e$, after shrinking $\zeta$ and taking $n$ large) to $D_0^*,D_1^*$ and $B_0^*$ at $(g(\widetilde a_2,u),\widetilde a_2,u)$. This follows from Lemma \ref{UC} and continuity of $g$. The other blocks have norm at most $e$. Integrating the derivatives gives
\[
F_n(\phi_1,\psi_1,u)-F_n(\phi_2,\psi_2,u)
=\begin{bmatrix}D_0^* d_a+B_0^*\Delta_a\\D_1^*d_c\end{bmatrix}+R,
\quad \|R\|\leq C e(\|d_a\|+\|d_c\|+\|\Delta_a\|+\|\Delta_c\|).
\]
The level component of the difference is zero by interior optimality. Multiplying it by $(D_0^*)^{-1}$ yields
\[
\|d_a\|\leq\rho_0\|\Delta_a\|+C e(\|d_a\|+\|d_c\|+\|\Delta_a\|+\|\Delta_c\|).
\]
For the slope, the two variational inequalities on the same convex ball give $d_c^\tau[F_{n,c}(\phi_1,\psi_1,u)-F_{n,c}(\phi_2,\psi_2,u)]\leq0$. The uniform positive lower bound on $D_1^*$ therefore gives
\[
\|d_c\|\leq C e(\|d_a\|+\|d_c\|+\|\Delta_a\|+\|\Delta_c\|)
\]
(the inequality is trivial if $d_c=0$). Adding and absorbing the terms in $e$ shows $\|d_a\|+\|d_c\|\leq\rho(\|\Delta_a\|+\|\Delta_c\|)$ with some deterministic $\rho\in(\rho_0,1)$ for sufficiently small $e$. For arbitrary fixed arguments, divide their connecting segment in the convex set $\mathcal T_n$ into subsegments of length at most $\zeta$ and sum the bounds, using that the sum of the lengths in the block norm equals the length of the full segment. Thus the asserted global contraction holds (with $\eta=1$). Banach's theorem on the closed parameter set gives the unique fixed point and the iteration bound.
\end{proof}

\begin{proof}[Proof of Theorem \ref{unif}]
Use the fixed point of Corollary \ref{contr}. Lemma \ref{UC} implies $\sup_u\|\widehat\alpha-g(\widehat\alpha,u)\|=O_p(r_n+b^2)$. Theorem \ref{fixed} and $g(\alpha_\ast,u)=\alpha_\ast$ give
\[
(1-\rho_0)\sup_u\|\widehat\alpha-\alpha_\ast\|
\leq\sup_u\|\widehat\alpha-g(\widehat\alpha,u)\|=O_p(r_n+b^2).
\]
This argument gives the level rate directly, without dividing a joint scaled-parameter error by $b$.

For the slope consider the half-gradient in the scaled coordinate $c$, divided by $b\muK$:
\[
T_n(\theta,\widetilde\theta,u)=\frac{\overline P_n^\tau\overline W_n(\widetilde\theta,u)^{-1}\overline m_n+
\overline Q_n^{(2)\tau}\overline W_n^{(1)}(\widetilde\theta,u)^{-1}\overline m_n^{(1)}}{b\muK}.
\]
By Lemmas \ref{ULLN2}--\ref{ULLN5},
\begin{align*}
T_n(\theta,\widetilde\theta,u)&=\Psi(\alpha,\beta,\widetilde\alpha,u)+O_p(r_n/b+b^2),\\
\Psi(\alpha,\beta,\widetilde\alpha,u)&=\dot Q(\alpha,\beta,u)^\tau W(\widetilde\alpha,u)^{-1}\mu(\alpha,u)
+\muK Q(\alpha,u)^\tau W^{(1)}(\widetilde\alpha,u)^{-1}\dot\mu(\alpha,\beta,u),
\end{align*}
uniformly when $r_n/b=o(1)$. Both terms of $\Psi$ are affine in the unscaled slope. Its coefficients are uniformly Lipschitz in the two level arguments by \textbf{A4}(iii), \textbf{A6} and compactness. Since $\Psi(\alpha_\ast,\beta_\ast,\alpha_\ast,u)=0$ and $\partial\Psi/\partial\beta^\tau=H_{\beta\beta}(u)$ at these level arguments,
\[
T_n(\widehat\theta,\widehat\theta,u)=H_{\beta\beta}(u)(\widehat\beta-\beta_\ast)+O_p(r_n/b+b^2)
\]
uniformly, using the level rate. The fixed point minimizes the fixed criterion on the convex slope ball, so the variational inequality in the feasible direction $b(\beta_\ast-\widehat\beta)$ gives $(\widehat\beta-\beta_\ast)^\tau T_n(\widehat\theta,\widehat\theta,u)\leq0$. Uniform positive definiteness in \textbf{A10}(i) now implies $\sup_u\|\widehat\beta-\beta_\ast\|=O_p(r_n/b+b^2)$. Finally $\beta_\ast$ is continuous by the affine slope equation and the nonsingularity of its continuous coefficient matrix; \textbf{A2}(ii) and compactness give a uniform positive distance from the boundary. Consequently the slope estimate is interior uniformly w.p.a.1. This establishes interiority rather than assuming it in deriving the rate.
\end{proof}

\begin{proof}[Proof of Theorem \ref{normality}]
Fix $u\in\mathcal{U}_0$ and suppress $u$ in sample and population quantities when there is no ambiguity. Write $x_t=(U_t-u)/b$, $D_t(h)=\partial m(Z_t,h)/\partial h^\tau$, $c=\beta^b$, and $\theta_\ast^b=(\alpha_\ast^\tau,b\beta_\ast^\tau)^\tau$. Let $\overline{Q}_n=\partial\overline{m}_n/\partial\alpha^\tau$, $\overline{P}_n=(nb)^{-1}\sum_t D_t(\alpha+cx_t)x_tK_t$, and let $\overline{Q}_n^{(2)}=(nb)^{-1}\sum_t D_t(\alpha+cx_t)x_t^2K_t$. In the coordinates $(\alpha,c)$ the half-gradient of $(\ref{Jn})$, with the weights held fixed and then evaluated at $\widetilde\theta=\theta$, is
\begin{equation}\label{100}
F_n(\theta)=
\begin{bmatrix}
\overline{Q}_n^\tau\overline{W}_n^{-1}\overline{m}_n+
\overline{P}_n^\tau\overline{W}_n^{(1)-1}\overline{m}_n^{(1)}\\
\overline{P}_n^\tau\overline{W}_n^{-1}\overline{m}_n+
\overline{Q}_n^{(2)\tau}\overline{W}_n^{(1)-1}\overline{m}_n^{(1)}
\end{bmatrix}.
\end{equation}
Both moment blocks are needed, including in the stochastic expansion of the second score.

\noindent\textit{Pointwise kernel bounds and joint CLT.}
We first give the probabilistic argument used below. Let $Y_{nt}$ be a scalar linear combination of quantities bounded by $C G_t\mathbf{1}(|U_t-u|\leq b)$, where $G_t$ is the envelope in \textbf{A5}(iv); the same argument applies to any fixed finite collection of indices $u$. Write $p=(s-2)/s$ and denote the mixing exponent in \textbf{A1} by $d_{\mathrm{mix}}$. The conditional moment and joint-density bounds imply $E|Y_{nt}|^s=O(b)$ and $E|Y_{nt}Y_{n,t+j}|=O(b^2)$, uniformly over $j\geq1$. Combining the latter with Davydov's inequality,
\[
|\Cov(Y_{nt},Y_{n,t+j})|\leq C\min\{b^2,b^{2/s}j^{-d_{\mathrm{mix}} p}\}.
\]
Choose $\kappa\in(p/(d_{\mathrm{mix}} p-1),1)$, which is possible by \textbf{A1}. Splitting the lag sum at $\lfloor b^{-\kappa}\rfloor$ gives
\[
\frac1b\sum_{j\geq1}|\Cov(Y_{nt},Y_{n,t+j})|
=O(b^{1-\kappa})+O(b^{-p+\kappa(d_{\mathrm{mix}} p-1)})=o(1).
\]
In particular, the variance of a centered sum over any set of $N$ time indices is $O(Nb)$, and a fixed kernel average has centered part $O_p((nb)^{-1/2})$. These bounds also apply to differences of primitives along the local linear path and at $\alpha_\ast$: their envelope is $C bG_t\mathbf{1}(|x_t|\leq1)$, so the centered difference of the corresponding averages is $O_p(b(nb)^{-1/2})$.

For completeness, the bounds yield a CLT for $S_n=(nb)^{-1/2}\sum_t(Y_{nt}-EY_{nt})$ whenever $b^{-1}\Var(Y_{nt})\to\sigma^2$. In a big-block/small-block construction take
\[
r_n=\lfloor (nb)^{1/2}n^{-\eta}\rfloor,\qquad
s_n=\lfloor r_n/\ln n\rfloor,\qquad
q_n=\lfloor n/(r_n+s_n)\rfloor,
\]
where $\eta>0$ is chosen sufficiently small that $(d_{\mathrm{mix}}+1)((1-\epsilon)/2-\eta)>1$. Such an $\eta$ exists since $1-\epsilon=(4s-4)/(d_{\mathrm{mix}}(s-2)+2s-3)$ and hence $(d_{\mathrm{mix}}+1)(1-\epsilon)>2$. By \textbf{A8}(ii), $q_n\alpha_{\mathrm{mix}}(s_n)\to0$, $s_n/r_n\to0$, and $r_n/n\to0$. The small blocks and the final remainder are negligible in $L^2$, by the variance bound for arbitrary sets of indices.

Truncate the summands at $G_t\leq M_n=n^{\eta/2}$ and recenter. The omitted terms have normalized variance bounded by $O(M_n^{-(s-2)})+o(1)$, using \textbf{A5}(iv) for the diagonal and the preceding lag bound uniformly for the tails. Thus the truncation changes $S_n$ by $o_p(1)$. For the retained terms the absolute value of each normalized big-block sum is at most $C r_n M_n/(nb)^{1/2}=o(1)$. The Lindeberg condition therefore holds for the independent big-block array, and its sum of variances tends to $\sigma^2$ since $q_n r_n/n\to1$ and the nonzero-lag covariances, divided by $b$, sum to $o(1)$. The mixing characteristic-function bound for blocks separated by $s_n$ indices is at most $16(q_n-1)\alpha_{\mathrm{mix}}(s_n)=o(1)$ (\citeasnoun{Volkonskii1959}). The Lindeberg--Feller theorem and the truncation and small-block bounds give $S_n\overset d\to N(0,\sigma^2)$. Applying this argument to scalar linear combinations gives the joint version by the Cram\'er--Wold device.

We also need consistency of kernel averages of the primitives in \textbf{A5}(iv), uniformly over the finite-dimensional parameter set at this fixed $u$. For any fixed mesh size, a finite covering of the compact level parameter set, the pointwise variance bound, and convergence of the expectations give convergence at the grid points. The Lipschitz envelope bounds the error between grid points by the mesh size times $(nb)^{-1}\sum_t G_t\mathbf{1}(|x_t|\leq1)=O_p(1)$. Replacing the level by $\alpha+cx_t$ costs at most $O_p(b)$, uniformly for $c\in b\mathcal{H}_C^\prime$. Letting the mesh tend to zero after $n$ tends to infinity proves the required uniform-in-parameter $o_p(1)$ bounds at fixed $u$. The limits of the primitive averages follow by differentiation under the conditional expectation, \textbf{A4}, and kernel symmetry. In particular, this step does not use a uniform-in-$u$ rate or the sample contraction result.

\noindent\textit{Score expansion.}
Put $t_n=(nb)^{-1/2}$ and write $\Delta A_n=A_n-E A_n$ for a primitive sample average evaluated at $\theta_\ast^b$. At this value, Taylor expansion along $\alpha_\ast+\beta_\ast(w-u)$ gives
\begin{align*}
E\overline{m}_n&=\mu+b^2B_m+o(b^2),&
E\overline{Q}_n&=Q+b^2B_Q+o(b^2),\\
E\overline{W}_n&=W+b^2B_W+o(b^2),&
E\overline{W}_n^{(1)}&=W^{(1)}+O(b^2),\\
E\overline{P}_n&=b\muK\dot Q+O(b^3),&
E\overline{m}_n^{(1)}&=b\muK\dot\mu+O(b^3),\\
E\overline{Q}_n^{(2)}&=\muK Q+O(b^2).
\end{align*}
The centered terms are $O_p(t_n)$, by the preceding pointwise variance bound. By $nb^5=O(1)$, $b^2=O(t_n)$, so all quadratic products of deviations in the level equation other than the product of the two $O(b)$ odd means are $o_p(t_n)$. In particular,
\[
\overline{W}_n^{-1}=W^{-1}-W^{-1}(\overline{W}_n-W)W^{-1}+o_p(t_n).
\]
Since $Q^\tau W^{-1}\mu=0$, the first score in $(\ref{100})$ becomes
\begin{align*}
F_{n,\alpha}(\theta_\ast^b)
={}&b^2\big[Q^\tau W^{-1}B_m+B_Q^\tau\delta_\ast-Q^\tau W^{-1}B_W\delta_\ast
+\muK^2\dot Q^\tau W^{(1)-1}\dot\mu\big]\\
&+Q^\tau W^{-1}\Delta\overline{m}_n+
(\Delta\overline{Q}_n)^\tau\delta_\ast-
Q^\tau W^{-1}\Delta\overline{W}_n\delta_\ast+o_p(t_n).
\end{align*}
Here the second moment block contributes $b^2 B_s$ to the bias; its centered random terms are $O_p(bt_n+t_n^2)=o_p(t_n)$.

For the second score, the leading deterministic term is
\[
b\muK\left(\dot Q^\tau\delta_\ast+\muK Q^\tau W^{(1)-1}\dot\mu\right)=0
\]
by $(\ref{slope-eq})$, and the remaining deterministic terms are $O(b^3)=o(t_n)$. Unlike in the level score, both augmented moment blocks have leading stochastic terms:
\[
F_{n,c}(\theta_\ast^b)=(\Delta\overline{P}_n)^\tau\delta_\ast+
\muK Q^\tau W^{(1)-1}\Delta\overline{m}_n^{(1)}+o_p(t_n).
\]
The errors from using the estimated weights in this score are $O_p(bt_n+t_n^2)$ and hence negligible. These expansions are stochastic expansions of products, not assertions about expectations of inverse random matrices.

Define $\psi_{t,\alpha}=a_t(u)K_t-c_t(u)K_t^2$ and $\psi_{t,\beta}=e_t(u)x_tK_t/\muK$, where $a_t,c_t,e_t$ are the quantities in $(\ref{Sigma-u})$ and $(\ref{Hbb})$. The Lipschitz-envelope bound justifies replacing the local linear path by $\alpha_\ast$ in the centered terms (the change is $O_p(bt_n)$). Thus
\begin{equation}\label{F}
\begin{bmatrix} F_{n,\alpha}(\theta_\ast^b)\\ F_{n,c}(\theta_\ast^b)/\muK\end{bmatrix}
=b^2\begin{bmatrix}\mathrm{bias}_\alpha(u)\\0\end{bmatrix}
+\frac1{nb}\sum_{t=1}^n
\begin{bmatrix}\psi_{t,\alpha}-E\psi_{t,\alpha}\\\psi_{t,\beta}-E\psi_{t,\beta}\end{bmatrix}
+o_p(t_n).
\end{equation}

\noindent\textit{Existence, identification and linearization at fixed $u$.}
Let $G_n(\theta)=\partial F_n(\theta)/\partial\theta^\tau$ be the total derivative, i.e. including the effect of updating the weight matrix. The uniform-in-parameter primitive convergence proved above and the identities $\int K=1$, $\int xK(x)dx=\int xK(x)^2dx=0$, and $\int x^2K(x)dx=\muK$ imply, uniformly whenever $\alpha\to\alpha_\ast$, $c\in b\mathcal{H}_C^\prime$,
\[
G_n(\theta)=\mathcal H(u)+o_p(1),\qquad
\mathcal H(u)=\begin{bmatrix} H(u)&0\\0&\muK H_{\beta\beta}(u)\end{bmatrix}.
\]
Indeed the upper-left derivative is the derivative of $Q^\tau W^{-1}\mu$, including the weight derivative, which gives $(\ref{H-u})$. In the lower-right block the derivative of $\overline P_n$ contributes $\muK(\delta_\ast^\tau\otimes I_k)R_Q$, and that of $\overline m_n^{(1)}$ contributes $\muK^2 Q^\tau W^{(1)-1}Q$. The other terms vanish in this block, since their factors include a kernel average with an odd kernel and zero leading mean. For the same reason, both off-diagonal derivatives tend to zero. All limits are in the scaled coordinates $(\alpha,c)$.

Assumption \textbf{A10} gives invertibility of $\mathcal H$. By $(\ref{F})$, $F_n(\theta_\ast^b)=O_p(t_n)$, and $t_n/b=(nb^3)^{-1/2}\to0$. Choose a deterministic $R_n\to\infty$ so slowly that $R_nt_n/b\to0$. With probability approaching one, the ball of radius $R_nt_n$ about $\theta_\ast^b$ lies in the interior of $\Theta_C$ by \textbf{A2}, and the map $\theta\mapsto\theta-\mathcal H^{-1} F_n(\theta)$ is a contraction mapping this ball into itself: its derivative is $o_p(1)$ there, and the displacement at the centre is $O_p(t_n)$. Its unique root in the ball satisfies $\|\widehat\theta-\theta_\ast^b\|=O_p(t_n)$.

To verify that this root is an LLIGMM fixed point rather than just a stationary point, fix the weights at the root. Uniform convergence of the objective over $\Theta_C$ to $J(\alpha,\alpha_\ast,u)$ follows from the primitive convergence. All global minimizers' level components must approach $\alpha_\ast$ by \textbf{A2}(i). On a sufficiently small convex neighbourhood of $\alpha_\ast$ times $b\mathcal{H}_C^\prime$, the fixed-weight half-Hessian converges, as the neighbourhood shrinks, to $\operatorname{diag}(D_0,\muK H_{\beta\beta}(u))$, where $D_0=\tfrac12\partial^2 J(h,\alpha_\ast,u)/\partial h\partial h^\tau|_{h=\alpha_\ast}$. Both blocks are positive definite by \textbf{A9} and \textbf{A10}. Consequently the criterion is strictly convex there w.p.a.1, and the interior root is its unique global minimizer.

In fact any fixed point at this $u$ must have level converging to $\alpha_\ast$. To see this, apply the same uniform-in-parameter objective convergence for any fixed weights, now to $J(\alpha,\widetilde\alpha,u)$, compactness and the unique minimizers in \textbf{A2}(i). The level component of a fixed point then differs from $g(\widehat\alpha,u)$ by $o_p(1)$ uniformly over such points; Theorem \ref{fixed} yields the claim. Suppose a second fixed point $\theta'=(\alpha',c')$ exists. Put $d=\theta'-\widehat\theta=(d_\alpha,d_c)$, where here $d_\alpha$ denotes the level displacement. Its level is interior w.p.a.1, so both level scores vanish. Integrating $G_n$ along the segment gives $0=(H+o_p(1))d_\alpha+o_p(1)d_c$, hence $\|d_\alpha\|\leq o_p(1)\|d_c\|$. The first order inequality for its constrained slope minimum, evaluated in the feasible direction $\widehat c-c'$, implies $d_c^\tau F_{n,c}(\theta')\leq0$. But the same segment expansion, $F_{n,c}(\widehat\theta)=0$, and positive definiteness of $H_{\beta\beta}$ give $d_c^\tau F_{n,c}(\theta')\geq (C+o_p(1))\|d_c\|^2$ for some $C>0$. Thus $d_c=0$ and $d_\alpha=0$ w.p.a.1. This establishes pointwise existence and uniqueness. Local convergence of the iteration also follows from the implicit function theorem: the derivative of the fixed-weight minimizer map at the root converges to $\operatorname{diag}(\partial g(\alpha_\ast,u)/\partial\alpha^\tau,0)$ in the scaled coordinates, since the fixed-weight half-Hessian has the positive definite diagonal limits given above and the cross derivative with respect to the weight argument has zero limiting slope row and column. Theorem \ref{fixed} gives its norm strictly below one, so the algorithm converges when initialized sufficiently close to the root. This local argument does not assert convergence from arbitrary starting values.

An integral mean-value expansion of $F_n(\widehat\theta)=0$ about $\theta_\ast^b$ now gives
\[
\begin{bmatrix}\widehat\alpha-\alpha_\ast\\ \widehat c-b\beta_\ast\end{bmatrix}
=-\mathcal H(u)^{-1} F_n(\theta_\ast^b)+o_p(t_n).
\]

\noindent\textit{Limiting distribution.}
By iterated expectation and the continuity of conditional second moments in \textbf{A5}(iv),
\[
\frac{1}{b}\Var\begin{pmatrix}\psi_{t,\alpha}\\\psi_{t,\beta}\end{pmatrix}
\longrightarrow
\begin{bmatrix}\Sigma(u)&0\\0&\Sigma_{\beta\beta}(u)\end{bmatrix}.
\]
The diagonal blocks follow from integrating $K^2,K^3,K^4$ and $x^2 K(x)^2$, respectively, and are exactly $(\ref{Sigma-u})$ and $(\ref{Hbb})$. The off-diagonal limit is zero, since $\int xK(x)^2dx=\int xK(x)^3dx=0$. The centering of the one-observation scores does not change these limits, since their means are $O(b)$. The joint CLT above and $(\ref{F})$ therefore yield
\[
\begin{bmatrix}
(nb)^{1/2}(\widehat\alpha-\alpha_\ast-b^2 B_\alpha)\\
(nb^3)^{1/2}(\widehat\beta-\beta_\ast)
\end{bmatrix}
\overset d\longrightarrow N\left(0,
\begin{bmatrix}
\Omega_{\alpha\alpha}(u)&0\\0&\Omega_{\beta\beta}(u)
\end{bmatrix}\right),
\]
where the factor $\muK$ in the second block of $\mathcal H$ is cancelled by the score normalization in $(\ref{F})$. This proves the result.
\end{proof}

\begin{proof}[Proof of Theorem \ref{asy-var}]
The level convergence in Theorem \ref{unif}, boundedness of $\widehat\beta$ and the primitive bounds in Lemmas \ref{ULLN1}--\ref{ULLN5} imply that $\overline Q_n,\overline W_n,\overline m_n,\overline R_{Qn},\overline S_n$ at $(\widehat\theta,u)$ converge uniformly to $Q,W,\mu,R_Q,S$ evaluated at the pseudo-true level. In particular $\widehat\delta_n\to\delta_\ast$ uniformly in probability. Every matrix in the displayed formula for $\overline H_n$ therefore converges uniformly to its counterpart in $(\ref{H-u})$. This proves $\sup_u\|\overline H_n-H(u)\|=o_p(1)$ without taking third derivatives of the score.

For the covariance estimator, $a_t(u),c_t(u)$ in $(\ref{Sigma-u})$ and their sample versions are linear combinations of entries of $m_t,D_t,v_tv_t^\tau$, with bounded population coefficients and uniformly consistent estimated coefficients. Let $P_t^0=P_t(\alpha_\ast(u))$ and $\widehat P_t=P_t(\widehat\alpha+\widehat c x_t)$ for any such entry. On $|x_t|\leq1$,
\[
|\widehat P_t-P_t^0|\leq G_t\big(\|\widehat\alpha-\alpha_\ast\|+\|\widehat c\|\big).
\]
The product-envelope assumption and Lemma \ref{ULLN1} applied to products (including the envelope $G_t^2$, which is constant as a function of $h$) give a uniformly $O_p(1)$ bound for $(nb)^{-1}\sum_t G_t^2(K_t^2+K_t^4)$. Hence replacing estimated coefficients and local paths in $\overline\Sigma_n$ by their population counterparts changes it by $o_p(1)$ uniformly: expand the three products $a_ta_t^\tau$, $a_tc_t^\tau+c_ta_t^\tau$ and $c_tc_t^\tau$ and use the preceding Lipschitz bound. In the resulting expression, apply the product version of Lemma \ref{ULLN1} with $L=K^2,K^3,K^4$. The conditional cross-moment continuity in \textbf{A5}(iv), the product envelope and compactness imply joint uniform continuity of the cross moments. Thus their expectations converge uniformly to $f(u)$ times the corresponding conditional cross moments at $\alpha_\ast(u)$ multiplied by the kernel integrals. This is exactly $\Sigma(u)$ in $(\ref{Sigma-u})$. No lagged covariance term is required because the lag sum is $o(b)$, as shown in the proof of Theorem \ref{normality}. We obtain $\sup_u\|\overline\Sigma_n-\Sigma(u)\|=o_p(1)$. Uniform nonsingularity in \textbf{A10}(i) and matrix inversion now imply the conclusion.

For the slope, the same primitive bounds applied to the plug-in formula for $H_{\beta\beta}$ give $\overline H_{\beta\beta,n}\to H_{\beta\beta}$ uniformly. Apply the same product argument to $\widehat e_t^{\otimes2}$ with kernel $x^2K(x)^2$. This gives $\overline\Sigma_{\beta\beta,n}\to\Sigma_{\beta\beta}$ uniformly by $(\ref{Hbb})$, and inversion gives the stated uniform consistency of the slope sandwich estimator.
\end{proof}

\begin{proof}[Proof of Theorem \ref{Th5}]
Write $L_j(x)=x^{2j}K(x)^2$ and $\nu_j=\int L_j(x)dx$, so $\nu_0=\nuK$ and $\nu_1=\nuKK$. The weight and its centering correction are functions of three primitive averages,
\[
\overline W_j^c=\overline W_j-\varpi_j\varpi_j^\tau/\kappa_j.
\]
Their probability limits, uniformly in the level and scaled slope arguments at fixed $u$, are $\nu_j E(vv^\tau\mid U_t=u)f(u)$, $\nu_j A$ and $\nu_j f(u)$, respectively. The denominators converge to strictly positive constants. Lemma \ref{ULLN1} applies to $L_j$, with primitives $vv^\tau,v,1$, and also to the first derivatives of the first two primitives. It gives the same uniform stochastic rate $O_p(r_n)$ as for the uncentered weights under \textbf{A8}(iii). With the smoothness of \textbf{A4}(iii), \textbf{A12}(i), and symmetry, the mean errors of all three averages (before forming the ratio) are $O(b^2)$. Consequently both centered weight blocks converge uniformly at rate $O_p(r_n+b^2)$ to $W^c,W^{(1)c}$, and have uniformly consistent level derivatives. First derivatives in the scaled weight slope coordinate multiply the primitive kernels by $x$ and have zero limiting means. The quotient rule therefore gives zero limiting scaled slope derivatives for the centered weights as well. Uniform positive definiteness and the bounded inverse follow from \textbf{A12}(i). The corresponding pointwise statements, including uniform-in-parameter consistency at fixed $u$, follow from the variance and compactness argument of Theorem \ref{normality}; they do not require \textbf{A8}(iii).

For the uniform conclusions of the theorem, the criterion convergence and derivative limits of Lemmas \ref{ULLN3}--\ref{UC} thus hold with the new weights, and the moment blocks are unchanged. In the proof of Corollary \ref{contr}, the limiting matrices $D_0,D_1,B_0$ now use $W^c,W^{(1)c},S^c$, with all other displayed terms as in that proof. Their diagonal curvature bounds and contraction modulus follow from centered \textbf{A9}, \textbf{A10}(ii) in \textbf{A12}. The same localization of all global minimizers and slope variational inequalities prove the uniform contraction without imposing interiority of the minimizing slope. The proof of Theorem \ref{unif} applies to these matrices and the centered profile, giving $O_p(r_n+b^2)$ for the level. Dividing the scaled slope score by $b\muK$ gives the centered version of $\Psi$ with error $O_p(r_n/b+b^2)$. The uniform positive slope Hessian and the variational inequality give the centered slope rate and, when $r_n/b=o(1)$, interiority.

For the pointwise distribution set $t_n=(nb)^{-1/2}$ and evaluate the primitives at $\theta_{\ast}^{b,c}=(\alpha_\ast^{c\tau},b\beta_\ast^{c\tau})^\tau$. Notation in the following expansion uses these centered targets. In the first weight block the three expectations are
\[
\begin{aligned}
E\overline W_0&=W+b^2\frac{\nuKK}{2\nuK}\ddot W+o(b^2),\\
E\varpi_0&=\nuK A+b^2\frac{\nuKK}{2}\ddot A+o(b^2),\\
E\kappa_0&=\nuK f+b^2\frac{\nuKK}{2}f''+o(b^2).
\end{aligned}
\]
Write $\Delta X=X-EX$. Since $b^2=O(t_n)$ and the centered primitive errors are $O_p(t_n)$, a first-order expansion of the smooth ratio yields
\[
\begin{aligned}
\overline W_0^c-W^c
={}&b^2B_W^c+\Delta\overline W_0
-\Delta\varpi_0\,V_0^\tau-V_0\Delta\varpi_0^\tau
+V_0V_0^\tau\Delta\kappa_0+o_p(t_n).
\end{aligned}
\]
The deterministic correction is exactly $(\ref{BW-centered})$ by substitution of the three expectations. The random part is the centered average of $(v_t-V_0)(v_t-V_0)^\tau K_t^2$. Replacing the local linear path by the fixed level $\alpha_\ast^c$ in this centered part changes it by $O_p(bt_n)$, by the Lipschitz-envelope and split-lag bounds from Theorem \ref{normality}. For block 1, $\overline W_1^c-W^{(1)c}=O_p(b^2+t_n)$. No expansion of its bias coefficient is needed because this weight is multiplied in the level half-score by the two odd averages (both of order $b+t_n$). Its error in the slope half-score is also negligible, of order $O_p((b+t_n)(b^2+t_n))=o_p(t_n)$.

In the scaled coordinates the half-gradient $F_n^c$ at the centered fixed point is $(\ref{100})$ with the two weights centered. Use the preceding expansion, along with the unchanged moment Taylor expansions in the proof of Theorem \ref{normality}. The deterministic slope term of order $b$ vanishes by the centered version of $(\ref{slope-eq})$; its $O(b^3)$ remainder is $o(t_n)$. The level deterministic term is $b^2\mathrm{bias}_\alpha^c$, including the product $b^2\muK^2\dot Q^\tau(W^{(1)c})^{-1}\dot\mu$. Thus
\[
\begin{bmatrix}F_{n,\alpha}^c(\theta_\ast^{b,c})\\
F_{n,\beta^b}^c(\theta_\ast^{b,c})/\muK\end{bmatrix}
=b^2\begin{bmatrix}\mathrm{bias}_\alpha^c\\0\end{bmatrix}
+\frac1{nb}\sum_t
\begin{bmatrix}
\psi_{t,\alpha}^c-E\psi_{t,\alpha}^c\\
\psi_{t,\beta}^c-E\psi_{t,\beta}^c
\end{bmatrix}+o_p(t_n),
\]
with $\psi_{t,\alpha}^c=a_t^c K_t-c_t^c K_t^2$ and $\psi_{t,\beta}^c=e_t^c x_tK_t/\muK$. All these scores are bounded by $C G_t\mathbf1(|x_t|\leq1)$ by \textbf{A5}(iv) (the shifted outer product is a linear combination of the primitives). The mean and conditional second moments are continuous at $u$ by the same assumption. The pointwise big-block/small-block argument of Theorem \ref{normality} therefore applies, including to joint linear combinations of these scores and the uncentered scores at the same limiting level when $v=m$. The diagonal covariance limits are $\Sigma^c,\Sigma_{\beta\beta}^c$, and the cross block is zero by odd kernel parity.

Finally the total derivative of $F_n^c$ converges near the centered level to $\operatorname{diag}(H^c,\muK H_{\beta\beta}^c)$, by the quotient-rule derivative limits above and the primitive derivative argument for $(\ref{100})$. This matrix is nonsingular by \textbf{A12}(ii). The fixed Hessian is positive definite locally by centered \textbf{A9} and \textbf{A10}(i). Because $t_n/b\to0$, the ball and interior-root argument in the proof of Theorem \ref{normality} applies at $\theta_\ast^{b,c}$, and centered \textbf{A2} localizes the global fixed minimizer to this curvature neighbourhood. It follows that this root is a locally unique interior centered fixed point w.p.a.1, and the integral Taylor identity gives
\[
\begin{bmatrix}\widehat\alpha^c-\alpha_\ast^c-b^2 B_\alpha^c\\
b(\widehat\beta^c-\beta_\ast^c)\end{bmatrix}
=-\frac1{nb}\sum_t
\begin{bmatrix}
(H^c)^{-1}(\psi_{t,\alpha}^c-E\psi_{t,\alpha}^c)\\
(H_{\beta\beta}^c)^{-1}(\psi_{t,\beta}^c-E\psi_{t,\beta}^c)
\end{bmatrix}+o_p(t_n).
\]
This gives the asserted limit. In the uniform plug-in covariance calculation, $\varpi_0(\widehat\theta^c)/\kappa_0\to_p V_0(\alpha_\ast^c,u)$ uniformly (the scaled slope lies in a shrinking ball). The sample derivative of the ratio also converges uniformly as established above. Products of the shifted primitives are finite sums of the original products with uniformly bounded, uniformly consistent coefficients. The product envelope and Lemma \ref{ULLN1} under \textbf{A11}(iv) then give the covariance consistency by the same Cauchy--Schwarz and uniform conditional-moment argument as in Theorem \ref{asy-var}; the centered nonsingularity conditions justify matrix inversion.
\end{proof}

\subsection{Proofs of the propositions}\label{App-prop}
This section contains the proofs of Propositions \ref{sobolev}-\ref{ptrue-lin}, in the order in which they appear in the text.

\begin{proof}[Proof of Proposition \ref{sobolev}]
On a bounded interval, the Rellich-Kondrachov theorem \cite[Theorem 6.3]{Adams2003} gives a compact embedding $W^{p,q}(\mathcal{U})\hookrightarrow C^2(\mathcal{U})$ whenever $p-1/q>2$. The embedding is continuous, which gives (ii) and (iii), with $C_E$ equal to $\sqrt{k}$ times its operator norm; the bound on $\Vert h^\prime(u)\Vert$ in (ii) gives $\mathcal{H}_C^\prime$. For (i), the closed ball in $W^{p,q}$ is weakly compact because $W^{p,q}$ is reflexive for $1<q<\infty$, and a compact linear operator maps weakly compact sets into norm compact sets, so the image of the ball is compact in $C^2(\mathcal{U})$.
\end{proof}

\begin{proof}[Proof of Proposition \ref{popprob}]
Fix $\widetilde{\theta}$ and write $\theta=[\alpha^\tau,b\beta^\tau]^\tau$. By iterated expectations, a change of variable, \textbf{A4}(iii) and the symmetry of $K$, uniformly in $\theta\in\Theta_C$ and $u\in\mathcal{U}_0$: $E\overline{m}_n(\theta,u)=\mu(\alpha,u)+O(b^2)$, $E\overline{m}_n^{(1)}(\theta,u)=b\muK\dot{\mu}(\theta,u)+O(b^3)$, $E\,\partial\overline{m}_n/\partial\alpha^\tau=Q(\alpha,u)+O(b^2)$, $E\,\partial\overline{m}_n/\partial\beta^\tau=b^2\muK\dot{Q}(\theta,u)+O(b^4)$ (all with remainders of the stated order by \textbf{A4}(iii)), $E\,\partial\overline{m}_n^{(1)}/\partial\alpha^\tau=b\muK\dot{Q}(\theta,u)+O(b^3)$, $E\,\partial\overline{m}_n^{(1)}/\partial\beta^\tau=b\muK Q(\alpha,u)+O(b^3)$, $E\overline{W}_n(\widetilde{\theta},u)=W(\widetilde{\alpha},u)+O(b^2)$ and $E\overline{W}_n^{(1)}(\widetilde{\theta},u)=W^{(1)}(\widetilde{\alpha},u)+O(b^2)$. Hence the first order condition of $J_b$ with respect to $\alpha$ is $Q(\alpha,u)^\tau W(\widetilde{\alpha},u)^{-1}\mu(\alpha,u)+O(b^2)=0$, whose solution is $g(\widetilde{\alpha},u)+O(b^2)$ by \textbf{A2}(i), \textbf{A6} and the implicit function theorem; since $g(\cdot,u)$ is a contraction with constant $\rho_0<1$ (Theorem \ref{fixed}), the fixed point satisfies $\Vert\alpha_b(u)-\alpha_\ast(u)\Vert\leq O(b^2)/(1-\rho_0)$. The first order condition with respect to $\beta$, divided by $b^2\muK$, is
\[
\dot{Q}(\theta,u)^\tau W(\widetilde{\alpha},u)^{-1}\mu(\alpha,u)+\muK Q(\alpha,u)^\tau W^{(1)}(\widetilde{\alpha},u)^{-1}\dot{\mu}(\theta,u)+O(b^2)=0,
\]
which at $\alpha=\widetilde{\alpha}=\alpha_b(u)$ equals $(\ref{slope-eq})$ plus $O(b^2)$, because $\alpha_b(u)=\alpha_\ast(u)+O(b^2)$; the odd terms of the expansions vanish by the symmetry of $K$, and the remainders are $O(b^2)$ relative to the leading terms by \textbf{A4}(iii). The Jacobian of $(\ref{slope-eq})$ with respect to $\beta$ is $H_{\beta\beta}(u)$ in $(\ref{Hbb})$, which is nonsingular by \textbf{A10}, so $\beta_b(u)=\beta_\ast(u)+O(b^2)$ by \textbf{A2}(ii) and the implicit function theorem. Finally, expanding the first order condition with respect to $\alpha$ around $\theta_\ast(u)$ to order $b^2$ gives the expansions computed in the proof of Theorem \ref{normality}, so that its value at $\theta_\ast(u)$ is $b^2\mathrm{bias}_\alpha(u)+o(b^2)$; the effect of $\beta_b-\beta_\ast=O(b^2)$ on it is $O(b^4)$, and its derivative with respect to $\alpha$, including the dependence of the weight matrix on $\widetilde{\alpha}=\alpha$, is $H(u)+O(b^2)$. Hence $\alpha_b(u)-\alpha_\ast(u)=-H(u)^{-1}b^2\mathrm{bias}_\alpha(u)+o(b^2)=b^2B_\alpha(u)+o(b^2)$.
\end{proof}

\begin{proof}[Proof of Proposition \ref{slope}]
(i) If $\mu(h_0(w),w)=0$ for $w$ near $u$, then $J(h_0(u),\widetilde{\alpha},u)=0$ for every $\widetilde{\alpha}$, so $\alpha_\ast(u)=h_0(u)$ by \textbf{A2}(i), and differentiating the identity gives $\dot{\mu}(\alpha_\ast,h_0^\prime(u),u)=Q(\alpha_\ast,u)h_0^\prime(u)+\partial\mu(\alpha_\ast,w)/\partial w|_{w=u}=0$. Hence $\beta=h_0^\prime(u)$ solves $(\ref{slope-eq})$, and it is the unique solution by \textbf{A2}(ii). (ii) The fixed point $\alpha_\ast(w)$ solves $\alpha-g(\alpha,w)=0$, whose Jacobian $I_k-\partial g(\alpha,w)/\partial\alpha^\tau$ is nonsingular by Theorem \ref{fixed}; $g$ is continuously differentiable by \textbf{A2}(i), \textbf{A4} and \textbf{A6} and the implicit function theorem applied to its first order conditions, so $h_\ast=\alpha_\ast$ is differentiable. Differentiating the identity $Q(h_\ast(w),w)^\tau W(h_\ast(w),w)^{-1}\mu(h_\ast(w),w)=0$ at $w=u$, and using $dA(h_\ast(w),w)/dw|_{w=u}=\dot{A}(\alpha_\ast,h_\ast^\prime(u),u)$, gives $(\ref{hstar-prime})$. If $\mu(\alpha_\ast,u)=0$, then, since $W^{(1)}=(\nuKK/\nuK)W$, both $(\ref{slope-eq})$ and $(\ref{hstar-prime})$ reduce to $Q(\alpha_\ast,u)^\tau W(\alpha_\ast,u)^{-1}(Q(\alpha_\ast,u)\beta+\partial\mu(\alpha_\ast,w)/\partial w|_{w=u})=0$, which has a unique solution by \textbf{A6}(ii), so $\beta_\ast(u)=h_\ast^\prime(u)$.
\end{proof}

\begin{proof}[Proof of Proposition \ref{inference}]
The first part follows by the consistency of $\overline{\Omega}_{n \alpha \alpha}(\widehat{\theta},u)$ and the undersmoothing condition; for the second conclusion note that by Slutsky's theorem
\[
(nb)^{1/2}L(\widehat{\alpha}-h_\ast(u)) \overset{d}{\rightarrow}N(0, L\Omega(u)_{\alpha \alpha}L^\tau)
\]
hence the conclusion follows by the consistency of $\overline{\Omega}_{n\alpha \alpha}(\widehat{\theta},u)$, CMT and a standard result on quadratic forms in normal random vectors.
\end{proof}

\begin{proof}[Proof of Proposition \ref{invariance}]
\emph{(i).} Positivity of $d_j$ follows by congruence of $\overline W_j^c$ with $\overline W_j^{-1/2}$: the rank-one matrix subtracted from the identity has only one possibly nonzero eigenvalue, $\varpi_j^\tau\overline W_j^{-1}\varpi_j/\kappa_j<1$. The Sherman--Morrison formula gives
\[
(\overline W_j^c)^{-1}=\overline W_j^{-1}+
\frac{\overline W_j^{-1}\varpi_j\varpi_j^\tau\overline W_j^{-1}}{d_j}.
\]
Substitution in each block of the criterion gives the identity. The sufficient minimizer statement follows from the nonnegative corrections, which are zero at the uncentered minimizer. At a common interior fixed point both fixed-weight gradients vanish, so their half-gradient difference is $(\ref{dg})$. The converse under convexity follows from the first order sufficient condition, followed by uniqueness of the centered fixed point. Interiority is required for the stated equality of gradients; a constrained minimum need not have zero gradient.

\emph{(ii).} At a fixed $(a,u)$, $v=m$ implies $A=\mu$ and $W^c=W-\nuK\mu\mu^\tau/f$. The Sherman--Morrison formula gives $q(a,u)>0$ and the first identity in $(\ref{same-level})$. To establish equality of the minimizer fixed points, not merely stationarity, note the Loewner-order bound
\[
(W^c(a,u))^{-1}\preceq q(a,u)^{-1} W(a,u)^{-1},
\]
which follows by diagonalizing the rank-one update after congruence with $W(a,u)^{-1/2}$. Equality holds in its quadratic form applied to $\mu(a,u)$. If $a=\alpha_\ast^c$ minimizes $J^c(h,a,u)$ over $h$, then for all $h$,
\[
q(a,u)^{-1}J(h,a,u)\geq J^c(h,a,u)\geq J^c(a,a,u)
=q(a,u)^{-1}J(a,a,u).
\]
Thus $a$ is an uncentered fixed point and uniqueness from Theorem \ref{fixed} yields the second identity in $(\ref{same-level})$. This argument does not assume that a stationary point of a nonlinear fixed criterion must be its global minimizer.

At the common level $Q^\tau\delta=0$. The rank-one formula implies $Q^\tau(W^c)^{-1}=Q^\tau W^{-1}$ there and hence $Q^\tau(W^{(1)c})^{-1}=Q^\tau(W^{(1)})^{-1}$. Only the term containing $\delta$ is rescaled by $q^{-1}$ in the population slope equation:
\[
\Psi^c(\beta)=\muK Q^\tau(W^{(1)})^{-1}\dot\mu(\alpha_\ast,\beta,u)
+q^{-1}\dot Q(\alpha_\ast,\beta,u)^\tau\delta.
\]
This is affine in $\beta$ with derivative $H_{\beta\beta}^c$. Its value at $\beta_\ast$ equals $(q^{-1}-1)\dot Q(\alpha_\ast,\beta_\ast,u)^\tau\delta$. Solving the affine equation yields $(\ref{centered-slope-gap})$.

\emph{(iii).} At the common level $H^c=H/q$: indeed the diagonal (weight-updated) population level score $Q(a,u)^\tau(W^c(a,u))^{-1}\mu(a,u)$ equals $Q(a,u)^\tau W(a,u)^{-1}\mu(a,u)/q(a,u)$ for every $a$, and differentiation at its zero eliminates the derivative of $q^{-1}$. Write $M_t=m(Z_t,\alpha_\ast)$, $p_t=Q^\tau W^{-1}M_t$, and $V_0=\mu/f$. Then $Q^\tau W^{-1}V_0=0$ and $V_0^\tau\delta=\mathcal J/f$. Direct substitution in the score formulas gives
\[
q a_t^c-a_t=(q-1)p_t,\qquad
q c_t^c-c_t=-(\mathcal J/f)p_t.
\]
In fact $q c_t^c=Q^\tau W^{-1}(M_t-V_0)(M_t-V_0)^\tau\delta$; only the term $-p_t V_0^\tau\delta$ survives in the difference. As $q-1=-\nuK\mathcal J/f$, the two level influence terms satisfy the exact identity
\[
(H^c)^{-1}\psi_{t,\alpha}^c-H^{-1}\psi_{t,\alpha}
=(\mathcal J/f)H^{-1}p_t L(x_t).
\]
Subtract the influence representations in the proofs of Theorems \ref{Th5} and \ref{normality}, retaining the respective biases and slope targets. The level difference (after bias subtraction) is the negative centered kernel average of this last expression plus $o_p((nb)^{-1/2})$. The slope difference, after subtracting its target difference and scaling by $b$, is the negative centered kernel average of $z_t x_tK_t/\muK$ plus the same order remainder. At the common limiting level both scores belong to the same envelope family; the joint CLT established in Theorem \ref{normality} applies to these linear combinations. The one-observation conditional second moments, after change of variable $U_t=u+bx$, give the two displayed variance formulas, since the omitted product of one-observation means is $O(b^2)$ and the normalized lag covariances are $o(1)$. The level--slope cross limit vanishes because $L$ is even and $xK(x)$ odd. The joint result follows by Cram\'er--Wold, including possible degenerate components.

\emph{(iv).} If $\mu=0$, then $q=1$, $\delta=0$, both limiting weight blocks coincide and $(\ref{centered-slope-gap})$ gives a common slope target. In the level bias $B_Q^\tau\delta$ and $Q^\tau W^{-1} B_W\delta$ vanish for both estimators; the remaining $B_m,B_s$ terms agree since their paths and limiting weights agree. Also $H^c=H$, so $B_\alpha^c=B_\alpha$. The slope Jacobians and scores agree. Hence the paired influence differences and the bias difference vanish, yielding the claimed first-order equivalence. No assumption that $\dot\mu=0$ at an isolated correctly specified point is needed.

\emph{(v).} Under misspecification $\mathcal J>0$ by positive definiteness of $W$. Since $v=m$, $E(M_tM_t^\tau\mid U_t=u)=W/(\nuK f)$ is positive definite. The rank of $Q$ in \textbf{A6}(ii), nonsingularity of $H$ and the condition $\int L^2>0$ give positive definiteness of $V_\Delta$. The bias shift multiplied by $\sqrt{nb}$ is bounded under $nb^5=O(1)$. Every subsequence has a further subsequence on which this deterministic shift converges, and the resulting normal limit of the scaled level gap has strictly positive variance. In particular the scaled gap cannot converge in probability to zero, even if the two marginal asymptotic variances happen to agree. Finally, consistency of both slopes gives the stated unscaled probability limit of their difference.
\end{proof}

\noindent\textbf{Proof of Proposition \ref{genU}.}
Fix $u\in\mathcal U_0$ and write $x_t=(U_t-u)/b$, $\widehat x_t=(\widehat U_t-u)/b$,
$\theta_\ast^b=(\alpha_\ast^\tau,b\beta_\ast^\tau)^\tau$ and $t_n=(nb)^{-1/2}$.
Let
\[
\begin{aligned}
F_n^U(w)&=n^{-1}\sum_{s=1}^n1(U_s\le w),\qquad R_n(w)=F_n^U(w)-w,\\
\Delta_t&=\widehat U_t-U_t=R_n(U_t)-F_n^U(U_t)/(n+1).
\end{aligned}
\]
Here $F_n^U$ is the ordinary empirical distribution function of the uniform state, so that the last equality incorporates the rank normalization $n+1$.
All vector inequalities below may be proved componentwise.

\emph{Step 1 (local empirical process and moment bounds).}
For an interval $I$ of length $p$, write $R_n(I)$ for the increment of $R_n$ over $I$.
For intervals contained in the neighbourhood $\mathcal U_1$ of \textbf{A5}(iv), if $V_{nt}$ is a scalar mark satisfying
$|V_{nt}|\le C G_t$ and $E(V_{nt}\mid U_t)=0$ on $I$, then
\begin{equation}\label{genU-interval}
E R_n(I)^2\le Cp/n,\qquad
E\Big(\sum_{t=1}^n V_{nt}1(U_t\in I)\Big)^2\le Cnp.
\end{equation}
The first bound in fact holds for any interval in $[0,1]$. For that bound, the variance of the indicator is at most $p$, its autocovariances are bounded by $Cp^2$ by \textbf{A7}(ii), and also by $C\alpha_{\mathrm{mix}}(j)$. For the second, \textbf{A5}(iv) gives a diagonal bound $Cp$, a bound $Cp^2$ for the nonzero-lag covariances, and an $s$th moment bound $Cp$; Davydov's inequality gives the alternative covariance bound $Cp^{2/s}\alpha_{\mathrm{mix}}(j)^{1-2/s}$. Splitting each covariance sum at $\lceil p^{-1}\rceil$ gives $O(p)$, since the mixing exponent in \textbf{A1} satisfies $d_{\mathrm{mix}}>2$ and $d_{\mathrm{mix}}(1-2/s)>2-2/s$. This proves (\ref{genU-interval}).

Only a local bound for $R_n$ is needed. On $I_b=[u-2b,u+2b]$ partition the interval dyadically down to mesh at most $n^{-1}$. At each of the $O(\ln n)$ levels, the expected maximum absolute increment is at most the square root of the sum of the second moments of the increments, which is $C(b/n)^{1/2}$ by (\ref{genU-interval}). Each grid point is reached from the left endpoint by adding at most one increment from each level. Between final grid points the monotonicity of $F_n^U$ bounds the deviations by the endpoint deviations plus the mesh. Since $R_n(u-2b)=O_p(n^{-1/2})$ by summability of the mixing coefficients, it follows that
\[
\sup_{w\in I_b}|R_n(w)|
=O_p\big(n^{-1/2}+(b/n)^{1/2}\ln n+n^{-1}\big)=O_p(n^{-1/2}),
\]
where the last equality uses $nb^5=O(1)$ and $\sqrt n b\to\infty$. With probability approaching one, the rank transform of the left endpoint of $I_b$ is smaller than $u-b$ and that of its right endpoint is greater than $u+b$. By monotonicity neither the original nor the generated kernel is supported outside $I_b$. Consequently, on all relevant observations
\begin{equation}\label{genU-local}
\sup_{t:U_t\in I_b}|\Delta_t|=O_p(n^{-1/2}),\qquad
\sup_{t:U_t\in I_b}|\widehat x_t-x_t|=O_p(d_n),\qquad
d_n=(\sqrt n b)^{-1}.
\end{equation}
The conditional envelope bound also gives $(nb)^{-1}\sum_t G_t^q1(U_t\in I_b)=O_p(1)$ for $q=1,2$.

\emph{Step 2 (a marked kernel perturbation).}
Let $L$ be a compactly supported Lipschitz function on $[-1,1]$ with derivative of bounded variation. Let $\psi_t$ be a fixed mark bounded by $CG_t$, with conditional mean $A_\psi(w)=E(\psi_t\mid U_t=w)$ satisfying
\begin{equation}\label{genU-orth}
A_\psi(u)=0,\qquad \|A_\psi(w)\|\le C|w-u|
\quad\text{near }u.
\end{equation}
Define
\[
\mathcal D_n(L,\psi)=\frac1{nb}\sum_t
\{L(\widehat x_t)-L(x_t)\}\psi_t .
\]
We show $\mathcal D_n(L,\psi)=o_p(t_n)$. The conditional-mean part of this difference, obtained by replacing $\psi_t$ by $A_\psi(U_t)$, is already $O_p(bd_n)=O_p(n^{-1/2})=o_p(t_n)$ by (\ref{genU-local}), the Lipschitz bound, and (\ref{genU-orth}).

For the innovation $\varepsilon_t=\psi_t-A_\psi(U_t)$, use a bounded-variation representative of $L'$ and let $|dL'|$ denote its total variation measure. For all $|h|\le\eta$,
\[
|L(x+h)-L(x)-hL'(x)|
\le \eta\,|dL'|([x-\eta,x+\eta]).
\]
This inequality follows by integrating $L'(x+v)-L'(x)$ over the segment from $0$ to $h$; it permits continuous as well as discontinuous variation of $L'$. On the event in which the second supremum in (\ref{genU-local}) is bounded by $\eta=Cd_n$, the normalized sum of the absolute remainders, weighted by $\|\varepsilon_t\|$, is bounded by a sum with expectation at most
\[
C\eta\int_{\mathbb R}|dL'|([z-\eta,z+\eta])\,dz
\le 2C\eta^2 |dL'|(\mathbb R).
\]
Here we used the conditional first-moment bound for $G_t$, the uniform density, and the change of variables $w=u+bz$; the integrand is supported within $I_b$ for large $n$. Taking $C$ sufficiently large in the $O_p$ bound shows that the remainder is $O_p(d_n^2)=o_p(t_n)$, since $d_n^2/t_n=(nb^3)^{-1/2}$. Replacing $\Delta_t$ by $R_n(U_t)$ in the linear term costs $O_p((nb)^{-1})=o_p(t_n)$. It remains to show
\[
T_n=\frac1{nb^2}\sum_t\zeta_t R_n(U_t)=o_p(t_n),\qquad
\zeta_t=L'(x_t)\varepsilon_t.
\]
The mark $\zeta_t$ has conditional mean zero and is supported on $W_b=[u-b,u+b]$ (versions at the deterministic endpoints do not matter).

Put $a=u-b$. For $k=0,1,\dots,K_n$, let $\mathcal P_k$ be the dyadic partition of $W_b$ into $2^k$ intervals (cells) of length $\ell_k=2^{1-k}b$, so that $\mathcal P_0=\{W_b\}$ and each cell $J'\in\mathcal P_{k-1}$ is the union of two cells of $\mathcal P_k$, its left child and its right child. Stop at the first $K_n$ for which $\ell_{K_n}\le\lambda_n=(b/n)^{1/2}/\ln n$. For a right child $J\in\mathcal P_k$, let $I_J$ denote its left sibling, that is, the other child of the same parent. The corresponding increment of $R_n$ at level $k$ is defined by
\[
\Delta_k(J)=
\begin{cases}
0 & \text{if } J \text{ is a left child},\\
R_n(I_J) & \text{if } J \text{ is a right child},
\end{cases}
\]
where $R_n(I)$ denotes the increment of $R_n$ over the interval $I$. For $U_t\in W_b$, let $J_k(t)$ be the cell of $\mathcal P_k$ that contains $U_t$ and $\pi_k(t)$ its left endpoint, so that $\pi_0(t)=a$. The left endpoint of a left child is that of its parent, and the left endpoint of a right child is the right endpoint of its left sibling, so that $R_n(\pi_k(t))-R_n(\pi_{k-1}(t))=\Delta_k(J_k(t))$. Hence
\[
R_n(U_t)=R_n(a)+\sum_{k=1}^{K_n}\Delta_k(J_k(t))+\{R_n(U_t)-R_n(\pi_{K_n}(t))\},
\]
and, writing $S_J=(nb^2)^{-1}\sum_t\zeta_t1(U_t\in J)$,
\[
T_n=R_n(a)S_{W_b}+\sum_{k=1}^{K_n}\sum_{J\in\mathcal P_k}\Delta_k(J)S_J+\frac1{nb^2}\sum_t\zeta_t\{R_n(U_t)-R_n(\pi_{K_n}(t))\}.
\]
The contribution of the first term is $O_p(n^{-1/2})(nb^2)^{-1}O_p((nb)^{1/2})=O_p(d_nt_n)=o_p(t_n)$ by (\ref{genU-interval}). For the second, $|I_J|=\ell_k$ for every right child $J$, so (\ref{genU-interval}) and the Cauchy--Schwarz inequality, which requires no independence between $\Delta_k(J)$ and $S_J$, bound the expected absolute contribution at level $k$ by
\[
\sum_{J\in\mathcal P_k}\{E\Delta_k(J)^2\}^{1/2}\{ES_J^2\}^{1/2}
\le\frac1{nb^2}\sum_{J\in\mathcal P_k}\Big(\frac{C\ell_k}{n}\Big)^{1/2}(Cn\ell_k)^{1/2}
\le\frac{C}{nb^2}\sum_{J\in\mathcal P_k}\ell_k=\frac{2C}{nb}.
\]
Thus the sum over $K_n=O(\ln n)$ levels is $O_p(\ln n/(nb))=o_p(t_n)$.

For the terminal cell $J=J_{K_n}(t)$, the last increment satisfies $|R_n(U_t)-R_n(\pi_{K_n}(t))|\le F_n^U(J)+\ell_{K_n}$. Write $\ell=\ell_{K_n}$. For $s\ne t$, \textbf{A5}(iv) and $G_s\ge1$ give
\[
E\{|\zeta_t|1(U_t\in J)1(U_s\in J)\}\le C\ell^2
\]
uniformly in $s,t$ (stationarity handles negative lags), whereas for $s=t$ the bound is $C\ell$. Hence $E[|\zeta_t|1(U_t\in J)F_n^U(J)]\le C(\ell^2+\ell/n)$. Summing over cells and observations, the expected absolute terminal contribution is at most $C(\ell+1/n)/b=o(t_n)$, by the choice of $\lambda_n$. This proves the marked perturbation result
\begin{equation}\label{genU-mark}
\mathcal D_n(L,\psi)=o_p(t_n)
\end{equation}
without treating the full-sample rank errors as independent of the marks.

\emph{Step 3 (application to the complete fixed-point score).}
Write $F_n(\theta)$ for the half-gradient in (\ref{100}) and $F_n^G(\theta)$ for its generated-state counterpart; in particular these are scores, not their Jacobians.
Let $P_n(\theta)$ collect their primitive kernel averages, namely both blocks of moments and weights, the Jacobian blocks, and, for the centered estimator, the centering means and kernel masses. All their kernels (and those entering the score derivatives) are compactly supported Lipschitz functions such as $x^jK(x)$ and $x^{2j}K(x)^2$. By (\ref{genU-local}) and the uniform Lipschitz envelope in \textbf{A5}(iv), replacing $x_t$ by $\widehat x_t$ costs $O_p(d_n)$ in each primitive average, uniformly in the parameter at this fixed $u$. Indeed the kernel-weight change is bounded by $Cd_n$ on $I_b$, and the argument change in the primitives is $O_p(bd_n)$ because $c\in b\mathcal H_C'$. The same argument applies to the primitive averages in the total score derivatives and the fixed-weight Hessian.

At $\theta_\ast^b$, let $P_0$ be the limiting primitive vector (in particular, the odd-kernel moment and Jacobian blocks are zero). The oracle bounds in the proof of Theorem \ref{normality} give $P_n-P_0=O_p(b+t_n)$, while $P_n^G-P_n=O_p(d_n)$. The half-gradient is a smooth finite-dimensional function $\Phi$ of these averages in a neighbourhood of $P_0$, by the nonsingularity and, for centered weights, the positive kernel mass assumptions. Taylor's formula for the difference gives
\begin{equation}\label{genU-taylor}
F_n^G(\theta_\ast^b)-F_n(\theta_\ast^b)
=D\Phi(P_0)(P_n^G-P_n)
+O_p\big((b+t_n)d_n+d_n^2\big).
\end{equation}
The last term is $o_p(t_n)$: $bd_n=n^{-1/2}$, $d_n=o(1)$, and $d_n^2/t_n\to0$.

In the primitive differences on the right of (\ref{genU-taylor}) we may replace the local linear paths by the constant level $\alpha_\ast$, at an additional cost $O_p(bd_n)=o_p(t_n)$. To see this, the kernel-weight difference multiplies a primitive path-minus-level difference bounded by $CbG_t$, and the direct change from $\alpha_\ast+b\beta_\ast x_t$ to $\alpha_\ast+b\beta_\ast\widehat x_t$ costs at most $Cbd_nG_t$. Thus the derivative of the level score reduces to $Q^\tau W^{-1}$ times the moment perturbation, the transposed Jacobian perturbation times $\delta_\ast$, minus $Q^\tau W^{-1}$ times the weight perturbation times $\delta_\ast$. The derivative of the slope score reduces to the perturbation of the odd Jacobian block times $\delta_\ast$, plus $\muK Q^\tau (W^{(1)})^{-1}$ times the perturbation of the odd moment block. Therefore, in the uncentered case, the leading linear term in (\ref{genU-taylor}) is
\[
\begin{bmatrix}
\mathcal D_n(K,a_t)-\mathcal D_n(K^2,c_t)\\
\mathcal D_n(xK(x),e_t)
\end{bmatrix},
\]
where $a_t,c_t,e_t$ are defined in (\ref{Sigma-u}) and (\ref{Hbb}).
They are bounded by $CG_t$ and satisfy (\ref{genU-orth}) by \textbf{A13}(iii) and the population first-order condition. In fact $f(u)E(a_t\mid U_t=u)=2Q^\tau\delta_\ast=0$,
\[
f(u)E(c_t\mid U_t=u)=\nuK^{-1}Q^\tau\delta_\ast=0,\qquad
f(u)E(e_t\mid U_t=u)=(1+\muK\nuK/\nuKK)Q^\tau\delta_\ast=0.
\]
Here $W^{(1)}=(\nuKK/\nuK)W$, and $W=\nuK f(u)E(v_tv_t^\tau\mid U_t=u)$. By (\ref{genU-mark}) we obtain
\begin{equation}\label{genU-score}
F_n^G(\theta_\ast^b)-F_n(\theta_\ast^b)=o_p(t_n).
\end{equation}

For centered weights, use the centered pseudo-true slope and level, and differentiate the smooth map $W_j^c=W_j-\varpi_j\varpi_j^\tau/\kappa_j$ in the primitive averages. With $\bar v=E(v_t\mid U_t=u)$, its differential at the population argument is $dW_j-d\varpi_j\bar v^\tau-\bar v(d\varpi_j)^\tau+\bar v\bar v^\tau d\kappa_j$. This gives the centered mark $(v_t-\bar v)(v_t-\bar v)^\tau$ in the weight perturbation, so the same linear term uses $a_t^c,c_t^c,e_t^c$. Each mark has conditional mean zero by $Q^\tau\delta_\ast^c=0$ and the centered conditional covariance identities. Their conditional means are Lipschitz near $u$ by \textbf{A13}(iii) and \textbf{A12}(i), since $v=m$. Thus (\ref{genU-score}) holds also for the centered score at its own pseudo-true parameter.

\emph{Step 4 (existence and equivalence of the fixed points).}
The uniform-in-parameter primitive bounds at fixed $u$ imply that the generated and oracle total score derivatives, and fixed-weight Hessians, differ by $o_p(1)$ on the local parameter sets of the proof of Theorem \ref{normality}. In particular, in scaled coordinates their total derivatives converge to the same nonsingular
$\mathcal H(u)=\operatorname{diag}(H(u),\muK H_{\beta\beta}(u))$.
The oracle score at $\theta_\ast^b$ is $O_p(t_n)$ and (\ref{genU-score}) implies the same for the generated score.
Choose a deterministic $M_n\to\infty$ slowly enough that $M_nt_n/b\to0$. The ball of radius $M_nt_n$ about $\theta_\ast^b$ is interior by \textbf{A2}. With probability approaching one the map $\theta\mapsto\theta-\mathcal H(u)^{-1}F_n^G(\theta)$ is a contraction mapping this ball into itself, since its derivative is uniformly $o_p(1)$ and its displacement at the centre is $O_p(t_n)$. Hence it has a unique root there. The uniform-in-parameter convergence of the generated fixed-weight objective and its Hessian, with the strict identification and curvature in \textbf{A2}, \textbf{A9} and \textbf{A10}(i), give the same fixed-weight minimization argument as in the proof of Theorem \ref{normality}; the root is an interior LLIGMM fixed point, not merely a stationary point. The argument there excluding other fixed points at fixed $u$ also applies, since it uses these same objective and derivative convergence statements.

The integral mean-value expansion for each root gives
\[
\widehat\theta^G-\theta_\ast^b=-\mathcal H(u)^{-1}F_n^G(\theta_\ast^b)+o_p(t_n),\qquad
\widehat\theta-\theta_\ast^b=-\mathcal H(u)^{-1}F_n(\theta_\ast^b)+o_p(t_n).
\]
Subtracting and invoking (\ref{genU-score}) proves $\widehat\theta^G-\widehat\theta=o_p(t_n)$. Therefore $(nb)^{1/2}(\widehat\alpha^G-\widehat\alpha)=o_p(1)$ and $(nb^3)^{1/2}(\widehat\beta^G-\widehat\beta)=o_p(1)$. With the assumptions for Theorem \ref{Th5}, the identical construction applies to the centered score and its own target, using the centered limiting Jacobian and fixed-weight Hessian. The two marginal equivalences on the same sample imply the paired equivalences by subtraction; Slutsky's theorem gives the stated distributional conclusions.

\emph{Step 5 (variance estimators and specification test).}
Under the corresponding variance-consistency assumptions, kernel averages of products of the score primitives are treated using the product envelope of \textbf{A11}(iv). Replacing the design in each such average costs $O_p(d_n)=o_p(1)$, by (\ref{genU-local}), the compact kernel support and the local product-envelope bound. Changing the parameter from the oracle fixed point to the generated one costs $o_p(1)$ by the Lipschitz envelope, Step 4 and boundedness in probability of the kernel average of the squared envelope. The centering ratios and the matrix inversions are continuous at their limits, since the weight matrices are positive definite and the relevant Jacobians are nonsingular. Consequently the feasible plug-in variance estimators differ from their oracle counterparts by $o_p(1)$ and inherit consistency under the conditions in the proposition.

For the test of Proposition \ref{specJ}, now also impose its assumptions, including $nb^5\to0$. Under the null, the raw mark $m(Z_t,\alpha_\ast)$ itself satisfies (\ref{genU-orth}), so (\ref{genU-mark}) with $L=K$ and the same path perturbation bound imply $\overline m_n^G(\theta_\ast^b,u)-\overline m_n(\theta_\ast^b,u)=o_p(t_n)$. Both fixed points lie within $O_p(t_n)$ of $\theta_\ast^b$ and their difference is $o_p(t_n)$. Expanding the two moment averages about $\theta_\ast^b$ and using their uniformly convergent Jacobians gives
\[
\sqrt{nb}\{\overline m_n^G(\widehat\theta^G,u)-\overline m_n(\widehat\theta,u)\}=o_p(1),\qquad
\overline W_n^G(\widehat\theta^G,u)-\overline W_n(\widehat\theta,u)=o_p(1).
\]
The oracle normalized moment is $O_p(1)$ under the null. Thus the feasible and oracle test statistics differ by $o_p(1)$, jointly for any finite collection of fixed evaluation points. Under the fixed alternative, the raw mark need not satisfy (\ref{genU-orth}) and no $o_p(t_n)$ equivalence of the raw moment averages is asserted. Instead the crude primitive convergence and Step 4 give
$\overline m_n^G(\widehat\theta^G,u)\to_p\mu(\alpha_\ast,u)$ and
$\overline W_n^G(\widehat\theta^G,u)\to_p W(u)$. At any selected point with $\mu(\alpha_\ast,u)\ne0$ the generated statistic therefore diverges, just as the oracle statistic does.
\hfill$\square$

\begin{proof}[Proof of Proposition \ref{specJ}]
(i) Under correct specification $\delta_\ast(u_j)=0$ and $\dot{\mu}(u_j)=0$. By the expansion in the proof of Theorem \ref{normality} applied to the level block,
\[
\begin{aligned}(nb)^{1/2}\overline{m}_n(\widehat{\theta},u_j)&=\left(I_l-Q(Q^\tau W^{-1}Q)^{-1}Q^\tau W^{-1}\right)\\ &\quad\times (nb)^{1/2}\left(\overline{m}_n(\theta_\ast,u_j)-E\,\overline{m}_n(\theta_\ast,u_j)\right)+O_p((nb)^{1/2}b^2)+o_p(1),\end{aligned}
\]
with $Q$ and $W$ evaluated at $u_j$, and the second term is $o_p(1)$ because $nb^5\rightarrow 0$. By the CLT in the proof of Theorem \ref{normality}, $(nb)^{1/2}(\overline{m}_n(\theta_\ast,u_j)-E\overline{m}_n(\theta_\ast,u_j))\overset{d}{\rightarrow}N(0,W(u_j))$ when $v=m$, and $\overline{W}_n(\widehat{\theta},u_j)\overset{p}{\rightarrow}W(u_j)$ by Lemma \ref{ULLN3} and Theorem \ref{unif}; hence the $j$-th statistic converges to $\xi_j^\tau P_j\xi_j$, with $\xi_j\sim N(0,I_l)$ and $P_j=I_l-W^{-1/2}Q(Q^\tau W^{-1}Q)^{-1}Q^\tau W^{-1/2}$ idempotent of rank $l-k$, that is to a $\chi^2(l-k)$ variate. For $j\neq k$, the kernel windows at $u_j$ and $u_k$ do not overlap for $n$ large because $K$ has compact support and $|u_j-u_k|/b\rightarrow\infty$, and the covariances at nonzero lags are negligible by the split-lag argument in the proof of Theorem \ref{normality}, so the joint limit is Gaussian with block diagonal covariance and the $M$ limits are independent; hence $\Pr(\mathcal{J}_M\leq c)\rightarrow F_{\chi^2(l-k)}(c)^M$. (ii) If $\mu(h_\ast(u_j),u_j)\neq0$, then $\overline{m}_n(\widehat{\theta},u_j)\overset{p}{\rightarrow}\mu(h_\ast(u_j),u_j)$ and $\overline{W}_n(\widehat{\theta},u_j)\overset{p}{\rightarrow}W(u_j)$ by Lemmas \ref{ULLN1}, \ref{ULLN3} and Theorem \ref{unif}, so the $j$-th statistic is $nb(J(h_\ast(u_j),\alpha_\ast(u_j),u_j)+o_p(1))\rightarrow\infty$, since $J(h_\ast(u_j),\alpha_\ast(u_j),u_j)>0$. The slope estimator enters the expansion of $\overline{m}_n(\widehat{\theta},u_j)$ only through $\overline{P}_n(\widehat{\beta}^b-b\beta_\ast)$, and the level first order condition only through $(\partial\overline{m}_n^{(1)}/\partial\alpha^\tau)^\tau\overline{W}_n^{(1)-1}\overline{m}_n^{(1)}$. Since $\overline{P}_n=O_p(b+(nb)^{-1/2})$ (Lemma \ref{ULLN2}) and $\widehat{\beta}^b-b\beta_\ast=O_p((nb)^{-1/2})$ (Theorem \ref{normality}), the first term is $o_p((nb)^{-1/2})$; under correct specification $\dot{\mu}(u_j)=0$, so $E\,\overline{m}_n^{(1)}(\theta_\ast,u_j)=O(b^3)$ and the second term is $O_p(b(nb)^{-1/2}+b^4)=o_p((nb)^{-1/2})$. This justifies the projection above and the $l-k$ degrees of freedom.
\end{proof}

\begin{proof}[Proof of Proposition \ref{constancy}]
By Theorem \ref{normality}, $(nb)^{1/2}(\widehat\alpha(u_j)-h_\ast(u_j)-b^2B_\alpha(u_j))\overset{d}{\rightarrow}N(0,\Omega_{\alpha\alpha}(u_j))$, and the bias is negligible because $nb^5\rightarrow0$. As in the proof of Proposition \ref{specJ}, the kernel windows at distinct $u_j$ do not overlap for $n$ large and the nonzero-lag covariances of the kernel-weighted scores are negligible by the split-lag argument in the proof of Theorem \ref{normality}; hence the scores at the $M$ points, and therefore the estimators, are jointly asymptotically normal with block diagonal covariance $\Omega_M=\mathrm{blockdiag}\{\Omega_{\alpha\alpha}(u_j)\}$. Write $\boldsymbol h_\ast=(h_\ast(u_1)^\tau,\dots,h_\ast(u_M)^\tau)^\tau$. Under the hypothesis in (i), $\Delta_A\boldsymbol h_\ast=0$, so $(nb)^{1/2}\Delta_A\widehat{\boldsymbol\alpha}\overset{d}{\rightarrow}N(0,\Delta_A\Omega_M\Delta_A^\tau)$. The matrix $\Delta_A\Omega_M\Delta_A^\tau$ is nonsingular because $\Omega_{\alpha\alpha}(u_j)$ is positive definite by \textbf{A10}(i) and $\Delta_A$ has full row rank. By Theorem \ref{asy-var}, $nb\widehat V_M\overset{p}{\rightarrow}\Omega_M$, and (i) follows from the continuous mapping theorem. Under (ii), $\Delta_A\widehat{\boldsymbol\alpha}\overset{p}{\rightarrow}\Delta_A\boldsymbol h_\ast\neq0$ while $nb\,\Delta_A\widehat V_M\Delta_A^\tau\overset{p}{\rightarrow}\Delta_A\Omega_M\Delta_A^\tau$, so $\mathcal W_M=nb\{(\Delta_A\boldsymbol h_\ast)^\tau(\Delta_A\Omega_M\Delta_A^\tau)^{-1}\Delta_A\boldsymbol h_\ast+o_p(1)\}\rightarrow\infty$.
\end{proof}

\begin{proof}[Proof of Proposition \ref{misspec}]
Recall that the effective system is
\begin{equation}\label{effsys}
A_{\mathrm{eff}}(u)
\begin{bmatrix}\delta_{10}^\alpha(u), \delta_{20}^\alpha(u)\end{bmatrix}=b(u),
\end{equation}
where
\begin{equation*}
A_{\mathrm{eff}}(u)=\begin{bmatrix}
1 & E(X_t|U_t= u) \\
E(X_t|U_t=u) & E(X_t^2|U_t=u)\\
E(X_t^2| U_t= u) & E(X_t^3|U_t= u)\\
E(X_{t-1}|U_t= u) & E(X_t X_{t-1}|U_t= u) \\
E(X_{t-1}^2|U_t= u) & E(X_t X_{t-1}^2|U_t= u)
\end{bmatrix},
b(u)=-\begin{bmatrix}
E(\varepsilon_t|U_t-u)\\
E(X_t\varepsilon_t|U_t=u)\\
E(X_t^2\varepsilon_t|U_t=u)\\
E(X_{t-1}\varepsilon_t|U_t=u)\\
E(X_{t-1}^2\varepsilon_t|U_t=u).
\end{bmatrix}.
\end{equation*}
Calculations detailed in Section \ref{A1} show that
\begin{equation}\label{Aeff}
A_{\mathrm{eff}}(u)=\begin{bmatrix}
1 & c_2z\\
c_2z & \sigma_{X|u}^2+c_2^2z^2\\
\sigma_{X|u}^2+c_2^2z^2 & c_2^3z^3+3c_2\sigma_{X|u}^2\,z\\
c_4z & \sigma_{XX_{-1}|u}+c_2c_4z^2\\
\sigma_{X_{-1}|u}^2+c_4^2z^2
& c_2z(\sigma_{X_{-1}|u}^2+c_4^2z^2)+2c_4\sigma_{XX_{-1}|u}\,z
\end{bmatrix},
\end{equation},
\begin{equation}\label{bvec}
b(u)=-\begin{bmatrix}
c_1z\\
c_3+c_1c_2z^2\\
c_1(\sigma_{X|u}^2+c_2^2z^2)z+2c_2c_3z\\
-c_5+c_1c_4z^2\\
c_1(\sigma_{X_{-1}|u}^2+c_4^2z^2)z-2c_4c_5z
\end{bmatrix}
\end{equation}
If $\rho=0$, then $c_4=c_5=\sigma_{XX_{-1}|u}=0$, rows 4 and 5 of $(\ref{effsys})$ are respectively identically zero and $\sigma_{X_{-1}|u}^2$ times row 1, and direct substitution shows that $\delta^\alpha=[0,-\sigma_{\varepsilon\zeta}/\sigma_X^2]^\tau$ solves rows 1-3, because $c_1-c_2\sigma_{\varepsilon\zeta}/\sigma_X^2=0$ and $c_3-\sigma^2_{X|u}\sigma_{\varepsilon\zeta}/\sigma_X^2=0$. Let now $\rho\neq0$, so that $\sigma_{XX_{-1}|u}\neq0$. The proof is based on a contradiction argument: suppose that a solution $(\delta_{10}^\alpha,\delta_{20}^\alpha)$
exists at some fixed $u$ with $z=\Phi^{-1}(u)$. Then, row 1 of $(\ref{effsys})$ gives:
\begin{equation}\label{row1}
\delta_{10}^\alpha(u)+c_2z\,\delta_{20}^\alpha(u)=-c_1z;
\end{equation}
row 4 gives:
\begin{equation}\label{row4}
c_4z\,\delta_{10}^\alpha(u)+(\sigma_{XX_{-1}|u}+c_2c_4z^2)\delta_{20}^\alpha(u)
=c_5-c_1c_4z^2.
\end{equation}
From $(\ref{row1})$ $\delta_{10}^\alpha(u)=-c_1z-c_2z\,\delta_{20}^\alpha(u)$.
Substituting into $(\ref{row4})$:
\begin{align*}
&c_4z(-c_1z-c_2z\,\delta_{20}^\alpha(u))
+(\sigma_{XX_{-1}|u}+c_2c_4z^2)\delta_{20}^\alpha(u)
=c_5-c_1c_4z^2\\
\Rightarrow\quad
&-c_1c_4z^2-c_2c_4z^2\delta_{20}^\alpha(u)
+\sigma_{XX_{-1}|u}\delta_{20}+c_2c_4z^2\delta_{20}^\alpha(u)
=c_5-c_1c_4z^2\\
\Rightarrow\quad
&\sigma_{XX_{-1}|u}\,\delta_{20}^\alpha(u)=c_5.
\end{align*}
Hence $\delta_{20}^\alpha(u)=c_5/\sigma_{XX_{-1}|u}$ and
$\delta_{10}^\alpha(u)=-c_1z-c_2c_5z/\sigma_{XX_{-1}|u}$. Row 2 of $(\ref{effsys})$ requires:
\begin{equation}\label{row2}
c_2z\,\delta_{10}^\alpha(u)+(\sigma_{X|u}^2+c_2^2z^2)\delta_{20}^\alpha(u)
=-(c_3+c_1c_2z^2).
\end{equation}
hence substituting the values of $\delta_{10}^\alpha(u)$ and $\delta_{20}^\alpha(u)$
from $(\ref{row1})$ and $(\ref{row4})$
\begin{align*}
&c_2z\!\left(-c_1z-\frac{c_2c_5}{\sigma_{XX_{-1}|u}}z\right)
+(\sigma_{X|u}^2+c_2^2z^2)\frac{c_5}{\sigma_{XX_{-1}|u}}
=-(c_3+c_1c_2z^2)\\
\Rightarrow\quad
&-c_1c_2z^2-\frac{c_2^2c_5}{\sigma_{XX_{-1}|u}}z^2
+\frac{c_5\sigma_{X|u}^2}{\sigma_{XX_{-1}|u}}
+\frac{c_2^2c_5}{\sigma_{XX_{-1}|u}}z^2
=-c_3-c_1c_2z^2\\
\Rightarrow\quad
&\frac{c_5\sigma_{X|u}^2}{\sigma_{XX_{-1}|u}}=-c_3.
\end{align*}
Calculations in Section \ref{A1} ($(\ref{c3})$, $(\ref{c5})$, $(\ref{Xu})$ and $(\ref{XXlu})$) show that
\begin{equation*}
\frac{c_5\sigma_{X|u}^2}{\sigma_{XX_l|u}}
=\frac{\dfrac{\gamma^2\rho\sigma_X^2\sigma_{\varepsilon\zeta}}
{\gamma^2\sigma_X^2+1}
\cdot\dfrac{\sigma_X^2}{\gamma^2\sigma_X^2+1}}
{\dfrac{\rho\sigma_X^2}{\gamma^2\sigma_X^2+1}}
=\frac{\gamma^2\sigma_X^2\sigma_{\varepsilon\zeta}}{\gamma^2\sigma_X^2+1},
\end{equation*}
while
\begin{equation*}
-c_3=-\frac{\sigma_{\varepsilon\zeta}}{\gamma^2\sigma_X^2+1},
\end{equation*}
thus
\begin{equation*}
\frac{\gamma^2\sigma_X^2\sigma_{\varepsilon\zeta}}{\gamma^2\sigma_X^2+1}
=-\frac{\sigma_{\varepsilon\zeta}}{\gamma^2\sigma_X^2+1},
\end{equation*}
i.e.\ $\gamma^2\sigma_X^2\sigma_{\varepsilon\zeta}
=-\sigma_{\varepsilon\zeta}$,
i.e. $\gamma^2\sigma_X^2=-1$,
which is impossible because $\gamma^2\sigma_X^2\geq0$.
Since the contradiction does not involve $z$
the impossibility holds for every
$u\in(0,1)$.
\end{proof}

\begin{proof}[Proof of Proposition \ref{ptrue-lin}]
Let $\rho_t^\ast=\varepsilon_t-\beta_XX_t$ and $\xi_t=X_{t-1}-\rho X_t$. The vector $(\rho_t^\ast,\xi_t,X_t,\nu_t)$ is jointly normal with $\mathrm{Cov}(\rho_t^\ast,X_t)=\sigma_{\varepsilon\zeta}-\beta_X\sigma_X^2=0$, $\mathrm{Cov}(\xi_t,X_t)=\rho\sigma_X^2-\rho\sigma_X^2=0$, $\mathrm{Var}(\xi_t)=\sigma_\xi^2$ and $\mathrm{Cov}(\rho_t^\ast,\xi_t)=\mathrm{Cov}(\varepsilon_t,X_{t-1})-\rho\sigma_{\varepsilon\zeta}=-\rho\sigma_{\varepsilon\zeta}$, while $\nu_t$ is independent of the other three. Hence $\rho_t^\ast=\lambda\xi_t+\eta_t$, where $\eta_t\sim N(0,\sigma_\eta^2)$, and $(\xi_t,\eta_t)$ is independent of $(X_t,V_t)$. At $\alpha=h_\ast(u)$, $\delta^\alpha=[0,-\beta_X]^\tau$ and $Y_t-\alpha_1-X_t\alpha_2=\rho_t^\ast$ on $\{U_t=u\}$, so $m(Z_t,h_\ast(u))=Z_t\rho_t^\ast$ with $Z_t=[1,X_t,X_t^2,\xi_t+\rho X_t,(\xi_t+\rho X_t)^2]^\tau$. Since $(\xi_t,\eta_t)$ is independent of $(X_t,V_t)$ and has zero odd moments,
\[
\mu(h_\ast,u)=f(u)\lambda\sigma_\xi^2\,e(u),\qquad e(u)=[0,0,0,1,2\rho E(X_t|U_t=u)]^\tau .
\]
Let $d_0=[0,-\rho,0,1,0]^\tau$, so that $Z_t^\tau d_0=\xi_t$. By the same argument,
\[
W(h_\ast,u)d_0=\nuK f(u)E(Z_t\xi_t(\lambda\xi_t+\eta_t)^2|U_t=u)=\nuK f(u)\,C\,e(u),\qquad C=3\lambda^2\sigma_\xi^4+\sigma_\eta^2\sigma_\xi^2>0,
\]
so that $W(h_\ast,u)^{-1}\mu(h_\ast,u)=(\lambda\sigma_\xi^2/(\nuK C))d_0$. Since $Q(u)=-f(u)E(Z_t[1,X_t]|U_t=u)$,
\[
Q(u)^\tau W(h_\ast,u)^{-1}\mu(h_\ast,u)=-\frac{f(u)\lambda\sigma_\xi^2}{\nuK C}E\left([1,X_t]^\tau\xi_t|U_t=u\right)=0,
\]
that is $h_\ast(u)$ satisfies the fixed point equation $(\ref{fixed-pt})$, which has a unique solution by Theorem \ref{fixed}. At this level the covariance weight is positive definite since $j_\ast<1$ (as calculated below); $(\ref{same-level})$ gives the same zero level score for the centered weight, and here the fixed criterion is a strictly convex quadratic because the moments are linear and have a full-rank Jacobian. Thus this is a centered fixed point as well; under the centered uniqueness conditions, $h_\ast^c(u)=h_\ast(u)$. Finally, $J(h_\ast,h_\ast,u)=\mu^\tau W^{-1}\mu=f(u)\lambda^2\sigma_\xi^4e(u)^\tau d_0/(\nuK C)=f(u)\lambda^2\sigma_\xi^4/(\nuK C)$, which gives the expression for $j_\ast$; $j_\ast<1/3$ because $\sigma_\eta^2>0$, and the centered criterion is $J/(1-\nuK J/f)$ by the Sherman-Morrison formula.

For (iii), the preceding calculation gives
$\delta_\ast=(\lambda\sigma_\xi^2/(\nuK C))d_0$, which is constant in $u$. Since the moment function is affine in the level, $Q(a,w)=-f(w)E(Z_t[1,X_t]\mid U_t=w)$ does not depend on $a$. Independence of $\xi_t$ and $(X_t,V_t)$ implies $Q(a,w)^\tau d_0=0$ for every interior $w$ (and every $a$). Differentiating this identity with respect to $w$, holding $a=h_\ast(u)$ fixed, gives $Q_u^\tau\delta_\ast=0$. Applying $(\ref{centered-slope-gap})$ proves the asserted equality of slope targets.
\end{proof}

\subsection{Calculations for the linear NPEE example}\label{A1}

Since $U_t=\Phi(\gamma X_t+\nu_t)$, conditioning on $U_t=u$
is equivalent to conditioning on the auxiliary variable
\begin{equation*}
V_t=\gamma X_t+\nu_t=z,\qquad z:=\Phi^{-1}(u).
\end{equation*}
Its variance is
\begin{equation*}
\Var(V_t)=\gamma^2\Var(X_t)+\Var(\nu_t)
=\gamma^2\sigma_X^2+1.
\end{equation*}
For any jointly normal variable $A$ with $E(A)=0$,
the standard projection formulas give
\begin{align}
E(A| V_t=z)
&=\frac{\Cov(A,V_t)}{\Var(V_t)}z, \nonumber\\
\Var(A| V_t=z)
&=\Var(A)-\frac{\Cov(A,V_t)^2}{\Var(V_t)},\nonumber \\
\Cov(A,B| V_t=z)
&=\Cov(A,B)-\frac{\Cov(A,V_t)\Cov(B,V_t)}{\Var(V_t)} \label{condcov},
\end{align}
all constant in $z$ under joint normality. \\
\begin{equation*}
\Cov(\varepsilon_t,V_t)
=\Cov(\varepsilon_t,\gamma X_t+\nu_t)
=\gamma \Cov(\varepsilon_t,X_t)+\Cov(\varepsilon_t,\nu_t)
\end{equation*}
and $\Cov(\varepsilon_t,X_t)=\Cov(\varepsilon_t,\rho X_{t-1}+\zeta_t)
=\Cov(\varepsilon_t,\zeta_t)=\sigma_{\varepsilon\zeta}$
(since $X_{t-1}$ contains only past $\zeta$'s, independent
of $\varepsilon_t$), and $\Cov(\varepsilon_t,\nu_t)=0$.
By $(\ref{condcov})$:
\begin{equation}\label{c1}
c_1:=\frac{\Cov(\varepsilon_t,V_t)}{\Var(V_t)}
=\frac{\gamma\sigma_{\varepsilon\zeta}}{\gamma^2\sigma_X^2+1},
\qquad\text{so}\quad
E(\varepsilon_t\mid U_t=u)=c_1 z;
\end{equation}
\begin{equation*}
\Cov(X_t,V_t)=\Cov(X_t,\gamma X_t+\nu_t)=\gamma\Var(X_t)
=\gamma\sigma_X^2,
\end{equation*}

\begin{equation}\label{c2}
c_2:=\frac{\gamma\sigma_X^2}{\gamma^2\sigma_X^2+1},
\qquad\text{so}\quad E(X_t| U_t=u]=c_2 z,
\end{equation}
and
\begin{equation*}
\Cov(\varepsilon_t,X_t\mid V_t=z)
=\sigma_{\varepsilon\zeta}
-\frac{\gamma\sigma_{\varepsilon\zeta}\cdot\gamma\sigma_X^2}
{\gamma^2\sigma_X^2+1}
=\sigma_{\varepsilon\zeta}\!\left(
1-\frac{\gamma^2\sigma_X^2}{\gamma^2\sigma_X^2+1}\right),
\end{equation*},
so
\begin{equation}\label{c3}
c_3:=\Cov(\varepsilon_t,X_t| V_t=z)
=\frac{\sigma_{\varepsilon\zeta}}{\gamma^2\sigma_X^2+1}.
\end{equation}
Note $c_3$ is constant in $z$ (and hence in $u$),
a property of joint normality. Next
 \begin{equation*}
\Cov(X_{t-1},V_t)
=\gamma \Cov(X_{t-1},X_t)+\Cov(X_{t-1},\nu_t)
=\gamma\rho\sigma_X^2,
\end{equation*}
hence
\begin{equation}\label{c4}
c_4:=\frac{\gamma\rho\sigma_X^2}{\gamma^2\sigma_X^2+1},
\qquad\text{so}\quad E(X_{t-1}\mid U_t=u)=c_4 z.
\end{equation}
Since $\Cov(\varepsilon_t,X_{t-1})=0$ (past $\zeta$'s are
independent of $\varepsilon_t$),
\begin{equation*}
\Cov(\varepsilon_t,X_{t-1}\mid V_t=z)
=0-\frac{\gamma\sigma_{\varepsilon\zeta}\cdot\gamma\rho\sigma_X^2}
{\gamma^2\sigma_X^2+1}
=-c_5,
\end{equation*}
where
\begin{equation}\label{c5}
c_5:=\frac{\gamma^2\rho\sigma_X^2\sigma_{\varepsilon\zeta}}
{\gamma^2\sigma_X^2+1},
\qquad\text{so}\quad
\Cov(\varepsilon_t,X_{t-1}\mid U_t=u)=-c_5.
\end{equation}
Thus
\begin{align}
\sigma_{X|u}^2
&:=\Var(X_t| V_t=z)
=\sigma_X^2-\frac{(\gamma\sigma_X^2)^2}{\gamma^2\sigma_X^2+1}
=\frac{\sigma_X^2}{\gamma^2\sigma_X^2+1},
\label{Xu}\\
\sigma_{X_{-1}|u}^2
&:=\Var(X_{t-1}| V_t=z)
=\sigma_X^2-\frac{(\gamma\rho\sigma_X^2)^2}{\gamma^2\sigma_X^2+1}
=\sigma_X^2\!\left(1-\frac{\gamma^2\rho^2\sigma_X^2}
{\gamma^2\sigma_X^2+1}\right),
\label{sXlu}\\
\sigma_{XX_{-1}|u}
&:=\Cov(X_t,X_{t-1}\mid V_t=z)
=\rho\sigma_X^2-\frac{\gamma\sigma_X^2 \gamma\rho\sigma_X^2}
{\gamma^2\sigma_X^2+1}
=\frac{\rho\sigma_X^2}{\gamma^2\sigma_X^2+1}.
\label{XXlu}
\end{align}
From $(\ref{c1})$-$(\ref{c4})$
\begin{equation}
E(X_t|U_t= u)=c_2 z,\qquad
E(X_{t-1}|U_t= u)=c_4 z,\qquad
E(\varepsilon_t|U_t= u)=c_1 z; \label{exu}
\end{equation}
Using $E(A^2)=\Var(A)+(E(A))^2$:
\begin{align}
E(X_t^2|U_t= u)
&=\sigma_{X|u}^2+c_2^2z^2,
\label{EXt2}\\
E(X_{t-1}^2|U_t= u)
&=\sigma_{X_{-1}|u}^2+c_4^2z^2,
\label{EXl2}\\
E(X_tX_{t-1}|U_t= u)
&=\sigma_{XX_{-1}|u}+c_2c_4z^2.
\label{EXtXl}
\end{align}
For a normally distributed variable $A$ with conditional mean
$\mu_A=c_2z$ and conditional variance $\sigma_{X|u}^2$,
the third conditional moment follows from the moment-generating
function of the normal distribution:
\begin{equation*}
E(A^3)=\mu_A^3+3\mu_A\,\sigma_{X|u}^2,
\end{equation*}
therefore:
\begin{equation}\label{EXt3}
E(X_t^3|U_t= u]
=(c_2z)^3+3(c_2z)\sigma_{X|u}^2
=c_2^3z^3+3c_2\sigma_{X|u}^2\,z.
\end{equation}
For jointly normal $A=X_t$ and $B=X_{t-1}$ with conditional
means $\mu_A=c_2z$, $\mu_B=c_4z$, conditional variances
$\sigma_{X|u}^2$, $\sigma_{X_l|u}^2$, and conditional
covariance $\sigma_{XX_l|u}$, we apply \possessivecite{Isserlis1918} formula
to the centered variables $A'=A-\mu_A$, $B'=B-\mu_B$:
\begin{equation*}
E(AB^2)=E((A'+\mu_A)(B'+\mu_B)^2)
=E{A'B'^2}+\mu_A E(B'^2)+2\mu_B E(A'B')+\mu_A\mu_B^2.
\end{equation*}
Since $A',B'$ are jointly normal with zero mean,
$E(A'B'^2)=0$ (the only non-zero Isserlis pairings vanish
by oddness), $E(B'^2)=\sigma_{X_{-1}|u}^2$,
and $E(A'B')=\sigma_{XX_{-1}|u}$.
Hence:
\begin{align}\label{EXtX_{-1}2}
E(X_tX_{t-1}^2|U_t= u)
&=\mu_A\sigma_{X_{-1}|u}^2+2\mu_B\sigma_{XX_{-1}|U_t=u}
+\mu_A\mu_B^2\notag\\
&=c_2z\,(\sigma_{X_{-1}|u}^2+c_4^2z^2)
+2c_4z\,\sigma_{XX_{-1}|U_t=u}\notag\\
&=c_2z E(X_{t-1}^2|u)+2c_4\sigma_{XX_{-1}|u}z.
\end{align}
Using $E(AB)=\Cov(A,B)+E(A)E(B)$:
\begin{equation}\label{EXteps}
E(X_t\varepsilon_t|U_t= u)=c_3+c_1c_2z^2;
\end{equation}
again by \possessivecite{Isserlis1918} formula with $A=X_t$, $B=\varepsilon_t$:
\begin{equation*}
E(A^2B)=E(A^2|U_t=u)E(B|U_t=u)
+2\,E(A|U_t=u)\Cov(A,B|U_t=u),
\end{equation*}
which follows from
$E((A'+\mu_A)^2(B'+\mu_B))
=E(A'^2B')+\mu_B E(A'^2)+2\mu_A E(A'B')+\mu_A^2\mu_B$,
where $E(A'^2B')=0$ for zero-mean jointly normal variables. Therefore:
\begin{equation}\label{EXt2eps}
E(X_t^2\varepsilon_t|U_t= u)
=E(X_t^2|U_t=u)c_1z+2c_2z c_3
=c_1(\sigma_{X|u}^2+c_2^2z^2)z+2c_2c_3z.
\end{equation}
Using $E(AB)=\Cov(A,B|U_t=u)+E[A|U_t= u)E(B|U_t= u)$
with $\Cov(X_{t-1},\varepsilon_t|U_t=u)=-c_5$:
\begin{equation}\label{EXleps}
E(X_{t-1}\varepsilon_t|U_t= u)=-c_5+c_1c_4z^2.
\end{equation}
By the same Isserlis argument as in $(\ref{EXt2eps})$
with $A=X_{t-1}$ and $\Cov(X_{t-1},\varepsilon_tU_t=u)=-c_5$:
\begin{equation}\label{EXl2eps}
E(X_{t-1}^2\varepsilon_t|U_t= u)
=E(X_{t-1}^2|U_t= u)c_1z+2c_4z(-c_5)
=c_1(\sigma_{X_{-1}|u}^2+c_4^2z^2)z-2c_4c_5z.
\end{equation}
Collecting $(\ref{exu})$-$(\ref{EXtX_{-1}2})$:
\begin{equation}\label{Aeff-details}
A_{\mathrm{eff}}(u)=\begin{bmatrix}
1 & c_2z\\
c_2z & \sigma_{X|u}^2+c_2^2z^2\\
\sigma_{X|u}^2+c_2^2z^2 & c_2^3z^3+3c_2\sigma_{X|u}^2\,z\\
c_4z & \sigma_{XX_{-1}|u}+c_2c_4z^2\\
\sigma_{X_{-1}|u}^2+c_4^2z^2
& c_2z(\sigma_{X_{-1}|u}^2+c_4^2z^2)+2c_4\sigma_{XX_{-1}|u}\,z
\end{bmatrix},
\end{equation}
and from $(\ref{EXteps})$-$\ref{EXl2eps})$:
\begin{equation}\label{bvec-details}
b(u)=-\begin{bmatrix}
c_1z\\
c_3+c_1c_2z^2\\
c_1(\sigma_{X|u}^2+c_2^2z^2)z+2c_2c_3z\\
-c_5+c_1c_4z^2\\
c_1(\sigma_{X_{-1}|u}^2+c_4^2z^2)z-2c_4c_5z
\end{bmatrix}.
\end{equation}

\end{document}